\documentclass[sigconf, screen]{acmart}

\usepackage{multirow}
\usepackage{color}
\usepackage{colortbl}
\usepackage{stfloats}
\usepackage{subcaption}
\usepackage{enumitem}
\usepackage{graphicx}
\usepackage{pifont}
\usepackage{tabularx}
\usepackage{longfbox}
\usepackage{soul}
\usepackage{tikz}
\usepackage{soulpos} 
\usepackage{etoolbox}

\makeatletter
\newdimen\@tempdimd
\makeatother

\newfboxstyle{boxparam}{padding=1.5pt, padding-left=2pt, padding-right=2pt, height=7.5pt, background-color=lightgray, border-radius=2pt, border-right-width=1pt, border-bottom-width=1pt, border-color=gray}

\definecolor{selectionboxcolor}{HTML}{f0f0f0}

\newfboxstyle{selectionboxparam}{boxparam, background-color=selectionboxcolor}

\newcommand{\rectwrapsmall}[2]{\lfbox[boxparam, border-radius=0pt, padding-left=2pt, padding-right=2pt, height=5.5pt, border-width=0pt, background-color=#1]{\sffamily{\textcolor{white}{#2}}}}

\newcommand{\blackrectsmall}[1]{\rectwrapsmall{darkgray}{#1}}

\definecolor{fillgreen}{HTML}{B6E37C}

\definecolor{quotebackground}{HTML}{EFEFEF}
\definecolor{tableheader}{HTML}{EFEFEF}
\definecolor{tablegrayline}{HTML}{e0e0e0}

\newcommand{\sysname}{\textsc{Domo}}

\renewcommand{\checkmark}{\ding{51}}

\newlength{\rotheadlen}
\newcommand{\rothead}[1]{%
  \rotatebox[origin=lB]{90}{\makebox[\rotheadlen][l]{\small\textbf{#1}}}%
}
\newcommand{\tickcell}{\cellcolor{tablegrayline}\checkmark{}}

\newcommand{\examplechildname}{Joon}
\newcommand{\exampleparentname}{Mina}

\definecolor{preparationcolor}{HTML}{d1476f}
\definecolor{articulationcolor}{HTML}{f37778}
\definecolor{verificationcolor}{HTML}{ffb000}
\definecolor{elaborationcolor}{HTML}{75ad57}
\definecolor{revisioncolor}{HTML}{66a8e2}
\definecolor{wrapupcolor}{HTML}{40539b}

\newfboxstyle{phaseboxparam}{padding=2pt, padding-left=4pt, padding-right=4pt, border-style=none, height=6pt, border-radius=5pt}

\newcommand{\eg}{\textit{e.g.}}
\newcommand{\ie}{\textit{i.e.}}

\newcommand{\labelphantom}[1]{%
  \parbox{0pt}{\phantomsubcaption\label{#1}}%
}

\definecolor{parentcolor}{HTML}{CEE1D0}
\definecolor{childcolor}{HTML}{E3CCCE}

\definecolor{participantaliascolor}{HTML}{e9e9e9}

\definecolor{parentdarkcolor}{HTML}{50BB8E}
\definecolor{childdarkcolor}{HTML}{E1858E}

\definecolor{taskcolor}{HTML}{b4b2eb}
\definecolor{taskdarkcolor}{HTML}{7c75d1}
\definecolor{promisecolor}{HTML}{E3CCCE}
\definecolor{promisedarkcolor}{HTML}{c07d84}

\definecolor{helpcolor}{HTML}{CEE1D0}
\definecolor{helpdarkcolor}{HTML}{65b08c}
\definecolor{missioncolor}{HTML}{82cde0}

\newcommand{\parentwrap}[1]{\lfbox[boxparam, border-width=0pt, background-color=participantaliascolor]{#1}}

\newcommand{\childwrap}[1]{\lfbox[boxparam, border-width=0pt, background-color=participantaliascolor]{#1}}

\newcommand{\taskwrap}[1]{\lfbox[boxparam, border-width=0pt, background-color=taskcolor]{\textsf{#1}}}
\newcommand{\promisewrap}[1]{\lfbox[boxparam, border-width=0pt, background-color=promisecolor]{\textsf{#1}}}
\newcommand{\helpwrap}[1]{\lfbox[boxparam, border-width=0pt, background-color=helpcolor]{\textsf{#1}}}
\newcommand{\missionwrap}[1]{\lfbox[boxparam, border-width=0pt, background-color=missioncolor]{\textsf{#1}}}

\newtoggle{breakablepills}
\toggletrue{breakablepills}

\newlength{\pilltop}           
\newlength{\pillbottom}        
\newlength{\pillradius}        
\newlength{\pillpad}           
\newlength{\pillbulletarea}    
\newlength{\pillbulletx}       
\newlength{\pillbullety}       
\newlength{\pillbulletradius}  
\newlength{\pilloutlinewidth}  
\newlength{\pillborderwidth}   

\makeatletter
\def\pill@bg{selectionboxcolor}   
\newcommand{\pilloutlinecolor}{}  
\def\pill@bullet{}                
\def\pill@border{}                
\newdimen\pill@xa
\newdimen\pill@xb
\newdimen\pill@xl
\newdimen\pill@xr
\newdimen\pill@ya

\newcommand{\pill@shape}[5]{%
  \fill[#1, rounded corners=\pillradius] (#2, #4) rectangle (#3, #5);
  \ifulstarttype{0}{}{\fill[#1] (#2, #4) rectangle ++(\pillradius, #5-#4);}%
  \ifulendtype{0}{}{\fill[#1] (#3, #4) rectangle ++(-\pillradius, #5-#4);}%
}

\newcommand{\pill@draw}{%
  \ifulstarttype{0}{\pill@xl=\pillradius}{\pill@xl=\z@}%
  \ifulendtype{0}{\pill@xr=\dimexpr\ulwidth-\pillradius\relax}{\pill@xr=\ulwidth}%
  \ifulendtype{0}{\pill@xb=\dimexpr\ulwidth+\pillborderwidth\relax}{\pill@xb=\ulwidth}%
  \pill@ya=\dimexpr-\pillbottom-\pillborderwidth\relax
  \tikz[overlay, baseline]{%
    \ifdefempty{\pill@border}{}{%
      \pill@shape{\pill@border}{0pt}{\pill@xb}{\pill@ya}{\pilltop}}%
    \pill@shape{\pill@bg}{0pt}{\ulwidth}{-\pillbottom}{\pilltop}%
    \ifdefempty{\pill@bullet}{}{%
      \ifulstarttype{0}{\fill[\pill@bullet] (\pillbulletx, \pillbullety) circle[radius=\pillbulletradius];}{}}%
    \ifdefempty{\pilloutlinecolor}{}{%
      \draw[\pilloutlinecolor, line width=\pilloutlinewidth]
        (\pill@xl, \pilltop) -- (\pill@xr, \pilltop)
        \ifulendtype{0}{%
          arc[start angle=90, end angle=0, radius=\pillradius]
          -- (\ulwidth, -\pillbottom+\pillradius)
          arc[start angle=0, end angle=-90, radius=\pillradius]}{(\ulwidth, -\pillbottom)}%
        -- (\pill@xl, -\pillbottom)
        \ifulstarttype{0}{%
          arc[start angle=270, end angle=180, radius=\pillradius]
          -- (0pt, \pilltop-\pillradius)
          arc[start angle=180, end angle=90, radius=\pillradius]}{};}%
  }%
}

\ulposdef{\pill@ulplain}[xoffset-start=\pillpad, xoffset-end=\pillpad]{\pill@draw}
\ulposdef{\pill@ulbullet}[xoffset-start=\pillbulletarea, xoffset-end=\pillpad]{\pill@draw}

\newcount\pill@id
\def\pill@setid#1{\def\pill@curid{#1}}
\pretocmd{\ulp@preamble}{%
  \global\advance\pill@id\@ne
  \@nameuse{pill@data@\the\pill@id}%
  \protected@write\ulp@out{}{\string\pill@setid{\the\pill@id}\@percentchar}%
}{}{\PackageError{lib}{Could not patch soulpos}{}}
\def\ulp@Ga#1#2{%
  \begingroup
    \let\pill@ownid\pill@curid
    \def\ulp@pos{#1}%
    #2%
    \ulp@writeb
  \endgroup}
\def\ulp@writeb{%
  \count@\ulp@xlast
  \advance\count@-\ulp@xfirst
  \immediate\write\ulp@out{%
    \string\pill@fragment{\pill@ownid}{\ulp@ulsub}%
    {{\the\count@}\ulp@startprev\ulp@endprev}\@percentchar}}
\def\pill@fragment#1#2#3{%
  \expandafter\gappto\csname pill@data@#1\endcsname{\ulp@Pb{#2}{#3}}}
\AtBeginDocument{%
  \closein\ulp@in 
  \begingroup
    \makeatletter
    \let\ulp@Gb\@gobble 
    \InputIfFileExists{\jobname.upb}{}{}%
  \endgroup}

\newcommand{\pill@space}[1]{\leavevmode\hbox to#1{}}

\newcommand{\pill@plain}[3]{
  \begingroup\sffamily
    \def\pill@bg{#1}\def\pill@bullet{}\def\pill@border{#2}%
    \pill@space\pillpad\pill@ulplain{#3}\pill@space\pillpad
  \endgroup}
\newcommand{\pill@bulleted}[3]{
  \begingroup\sffamily
    \def\pill@bg{#1}\def\pill@bullet{#2}\def\pill@border{}%
    \pill@space\pillbulletarea\pill@ulbullet{#3}\pill@space\pillpad
  \endgroup}

\newcommand{\selectionboxlf}[1]{\lfbox[selectionboxparam]{\textsf{#1}}}
\newcommand{\coloreditemlf}[2]{%
  \lfbox[
    boxparam,
    background-color=selectionboxcolor,
    border-width=0pt
  ]{%
    \raisebox{-0.4ex}{%
      \textcolor{#1}{\scalebox{1.8}{$\bullet$}}%
    }%
    \hspace{0.15em}%
    \textsf{#2}%
  }%
}
\newcommand{\categoryitemlf}[1]{%
  \lfbox[
    boxparam,
    background-color=selectionboxcolor,
    border-width=0pt
  ]{%
    \textsf{#1}%
  }%
}

\newcommand{\selectionbox}[1]{%
  \iftoggle{breakablepills}{\pill@plain{selectionboxcolor}{}{#1}}{\selectionboxlf{#1}}}
\newcommand{\coloreditem}[2]{%
  \iftoggle{breakablepills}{\pill@bulleted{selectionboxcolor}{#1}{#2}}{\coloreditemlf{#1}{#2}}}
\newcommand{\categoryitem}[1]{%
  \iftoggle{breakablepills}{\pill@plain{selectionboxcolor}{}{#1}}{\categoryitemlf{#1}}}
\makeatother

\newcommand{\helpitem}[1]{\coloreditem{helpdarkcolor}{#1}}
\newcommand{\promiseitem}[1]{\coloreditem{promisedarkcolor}{#1}}
\newcommand{\taskitem}[1]{\coloreditem{taskdarkcolor}{#1}}
\newcommand{\missionitem}[1]{\coloreditem{missioncolor}{#1}}

\newcommand{\categorydone}{\categoryitem{Done}}
\newcommand{\categoryskipped}{\categoryitem{Skipped}}
\newcommand{\categorynotdone}{\categoryitem{Not done}}
\newcommand{\categorykept}{\categoryitem{Kept}}
\newcommand{\categorynotkept}{\categoryitem{Not kept}}
\newcommand{\categorynotnecessary}{\categoryitem{Not necessary}}
\newcommand{\categoryna}{\categoryitem{Not applicable}}

\newcommand{\parent}[1]{\parentwrap{P#1}}

\newcommand{\child}[1]{\childwrap{C#1}}

\newtoggle{clean}
\toggletrue{clean} 

\DeclareRobustCommand{\revised}[1]{%
  \iftoggle{clean}{#1}{\textcolor{blue}{#1}}%
}

\newtoggle{cameraclean}
\togglefalse{cameraclean} 

\newenvironment{revisedenv}{%
    \begingroup
    \iftoggle{clean}{}{%
        \color{blue}%
    }%
    \ignorespaces
}{%
    \endgroup
    \ignorespacesafterend
}

\newcommand{\deleted}[1]{%
  \ifthenelse{\boolean{clean}}{}{%
    \textcolor{cyan}{\st{#1}}%
  }%
}

\newcommand{\deletedsubsection}[1]{%
  \ifthenelse{\boolean{clean}}{}{%
    \subsection{\textcolor{cyan}{[Deleted] #1}}%
  }%
}

\definecolor{markdark}{HTML}{525252}

\DeclareRobustCommand{\circledigit}[1]{%
  \tikz[baseline=(char.base)]{
    \node[
      circle,
      draw=markdark,
      line width=0.5pt,
      fill=white,
      inner sep=0pt,
      minimum size=1em,
      font=\sffamily\bfseries\fontsize{7}{7}\selectfont,
      text=black
    ] (char) {#1};
  }%
}

\newcommand{\ipstart}[1]{\vspace{1mm} \noindent{\textbf{\textit{#1.}}}}

\newcommand{\projectweb}{\urlstyle{tt}\url{https://naver-ai.github.io/domo}}

\makeatletter
\AtBeginDocument{%
  \def\sectionautorefname{\S\@gobble}%
  \def\subsectionautorefname{\S\@gobble}%
  \def\subsubsectionautorefname{\S\@gobble}%
}
\makeatother

\makeatletter
\AddToHook{cmd/appendix/after}{%
  \@ifundefined{KV@Hyp@target-prefix}{%
    \let\lib@hyper@makecurrent\hyper@makecurrent
    \def\hyper@makecurrent#1{%
      \lib@hyper@makecurrent{#1}%
      \edef\lib@counter{#1}
      \ifboolexpr{test{\ifdefstring{\lib@counter}{subsection}} or test{\ifdefstring{\lib@counter}{subsubsection}}}%
        {\xdef\@currentHref{appendix.\csname theH#1\endcsname}}{}}%
  }{%
    \hypersetup{
      target-prefix={subsection}{appendix},
      target-prefix={subsubsection}{appendix}
    }%
  }%
}
\makeatother

\copyrightyear{2027}
\acmYear{2027}
\setcopyright{cc}
\setcctype{by-nc-nd}
\acmConference[CHI '27]{Proceedings of the 2027 CHI Conference on Human Factors in Computing Systems}{May 10--14, 2027}{Pittsburgh, PA, USA}
\acmBooktitle{Proceedings of the 2027 CHI Conference on Human Factors in Computing Systems (CHI '27), May 10--14, 2027, Pittsburgh, PA, USA}
\acmDOI{10.1145/3856830.3876728}
\acmISBN{979-8-4007-3071-9/2027/05}

\begin{document}

\title[\sysname{}: an AI-mediated Routine Management System for Children with ADHD and their Parents]{\sysname{}: Scaffolding Routine Management for Children with ADHD through AI-mediated~Child--Parent Collaboration on Planning,~Tracking, and Reflection}

\settopmatter{authorsperrow=3}

\author{Yoon Jeong Cha}
\authornote{Yoon Jeong Cha conducted this work as a research intern at NAVER AI Lab.}
\orcid{0000-0002-5487-1990}
\affiliation{%
  \institution{University of Michigan}
  \city{Ann Arbor}
  \state{MI}
  \country{USA}
}
\email{yjcha@umich.edu}

\author{Sang Won Lee}
\authornote{Sang Won Lee conducted this work as a visiting scholar at NAVER AI Lab.}
\orcid{0000-0002-1026-315X}
\affiliation{%
  \institution{Virginia Tech}
  \city{Blacksburg}
  \state{VA}
  \country{USA}
}
\email{sangwonlee@vt.edu}

\author{Sun Young Park}
\orcid{0000-0001-8666-1800}
\affiliation{%
  \institution{University of Michigan}
  \city{Ann Arbor}
  \state{MI}
  \country{USA}
}
\email{sunypark@umich.edu}

\author{Kyungah Lee}
\orcid{0009-0009-7872-6454}
\affiliation{%
  \institution{Dodakim Child Development Center}
  \city{Seongnam}
  \country{Republic of Korea}
}
\email{hiroo6900@hanmail.net}

\author{Young-Ho Kim}
\orcid{0000-0002-2681-2774}
\affiliation{%
  \institution{NAVER AI Lab}
  \city{Seongnam}
  \country{Republic of Korea}
}
\email{yghokim@younghokim.net}

\begin{abstract}
Developing and maintaining routines can be challenging for children with ADHD and their parents because of difficulties organizing and keeping track of tasks. \revised{However, routine-tracking apps offer limited support for children and parents to jointly identify challenges and revise routines and parental support.} We present \sysname{}, an AI-mediated system that \revised{supports children with ADHD and their parents in planning, tracking, and reflecting by scaffolding collaborative routine management.} Our three-week deployment study with 16 child--parent dyads showed that \sysname{} supported improvements in children's self-efficacy, independence, and commitment to routines, as well as reductions in ADHD symptoms. Joint routine reflection helped parents become more aware of their children's challenges and align their expectations with their children's current capabilities. Children perceived the AI character as a friend, whereas parents perceived it as a mediator. Based on these findings, we offer design implications for how AI agents can support family co-regulation of routines.
\end{abstract}

\ccsdesc[500]{Human-centered computing~Accessibility systems and tools}
\ccsdesc[500]{Human-centered computing~Empirical studies in HCI}

\keywords{routine tracking, collaborative tracking, parent--child collaboration, ADHD, personal informatics}

 \begin{teaserfigure}
  \includegraphics[width=\textwidth]{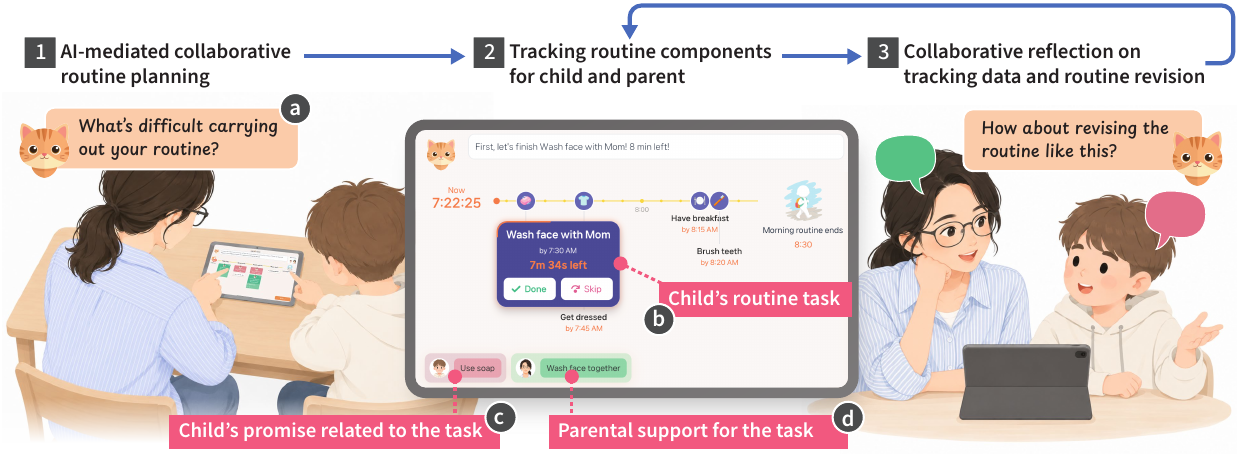}
   \caption{\sysname{} supports collaborative routine planning~\blackrectsmall{1}, tracking~\blackrectsmall{2}, and reflection~\blackrectsmall{3} between a child with ADHD and their parent. An AI character \circledigit{a} mediates their interactions and elicits relevant information, including challenges, from both the child and parent. During planning, \sysname{} helps the dyad organize a routine consisting of \taskwrap{Tasks} \circledigit{b} \revised{and \promisewrap{Promises} that they} mutually agreed upon~\circledigit{c}, and \helpwrap{Help actions} provided by the parent~\circledigit{d}, which they track daily~\blackrectsmall{2}. Based on these records, \sysname{} supports joint reflection~\blackrectsmall{3} and iterative revision of the routine to accommodate practical constraints and address challenges experienced by both the child and parent. (Please refer to our supplementary demo video available at
\projectweb{}.)}
   \Description{Overview of Domo showing three stages of child–parent routine management: AI-mediated collaborative planning, daily tracking, and collaborative reflection and revision. The central interface shows a child's routine task, a related child promise, and a parental support action, while illustrations depict the child and parent using the system together.}
  \label{fig:teaser}
 \end{teaserfigure}

\maketitle

\section{Introduction}

Establishing daily routines can provide children with Attention-Deficit/Hyperactivity Disorder (ADHD) and their parents with structure for carrying out everyday tasks~\cite{cortese2009sleep, firmin2009qualitative, segal1998construction, weisberg2014tangiplan}. However, developing and maintaining such routines can be challenging, as children with ADHD may experience difficulty organizing \revised{tasks}, keeping track of what to do next, or sustaining attention as they carry out routine activities~\cite{dsm5, wolraich2019subcommittee}. 

Parents can support children in navigating these challenges through \textit{co-regulation}, helping them organize tasks, maintain motivation, and refocus their attention~\cite{sanders2018importance, murray2017promoting, ting2017emotion}. Through such support, parents can gradually create opportunities for children to take greater responsibility and develop independence. In clinical and therapeutic domains, involving both children and parents in developing and reviewing plans can help them revisit their current practices and make iterative improvements. For instance, the Collaborative \& Proactive Solutions (CPS) model~\cite{greene2019collaborative} emphasizes eliciting both children's and parents' perspectives and concerns to collaboratively develop solutions.

Digital tools and research prototypes have sought to support the collection of and reflection on tracked data to improve individual and shared understanding, drawing on Personal~\cite{li2010stage} and Family Informatics~\cite{pina2017personal,coiera2022family} approaches. These systems represent routines as tasks and goals and provide features that enable child--parent dyads to plan, track, and reflect on daily activities (\eg, Skylight Calendar~\cite{Skylight}, CoolTaco~\cite{silva2023unpacking}, MOBERO~\cite{sonne2016changing}). \revised{However, these systems provide less support for children and parents to \textit{jointly} identify the challenges underlying specific routine tasks and to revise routines and parental support together, a process that can benefit from a third party that guides collaborative problem-solving~\cite{greene2019collaborative}.}


Recently, several studies in HCI have explored how artificial intelligence (AI) \revised{based on large language models (LLMs)} can mediate child--parent communication and facilitate the discussion of children's perspectives with their parents~\cite{choi2025aacesstalk, yang2026autiverse, seo2025enhancing}. \revised{LLM-based conversational agents could extend this approach to routine management by guiding both the child and parent to share their perspectives, generating personalized suggestions from open-ended descriptions of challenges, and suggesting routine revisions based on both their perspectives and tracking records. However, little is known about how such systems can scaffold child--parent collaboration across routine planning, tracking, and reflection.}


To understand how parents involve their children in creating and managing routines, we conducted a formative study analyzing one year of posts from ADHD parenting communities on Reddit. Parents continually planned, maintained, and revised routine tasks and support strategies based on their children's needs, experiences, and task-specific challenges. 
Although parents often sought to involve their children, they also undertook substantial work to coordinate, prompt, and maintain these routines. Effective strategies were often found only through prolonged trial and error, and existing tools offered limited support for children to participate.


Drawing on these findings, we designed and developed \sysname{} (\autoref{fig:teaser}), \revised{a tablet-based application that supports} AI-mediated collaborative routine tracking for children with ADHD \revised{(ages 6--12) and their parents. 
We focus on this age range because children at this stage are increasingly expected to manage daily routines on their own while still relying on parental support~\cite{wolraich2019subcommittee, Pfiffner2014School}.}
\sysname{} engages both the child and the parent in the iterative processes of routine \textit{planning} (deciding what tasks to track and what forms of parental support are needed; \autoref{fig:teaser}-\blackrectsmall{1}), \textit{tracking} (recording progress on tasks and parental support; \autoref{fig:teaser}-\blackrectsmall{2}), and \textit{reflection} (reviewing past tracking records and revising the routine; \autoref{fig:teaser}-\blackrectsmall{3}). During planning, an AI agent represented as an animal character (\autoref{fig:teaser}-\circledigit{a}) explicitly allocates turns to the child and the parent at each stage, giving children the first opportunity to express their challenges and needs. Based on this information, it suggests how parents can support children in carrying out their tasks, inviting parents as active supporters rather than monitors. 
After several days of tracking, \sysname{} also supports joint reflection: based on the tracking records and the challenges shared by the dyads, the AI agent suggests adjustments to iteratively improve the routine.

To examine how \sysname{} supported collaborative routine management and improved children's engagement, we conducted a three-week home deployment study with 16 dyads of a child with ADHD and one parent. Our findings showed that children's self-efficacy, independence and commitment to routines, and ADHD symptoms significantly improved. Joint planning and reflection helped parents recognize children's challenges and align their expectations with their children's current capabilities. Children perceived the AI character as a friend, whereas parents perceived it as a mediator (\ie{}, a moderator or a proxy agent). Based on these findings, we present design implications for AI agents that support child--parent collaboration on iterative development of routines.
This work offers the following contributions:
\begin{enumerate}[leftmargin=*, itemsep=4pt, topsep=2pt]
    \item Insights from a formative study on how parents plan, maintain, and revise routines with children with ADHD.
    \item The design and implementation of \sysname{}, an AI-mediated routine tracking system that \revised{fosters} child--parent collaboration on planning, tracking, and iterative revision of routines.
    \item Empirical findings from a three-week home deployment with 16 child--parent dyads, highlighting the high engagement, improvements in routines, and the roles of AI agents in supporting dyadic collaboration.
    \item Design implications on how AI-mediated technologies could support child--parent co-tracking and reflection, bridge perception gaps, and adjust parental support over time. 
\end{enumerate}

\section{Related Work}
\revised{In this section, we review prior work on supporting routine management for children with ADHD and their parents, family informatics technologies that support co-regulation, and the emerging roles of AI in facilitating child--parent collaboration.}

\subsection{Supporting Routine Management for Children with ADHD} 

Individuals with ADHD often show patterns of inattention, hyperactivity, and impulsivity~\cite{dsm5, wolraich2019subcommittee}. These characteristics can pose challenges for children with ADHD in navigating daily routines, such as keeping track of time, remembering a sequence of instructions, transitioning between activities, and self-monitoring their progress~\cite{harpin2005effect, cobb2013neurodevelopmental, shiels2010self}. Parents support children in navigating these challenges through \textit{co-regulation}, helping them organize tasks, maintain motivation, refocus their attention, and respond to challenges~\cite{greene2019collaborative, sanders2018importance, murray2017promoting, ting2017emotion}. Through such support, parents can scaffold children's participation while gradually creating opportunities for them to exercise greater responsibility and independence\revised{~\cite{bernier2010external, pino2010role}}.

Determining an appropriate type and level of parental support, however, can be challenging. Children's support needs may differ across tasks because of individual differences in executive functioning and attention\revised{~\cite{faraone2015attention, drechsler2020adhd}}. These needs may also change over time as children's symptoms, skills, and everyday circumstances evolve~\cite{holbrook2016persistence}. At the same time, children may desire greater independence while still recognizing that they need caregiver support\revised{~\cite{cibrian2020supporting}}. Children and parents must therefore continually negotiate when parents should intervene, what form their assistance should take, and which responsibilities children can manage themselves\revised{~\cite{greene2019collaborative}}. Balancing opportunities for self-regulation with the continuing need for co-regulation is thus a central challenge for children with ADHD and their parents~\cite{cibrian2020supporting}.

Collaborative \& Proactive Solutions (CPS) is an evidence-based psychosocial intervention model developed for \revised{youth with behavioral challenges}~\cite{greene2005treating, greene2019collaborative}. CPS is based on the premise that challenging behavior can occur when expectations placed on a child exceed the skills available to meet them. The model therefore emphasizes identifying children's \revised{lagging skills and unsolved problems} and addressing their challenges collaboratively and proactively. Its collaborative problem-solving process involves three steps: (1) the \textit{Empathy} step, understanding the child's concerns and perspective on what makes an expectation difficult to meet; (2) the \textit{Define Adult Concerns} step, in which the caregiver articulates their own concerns; and (3) the \textit{Invitation} step, in which the child and caregiver collaboratively develop a solution that addresses both perspectives. This process can help children share their own perspectives with their parents while enabling them to understand the parents' concerns without relying solely on parent-imposed solutions. 

While CPS provides a useful foundation for understanding how children and parents can collaboratively identify routine-related challenges and negotiate parental support, less is known about how digital systems, particularly those incorporating LLMs, can scaffold this process. Informed by CPS, \sysname{} supports child--parent collaboration to identify routine-related challenges, negotiate mutual responsibilities, and adjust routines and responsibilities over time.  

\subsection{Family Informatics Technologies Supporting Co-Regulation}  

A growing body of HCI research has examined how technologies can support health practices embedded within family relationships, known as ‘family informatics' ~\cite{coiera2022family, pina2017personal}. These studies conceptualize the family as a unit of care, recognizing that health-related responsibilities are often distributed across family members and managed through coordinated actions. Whereas personal informatics primarily focuses on an individual's collection and use of personal data, family informatics considers how technologies can accommodate self-tracking alongside tracking on behalf of others, as well as differences in family members' needs, roles, and access to information~\cite{pina2017personal}. 
Family informatics systems can therefore support co-regulation by facilitating shared goal setting, joint monitoring, communication, and decision-making among family members.

\revised{Prior studies have explored how family informatics systems can support co-regulation across health domains, including physical activity~\cite{saksono2015spaceship, saksono2020storywell}, healthy eating~\cite{schaefbauer2015snack}, and diabetes management~\cite{holtz2019design}. Spaceship Launch, for example, allowed children and parents to view each other's activity on a shared dashboard and contribute to a common goal by earning fuel for a virtual spaceship~\cite{saksono2015spaceship}. 
Storywell linked children's and caregivers' step goals to a shared reward of unlocking storybook chapters and used end-of-chapter questions to prompt conversations about their physical activity experiences~\cite{saksono2020storywell}.
These examples illustrate how family informatics systems can make each family member's progress visible and create opportunities for mutual encouragement and joint reflection.
}

Studies have also designed technologies specifically to support self- and co-regulation among children with ADHD and their parents. 
MOBERO helped families establish morning and bedtime routines by structuring responsibilities for both parents and children~\cite{sonne2016changing, sonne2016follow}. Parents planned the activities that constituted the routine and completed preparatory tasks before the child began their routine. 
Children then engaged in activities and earned rewards, reducing the need for repeated verbal reminders from parents.
CoolTaco also supported parent--child co-regulation by enabling families to collaborate asynchronously through a parent-facing mobile app and a child-facing smartwatch app~\cite{silva2023unpacking}. Parents could create activities and rewards, while children could view or create activities, report their completion, and request rewards using the smartwatch. Parents retained responsibility for approving completed activities and awarding rewards.
FamilyBloom~\cite{silva2026familybloom} examined how family tracking of mood and goals could support mutual health behavior regulation using smartwatch and home display systems. 
Other studies focused on helping children with ADHD articulate emotions and engage in structured reflection ~\cite{arakawa2026calmreminder, stefanidi2025supporting, stefanidi2024moodgems}.

Prior studies demonstrate that family informatics technologies can support child--parent co-regulation by \revised{structuring} routines, distributing tracking responsibilities, and facilitating reflection. However, less is known about how technology can connect child-inclusive planning, tracking, and joint reflection as an iterative process through which routines and parental support are revised over time. Building on past work, \sysname{} investigates \revised{how an AI agent can scaffold this iterative process, supporting children and parents in jointly identifying challenges and revising routines and parental support together.}

\subsection{Roles of AI in Supporting Child–Parent Collaboration} 
Recent advances in AI, particularly LLMs, have expanded the potential roles of AI systems beyond providing individual-level support to group interaction support. A systematic review of Group Conversational Agents (GCAs) has shown that such agents can support various roles in shaping group interaction by regulating participation, mediating conflicts, aligning tasks, and supporting execution~\cite{yeo2026group}. These roles are particularly relevant to child--parent co-regulation, in which children and parents may have different perspectives, responsibilities, and support needs. 

Prior conversational technologies for children demonstrate how dialogue-based interactions can scaffold children's tracking and reflection. Snoozy, a chatbot-based sleep diary, asks children clear, guided questions about their sleep experiences and communicates in a kind and empathetic manner~\cite{aarts2022snoozy}. More recently, ChaCha used an LLM to prompt children to describe personal events and their associated emotions~\cite{seo2024chacha}. Its conversational prompts helped children elaborate on their experiences while maintaining a structured dialogue. These systems illustrate how conversational interfaces can lower the cognitive and expressive demands of self-reporting, \revised{making} tracking and reflection more engaging for children. 

Researchers have also begun to explore how AI-mediated systems can help communicate children's perspectives to their parents and help parents understand them. AACessTalk supported communication between minimally verbal autistic children and their parents by providing real-time conversational guidance to parents while recommending contextually relevant vocabulary cards to children, enabling children to exercise greater agency in everyday conversations~\cite{choi2025aacesstalk}. Autiverse similarly used AI-guided, multimodal journaling to help autistic adolescents construct narratives about their daily experiences and emotions~\cite{yang2026autiverse}. The ARCH study identified several potential roles for AI in pediatric communication, including providing an expressive outlet for children and offering reassurance and child-specific guidance to parents~\cite{seo2025enhancing}. Together, these studies suggest that AI can support child--parent communication by eliciting children's perspectives and providing differentiated guidance to each member of the dyad.

Conversational agents have also been developed to support children experiencing ADHD-related challenges. ForME supported elementary-school children in setting goals, completing daily activities, and practicing executive-function skills through interactions with a conversational agent~\cite{park2024collaborative}. 
\revised{\citeauthor{park2023utilizing} developed a conversational agent that helped children initiate and complete daily tasks; child participants showed increased self-efficacy and reduced ADHD symptoms~\cite{park2023utilizing}. A voice-based agent similarly guided children with ADHD through daily tasks, with observed gains in children's self-efficacy and self-control in carrying out those tasks~\cite{park2024preliminary}.} These studies demonstrate the potential of conversational agents to provide accessible and structured support for children with ADHD. \revised{However, their primary focus remains on supporting individual children, leaving the potential of AI systems to facilitate collaborative co-regulation between children with ADHD and their parents underexplored.} 
Building on prior work, \sysname{} investigates how AI guidance and personalized suggestions in a routine management system can support child--parent collaboration.
\section{Formative Study}

To understand how parents involve their children in managing daily routines, we conducted a formative study by analyzing online forum posts by parents of children with ADHD. These forums provide a space for parents to openly share their day-to-day experiences, challenges, and coping strategies, making them well-suited for exploring naturally occurring tips and practices about routine management. We examined two of the largest ADHD parenting communities on Reddit, \textit{r/ADHDparenting} and \textit{r/ParentingADHD}.

\subsection{Study Procedure}

\begin{figure*}[t]
    \centering
    \includegraphics[width=\textwidth]{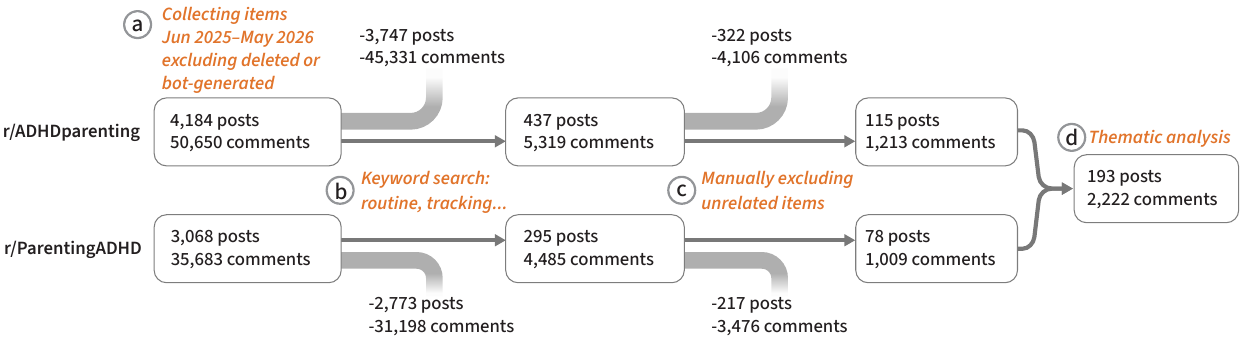}
    \caption{The data sampling and filtering process of subreddit archives for our formative study. \circledigit{a} We first collected one year of subreddit posts, \circledigit{b} filtered them through keyword search, and \circledigit{c} manually reviewed the items to exclude those unrelated to routine management and tracking. \circledigit{d} The remaining 193 posts and 2,222 \revised{comments} were included in the final analysis.}
    \label{fig:formative:dataset}
\end{figure*}

\ipstart{Dataset}
We collected publicly available Reddit posts from the two subreddits published over a year, from June 2025 to May 2026, to capture routine-related discussions across different seasons. 
We obtained all posts and comments using Project Arctic Shift~\cite{heitmann2025arcticshift}. 
To identify discussions that reflected parents' everyday routine management practices, we progressively filtered the dataset (see \autoref{fig:formative:dataset}) to retain posts relevant to routine management while excluding posts that could not be meaningfully analyzed. After filtering out deleted or bot-generated posts/comments \revised{(\eg{}, comments posted by Reddit's AutoModerator bot)} (\autoref{fig:formative:dataset}-\circledigit{a}), we retained posts containing at least one routine-related keyword (\ie, routine, schedule, scheduling, tracking, logging, and journaling; \autoref{fig:formative:dataset}-\circledigit{b}). \revised{We finalized these keywords through multiple rounds of reviewing the filtered posts and comments, examining whether additional keywords would capture further relevant posts}. 
Finally, we manually reviewed the remaining posts and excluded discussions unrelated to children's routine management, such as advertisements or general parenting topics (\autoref{fig:formative:dataset}-\circledigit{c}). This step resulted in 115 posts with 1,213 comments from \textit{r/ADHDparenting} and 78 posts with 1,009 comments from \textit{r/ParentingADHD}, comprising the final dataset for analysis (\autoref{fig:formative:dataset}-\circledigit{d}).

\ipstart{\revised{Ethical Considerations}}
\revised{Research using public social media data raises concerns about consent and privacy~\cite{fiesler2018participant}. We only passively analyzed existing posts and comments without posting, recruiting, or contacting community members, and did not collect users' profile information. We excluded content deleted at the time of data collection; however, the archives may still include content deleted afterward. We therefore do not report usernames, and all quotes presented are paraphrased to prevent traceability through search engines. We used the data only to inform our design decisions, not to train, fine-tune, or prompt the models in \sysname{}.}

\ipstart{Analysis} 
We used thematic analysis \cite{braun2006using} to identify recurring themes across the dataset. \revised{The first author open-coded 50 posts and their comments using ATLAS.ti Web \cite{atlas.ti_2026}. The codes were moved to a Miro board, where the research team used affinity diagramming to identify initial themes and develop a codebook. The first author applied the codebook to the remaining 143 posts and their comments, adding new codes as needed. Finally, the research team held multiple discussions to review, refine, and name the final themes regarding parents' practices and strategies.} 
\revised{In the following sections, counts ($N$) represent the number of unique usernames that posted or commented on each code, which mitigates the overrepresentation of highly active users. These counts indicate the prominence of codes in our dataset, not their prevalence or effectiveness.}  

\ipstart{\revised{Overview of the Findings}}
\revised{We present the four main findings derived from the final themes in the following sections: (1) existing tools display routines but offer limited support for children in following them (\autoref{sec:formative:tools}); (2) planning defines not only what children do but also how they do it (\autoref{sec:formative:planning}); (3) parents provide both recurring and one-time support (\autoref{sec:formative:support}); and (4) routines evolve as parents calibrate tasks and support to children's changing needs (\autoref{sec:formative:evolve}).}

\subsection{\revised{Existing Tools Display Routines but Offer Limited Support for Children Following Them}} 
\label{sec:formative:tools}
Parents described challenges across multiple daily routines, most prominently bedtime ($N=40$), morning routines ($N=30$), homework ($N=15$), and hygiene activities such as bathing and toothbrushing ($N=15$). 
To organize and track routines with their children, parents used various digital trackers ($N=27$), most commonly shared family calendars displayed on large screens in common areas (\eg{}, Skylight Calendar~\cite{Skylight}; $N=15$). Although these tools broke routines into checkable steps for each family member, some parents ($N=4$) found that showing everyone's routines at once made it harder for a child to locate and stay with their own next step: \emph{``They [family calendar systems] displayed schedules, but they didn't help my child interact with the routine, move through each step, or develop routine habits, which is critical when supporting executive functioning rather than simply showing a schedule.''} %

\revised{To help children carry out routines independently, parents often combined multiple tools that provided complementary forms of support. For example, physical checklists ($N=27$) helped children understand the sequence of routine tasks but provided little support for task timing or transitions. Families therefore supplemented them with other cues, including smart speaker reminders (\eg{}, Alexa or Google Home; $N=18$), visual timers ($N=18$), or music ($N=14$) to prompt task initiation and signal transitions between activities.
These practices show how parents combined multiple complementary modalities---for example, audio for reminders, visual displays for tracking---suggesting a need to coordinate routine visualization with timely guidance throughout routine execution.}

\subsection{\revised{Planning Defines Not Only What Children Do but How They Do It}}
\label{sec:formative:planning}

During the planning stage, parents described multiple strategies for involving their children in establishing routines. Many parents discussed asking children about challenges they experienced with routine tasks ($N=22$): \emph{“Instead of telling my child what to do, I started asking how I could best support them. Sometimes they simply wanted me to sit nearby in silence, while other times they needed help breaking a large task into several smaller steps so it felt less overwhelming.”} Some families invited their children to be more actively engaged in planning ($N=8$): \emph{“I involved my son in creating the routine and asked for his ideas. Giving him opportunities to contribute not only increased his participation but also helped me better understand his perspective.”} These strategies enabled parents to better understand their children's challenges and collaboratively develop routines that were tailored to their needs.

\revised{Parents also emphasized that completing a task was not always sufficient; how children carried out the task mattered as well. Many parents described children who began routine tasks but became distracted, prolonged them, or completed them only partially ($N=27$): \emph{``Even simple tasks like brushing teeth require me to stay beside my daughter and repeatedly remind her what to do. She gets distracted by talking, singing, and sometimes refuses altogether, turning a five-minute task into something that takes over half an hour.''} To address this, many families established rules in advance about how children should behave while carrying out their routines, most commonly around screen use ($N=40$; \eg{}, \emph{``We don't allow screens in the morning because they make getting ready much slower.''}) and snacks ($N=7$; \eg{}, finishing half of a meal before having a snack). This distinction between tasks to complete and rules to follow while completing them informed the separation of \taskwrap{Tasks} and \promisewrap{Promises} in \sysname{} (\autoref{sec:dr3}).} 

\subsection{\revised{Parents Provide Both Recurring and One-Time Support}}
\label{sec:formative:support}

\revised{Parents supported children's routine execution in two distinct forms: recurring support that they provided each time the routine was carried out, and one-time changes to the home environment that continued to support the routine once made.} 
\revised{Most parental support was recurring. Before the routine began, parents commonly prepared materials such as clothes, backpacks, or meals each day ($N=33$).} During routine activities, parents described providing varying levels of support based on their child's independence. Many parents remained physically present while children completed routines, a strategy commonly referred to as ``body doubling''~\cite{Eagle2024BodyDoubling} in the ADHD community. 
To help children stay engaged in tasks, parents completed the same activity together ($N=18$) or simply stayed nearby ($N=41$): ``\emph{The biggest game changer for our family was turning tooth brushing into a `toothbrush party' where we all brushed our teeth together.}''
Parents also described providing structured choices ($N=12$), such as allowing children to choose clothing, food, or books from a set of options. These choices aimed to give children a greater sense of autonomy and control during routines: \emph{“We've started giving my son choices, such as deciding what he'd like to eat, because having some control over everyday decisions makes him much more willing to participate in routines.”} 

\revised{In contrast, some parents modified the home environment once to reduce recurring barriers, for example by placing a weighted blanket on the bed, pushing the bed into a corner, or posting small checklists in the bathroom ($N=26$). The following quote illustrates both forms of support: the parent made a one-time change to the shower while continuing to lay out toiletries before each routine:} ``\emph{I found that showering was difficult for my son partly because of the sound and feel of the water. I made it easier by switching to a quieter, gentler showerhead, helping wash his hair, keeping a towel nearby, and sometimes playing music or a podcast. I also laid out his underwear and toiletries beforehand so he had fewer things to remember or think about during the routine.}''
\revised{These two forms of support---recurring assistance provided with each routine and one-time modifications of the environment---informed the distinction between \helpwrap{Help actions} and \missionwrap{Missions} in \sysname{} (\autoref{sec:dr2}).}


\subsection{\revised{Routines Evolve as Parents Calibrate Tasks and Support to Children's Changing Needs}}
\label{sec:formative:evolve}

Parents frequently described routines as evolving over time rather than remaining fixed, which required them to revise the routines. After observing how routines unfolded, many families adjusted the timing of routines by starting earlier ($N=38$), broke difficult tasks into smaller steps ($N=20$), or modified the order of activities, such as starting with easier tasks or transitioning into calming activities before sleep ($N=12$): \emph{“When our bedtime routine became difficult again, I stepped back to identify exactly where things were breaking down. I realized the problem started after my son went to his room to change into pajamas, so we moved tooth brushing before pajamas instead. That small change removed the bottleneck and made the rest of the routine much easier.”} These findings suggest that parents continuously adjust routines by identifying barriers and modifying routines based on their children's changing needs.

\revised{Parents also adjusted the level of their support as children became more independent. Some parents described shifting from completing activities together toward doing other activities nearby ($N=7$) or periodically checking in ($N=7$): ``\emph{When my son was younger, I needed to sit right beside him while he worked. Now I usually just stay nearby while doing something else. If I leave him completely alone, he quickly loses focus or stops working altogether, so staying nearby is still essential.}'' These findings suggest that parents gradually adjusted the level of support they provided, shifting from active participation toward more intermittent supervision as children became more independent.}

Overall, parents described reflection as an iterative process of adjusting expectations ($N=26$) and collaboratively identifying new solutions ($N=8$) through trial and error: ``\textit{After years of trial and error, we finally found a morning routine that worked by simplifying it as much as possible. My son sleeps in clean school clothes, while I prepare his bag the night before, so he only needs to complete a few essential tasks in the morning.}'' 

\section{\sysname}\label{sec:system}
Informed by the findings from the formative study and prior literature on ADHD \revised{(\eg,~\cite{samniya2025conversations, neef2001assessment, hinshaw2015adhd, Pfiffner2014School, greene2019collaborative})}, we designed and developed \sysname{}, a collaborative routine management system for children with ADHD and their parents. The app consists of three modes: \textbf{Planning}, \textbf{Tracking}, and \textbf{Reflection}, with an \textbf{AI character}\footnote{For brevity, we use \sysname{} to refer to both the system and the AI character throughout the remainder of the paper.}---characterized as a customizable animal avatar---mediating the interactions in each mode. In this section, we first cover our design rationale and describe the system design as well as details of the computational pipelines and implementation. 

\subsection{Design Rationales}
    \ipstart{DR 1. Support child-centered collaborative routine management of planning, tracking, and reflection}\phantomsection{}\label{sec:dr1}
Our formative study showed that routine management is an ongoing process of planning, carrying out, and revising routines between children and parents, rather than simply tracking task completion. However, this \revised{places} considerable demands on sustained attention, real-time articulation of thoughts, and abstract reflection for some children with ADHD~\cite{samniya2025conversations}. \revised{We therefore anticipated that in routine management contexts, these demands could draw parents into a more directive role, inadvertently limiting children's autonomy.} To better preserve children's active participation, we designed the planning and reflection modes as conversations with a \revised{child}-friendly AI agent that scaffolds children's articulation and reflection and kept each session to approximately 20 minutes to reduce the attentional demands. Moreover, \sysname{} allows children to provide verbal responses before parents' input, which are automatically transcribed and displayed. 
Lastly, to motivate children to log and review routines, we employed a token-based reward system~\cite{coelho2015use} \revised{(see Reward setting under \autoref{sec:system:interface:planning})}. Additionally, children choose a social reward they want from their parent: a physical ritual (\eg{}, a high-five or a hug). This immediate reward addresses the potential problem of delayed reinforcement in the token economy, which \revised{is} especially \revised{challenging} for children with ADHD~\cite{neef2001assessment}.


\ipstart{DR 2. Leverage parents' supportive roles in routine management}\phantomsection{}\label{sec:dr2}
Our formative study indicated that routine management is a joint process that involves both children's actions and ongoing parental support. Rather than treating routines as a list of activities \revised{that} children need to complete, parents adjusted their support based on children's changing needs and progressively transferred responsibilities over time. Behavioral strategy literature also emphasized the importance of parents supporting children with ADHD~(\eg,~\cite{hinshaw2015adhd, Pfiffner2014School}). We therefore leveraged these complementary roles by representing parents' explicit contributions to routine planning and tracking.
%
Thus, \sysname{} involves both children and parents in the tracking process: children record their task completion, while parents track whether they provided the planned support. \revised{
We chose a tablet as a shared device for \sysname{} as both parents and children need to participate in tracking. A tablet is portable enough to be placed in a common space at home, such as the living room or kitchen, yet large enough for a child and parent to use together, unlike a parent's (or a child's) smartphone. This device choice was informed by our formative finding that families used tools in common areas for shared visibility. \revised{It is also consistent with prior work in which families kept a tablet-based home display in shared spaces such as a kitchen counter~\cite{silva2026familybloom, silva2026evaluating}.}}

\begin{table*}[t]
\sffamily\small
\def\arraystretch{1.4}\setlength{\tabcolsep}{0.3em}

\caption{Four routine components in \sysname{}, with their descriptions, examples, and tracking categories.}
\Description{}
\label{tab:components}

\begin{tabular}{!{\color{black}\vrule}l!{\color{lightgray}\vrule}m{33mm}m{43mm}m{52mm}|}
\hline
\rowcolor{tableheader}
\textbf{Component}                               & \textbf{Description} & \textbf{Example} & \textbf{Tracking Categories} \\
\hline
\taskwrap{Task}        & \textbf{Children}'s main activities that \revised{progress} the routine & \taskitem{Put homework in the backpack}       & \categorydone{}, \categoryskipped{}               \\
\arrayrulecolor{tablegrayline}\hline
\promisewrap{Promise}  & Agreed-upon
commitments about \textbf{children}'s behavior                    &  \promiseitem{Check the list first when packing}      & \categorykept{}, \categorynotkept{}, \categoryna{}\newline{}(When the associated task is skipped)              \\ \hline
\helpwrap{Help action} & Recurring \textbf{parental} support intended to help children  & \helpitem{Check the list together}       & \categorydone{}, \categorynotdone{}, \categorynotnecessary{} (When the child completed the task independently)              \\ \hline
\missionwrap{Mission}  & One-time \textbf{parental} support to prepare for the routine & \missionitem{Put an instruction on the
fridge}       & Only completion or not;\newline{}independent from tracking  \\ \arrayrulecolor{black}\hline
\end{tabular}

\end{table*}

\ipstart{DR 3. Reflect children's task-specific challenges in tracker design and customization}\phantomsection{}\label{sec:dr3}
Formative study findings showed that parents frequently involved children in discussing challenges and revising routines to understand children's perspectives and create more personalized routines. Prior literature has similarly suggested that involving children in decision-making promotes autonomy, motivation, and engagement~\cite{greene2019collaborative}. Accordingly, during planning, \sysname{} asks \revised{children} about their challenges in carrying out specific tasks and uses LLM-based AI to suggest tailored parental support strategies. 
During reflection, \sysname{} also \revised{proactively suggests changes to \taskwrap{Tasks} and parental support (\ie{}, \helpwrap{Help actions}) based on children's tracking records and the challenges they encountered}. Through this iterative process, children and parents can adjust routines over time to better align with each child's needs and experiences in carrying out their tasks.


\subsection{Routine Components}

\sysname{} incorporates four trackable routine components (\autoref{tab:components}): \taskwrap{Tasks} and \promisewrap{Promises} assigned to children, and \helpwrap{Help actions} and \missionwrap{Missions} assigned to parents.
\begin{itemize}[leftmargin=*, itemsep=4pt, topsep=2pt]
    \item \textbf{\taskwrap{Tasks}} represent the main activities that children carry out within the routine's start--end window. Each \taskwrap{Task} is phrased as a concrete, bounded action. 
    \item \textbf{\promisewrap{Promises}} are agreed-upon commitments about children's own behavior while carrying out the associated \taskwrap{Task}. Unlike \taskwrap{Tasks}, which mark progress through the routine, \promisewrap{Promises} specify \textit{how} children carry out the task to support smooth task execution. 
    \item \textbf{\helpwrap{Help actions}} represent \textit{recurring} parental support intended to help children complete an associated \taskwrap{Task}. These actions may involve providing guidance or encouragement, or directly assisting with part of an activity that the child still struggles to carry out independently. 
    \item By contrast, \textbf{\missionwrap{Missions}} represent \textit{one-time} parental support activities to prepare for \taskwrap{Tasks} or \helpwrap{Help actions}, typically involving setting up or adjusting the environment to support the planned routine. Once a parent completes a \missionwrap{Mission}, they can record its completion directly from the Home screen \revised{(see \autoref{appendix:screens}-\circledigit{b})}, independently of routine tracking. 
\end{itemize}

\subsection{User Interface and Interaction with \sysname{}}
We describe the routine components and the three modes using a scenario involving a fictional boy with ADHD, \textit{\examplechildname{}}, and his mother, \textit{\exampleparentname{}}. The full walkthrough is presented in our supplementary video available at \projectweb{}.

\subsubsection{Initial Routine Planning}\label{sec:system:interface:planning}

\begin{figure*}[t]
    \centering
    \includegraphics[width=0.90\textwidth]{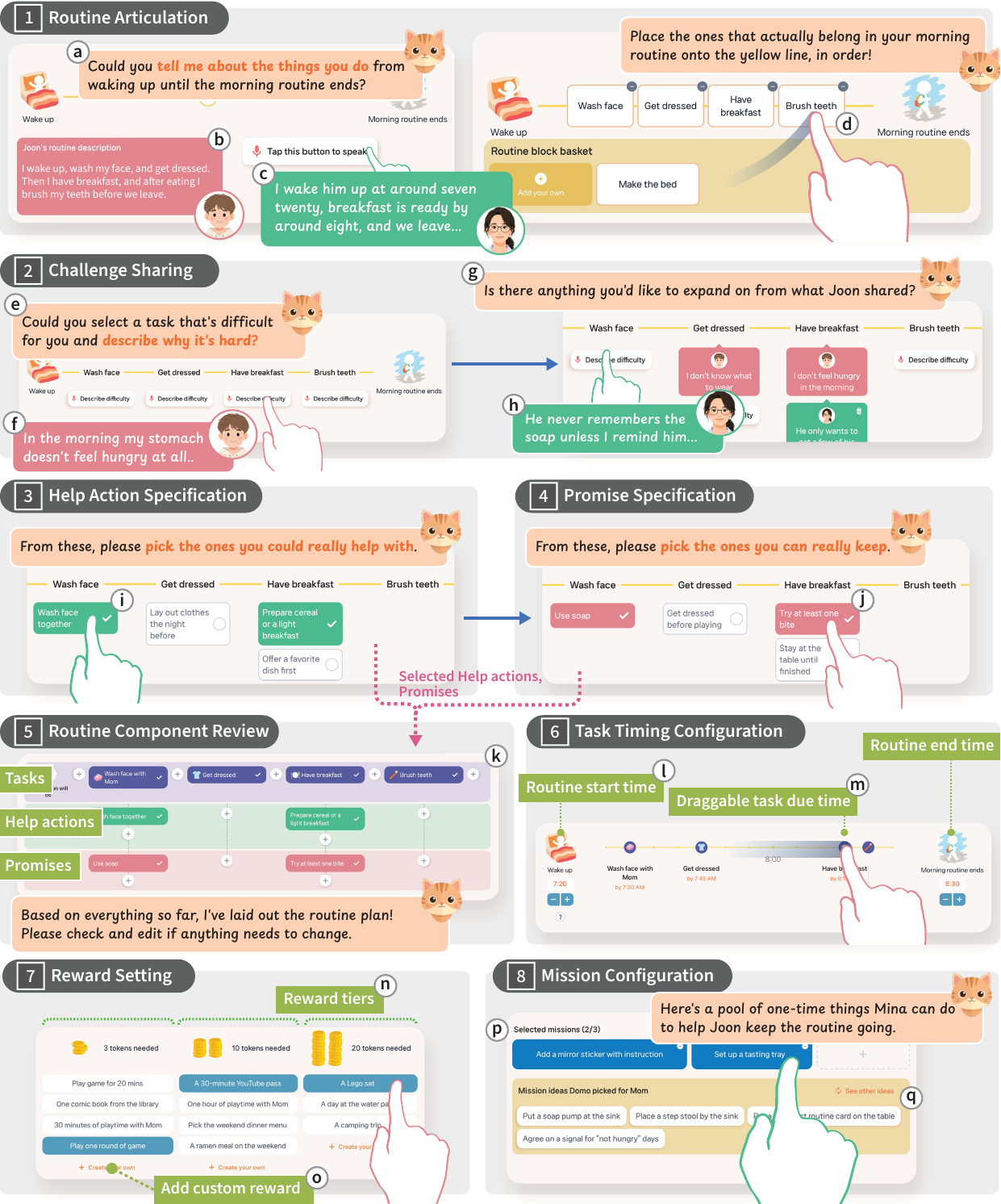}
    \caption{Key interaction flows of the routine planning process: \blackrectsmall{1} the dyad describes and clarifies their routine sequence; \blackrectsmall{2} the child and parent share their task-specific challenges one by one; \blackrectsmall{3}--\blackrectsmall{4} the dyad selects the AI-suggested \helpwrap{Help actions} and \promisewrap{Promises}; \blackrectsmall{5} the dyad reviews and finalizes the routine plan including \taskwrap{Tasks}; \blackrectsmall{6} the dyad adjusts due times of each \taskwrap{Task}; \blackrectsmall{7} the dyad configures rewards; and \blackrectsmall{8} the parent determines their \missionwrap{Missions}.}
    \label{fig:system:flow:planning}
\end{figure*}

\revised{\examplechildname{} and \exampleparentname{} first} choose which routine to plan: morning or evening. The dyad decides to plan the morning routine. \autoref{fig:system:flow:planning} illustrates the flow of the planning mode.

\ipstart{Routine \revised{Articulation} (\autoref{fig:system:flow:planning}-\blackrectsmall{1})}
Now \sysname{} asks the child--parent dyad to freely describe steps in \examplechildname{}'s morning routine, first inviting \examplechildname{} to verbally describe or type it (\circledigit{a}), then asking \exampleparentname{} to complement his description (\circledigit{b}) on the following screen (\circledigit{c}). 
Based on the descriptions, \sysname{} generates a set of step cards (\circledigit{d}) and asks the dyad to construct the routine sequence by dragging and dropping the cards onto the timeline in chronological order. 

\ipstart{Challenge Sharing (\autoref{fig:system:flow:planning}-\blackrectsmall{2})}
\sysname{} then elicits task-specific challenges from the dyad. It first asks \examplechildname{} to select a routine step that he finds challenging and add a note describing the associated challenge (\circledigit{e}). He says ``\textit{I don't feel hungry in the morning}'' for \selectionbox{Have breakfast} (\circledigit{f}) and ``\textit{I don't know what to wear}'' for \selectionbox{Get dressed}. \exampleparentname{} is then asked to add challenges she has observed (\circledigit{g}). She adds, ``\textit{He only wants to eat a few of his favorite foods},'' to \selectionbox{Have breakfast} and ``\textit{He forgets to use soap when washing his face}'' to \selectionbox{Wash face} (\circledigit{h}).

\ipstart{Help Action Specification (\autoref{fig:system:flow:planning}-\blackrectsmall{3})}
Based on the challenge notes, \sysname{} generates a recommended list of \helpwrap{Help actions} and asks \exampleparentname{} to select those she can help with (\circledigit{i}). She selects \helpitem{Wash face together} as \examplechildname{} says it sounds fun, thinking that it would motivate him. 
\exampleparentname{} also selects \helpitem{Prepare cereal or a light breakfast}, thinking that it could encourage \examplechildname{} to start eating breakfast.

\ipstart{Promise Specification (\autoref{fig:system:flow:planning}-\blackrectsmall{4})}
Taking into account both the challenge notes and  \helpwrap{Help actions} \exampleparentname{} selected, \sysname{} generates candidate \promisewrap{Promises} for \examplechildname{} (\circledigit{j}). He reviews the suggestions and selects those he finds fair and is willing to keep during the routine. He selects \promiseitem{Use soap} for \selectionbox{Wash face} and \promiseitem{Try at least one bite} for \selectionbox{Have breakfast}.

\ipstart{Routine Component Review (\autoref{fig:system:flow:planning}-\blackrectsmall{5})}
Based on the selected \helpwrap{Help actions} and \promisewrap{Promises}, \sysname{} generates a set of routine \taskwrap{Tasks}, mostly derived from the original routine sequence but revised where needed to reflect the other components. For example, the routine step \selectionbox{Wash face} is renamed \taskitem{Wash face with Mom} to reflect  \exampleparentname{}'s \helpwrap{Help action} of washing their faces together. 
In this step, all \taskwrap{Tasks}, their associated \helpwrap{Help actions}, and \promisewrap{Promises} are displayed together (\circledigit{k}), allowing the dyad to edit and finalize the routine components. 
 
\ipstart{Task Timing Configuration (\autoref{fig:system:flow:planning}-\blackrectsmall{6})}
With the finalized \taskwrap{Tasks}, \sysname{} guides the dyad through configuring the start and end times of the morning routine (\circledigit{l}), as well as the due time (\ie, target completion time) for each \taskwrap{Task}  (\circledigit{m}). \sysname{} first asks for the \textit{end time} of the routine, as this is often relatively intuitive  (\eg, when to leave for school). 
Based on the end time and estimated task durations, \sysname{} suggests the start time of the routine and the due time for each \taskwrap{Task} (\circledigit{m}). The dyad can also adjust the suggested due times by dragging the task icons.

\begin{figure*}[b]
    \centering
    \includegraphics[width=\textwidth]{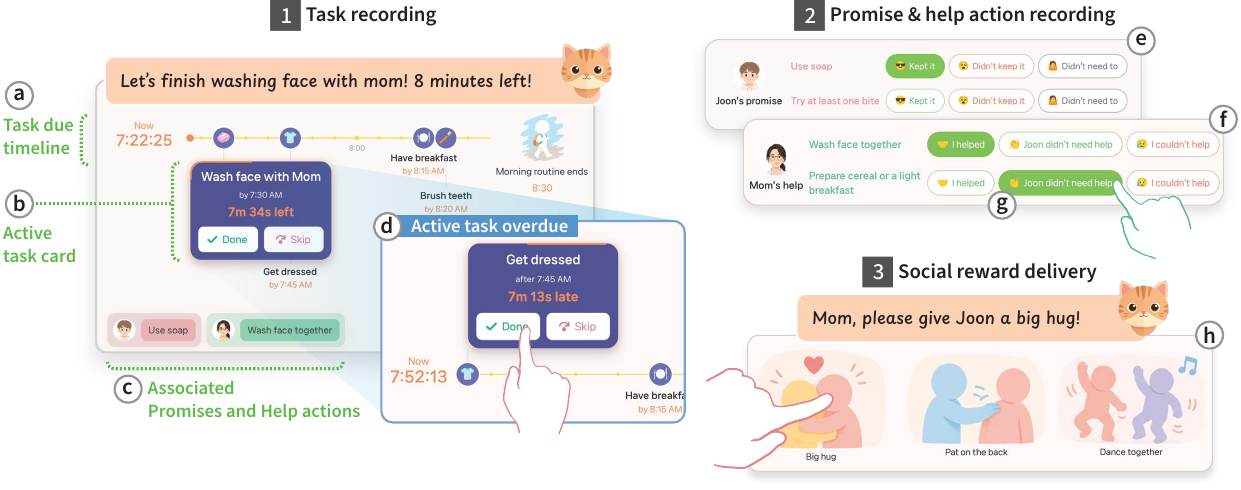}
    \caption{Key interaction stages \revised{in the} routine tracking mode. \blackrectsmall{1} The child records the completion of \taskwrap{Tasks} presented on a due timeline \circledigit{a}. A \taskwrap{Task} with the earliest due time is highlighted as an active card \circledigit{b}, and the associated \promisewrap{Promises} and \helpwrap{Help actions} are displayed together \circledigit{c}. \blackrectsmall{2} After recording all \taskwrap{Tasks}, the dyad reviews \promisewrap{Promises} \circledigit{e} and \helpwrap{Help actions} \circledigit{f} accordingly. \blackrectsmall{3} At the end of each tracking session, the child chooses one of three randomly presented social rewards involving a brief positive interaction with their parent.}
    \label{fig:system:flow:tracking}
\end{figure*}

\ipstart{Reward Setting (\autoref{fig:system:flow:planning}-\blackrectsmall{7})} 
\label{4.3.1:reward}
In this step, \sysname{} asks the dyad to jointly choose three rewards, one each from the low-cost (3 tokens), medium-cost (10 tokens), and high-cost (20 tokens) reward lists (\circledigit{n}). The three cost tiers are designed to make rewards attainable over different time horizons, with 3 tokens typically attainable within 2 days, 10 tokens within about a week, and 20 tokens within 2--3 weeks, as the child can earn two tokens for completing all the tasks (or one for partial), and three for the routine reflection. The initial options are preconfigured by \exampleparentname{}, but \examplechildname{} gets to choose one or create a new one after discussion. For example, \examplechildname{} finds \selectionbox{Play game for 20 mins} impractical because the time limit could interrupt an ongoing round, so he adds \selectionbox{Play one round of game} (\circledigit{o}).

%

\ipstart{Mission Configuration (\autoref{fig:system:flow:planning}-\blackrectsmall{8})}
\sysname{} invites \exampleparentname{} to choose up to three \missionwrap{Missions} from the generated suggestions (\circledigit{q}). Finding that none of the initial suggestions fit their situation, \exampleparentname{} presses the ``See other ideas'' button (\circledigit{q}) to see other suggestions and chooses \missionitem{Add a mirror sticker with instruction} and \missionitem{Set up a tasting tray} (\circledigit{p}).

\ipstart{Pledge}
As the final step of planning, \sysname{} presents the completed plan for the dyad to review together. Once they agree on the plan, \examplechildname{} and \exampleparentname{} each place a digital stamp by long-pressing their designated stamp area on the screen, formally confirming their shared agreement and respective commitments. \revised{(See \autoref{appendix:screens}-\blackrectsmall{B} for the actual screen.)}


\subsubsection{Routine Tracking}
\revised{\examplechildname{} can generally log his \taskwrap{Tasks} in real time within the start--end window of the routine. For late starts, \sysname{} allows the dyad to extend the end time, or log \taskwrap{Tasks} retrospectively, assuming the \taskwrap{Tasks} were already completed.
On the morning after planning, \sysname{} alerts \examplechildname{} and \exampleparentname{} that they can start the routine, and they open it right away.}

\begin{figure*}[b]
    \centering
    \includegraphics[width=\textwidth]{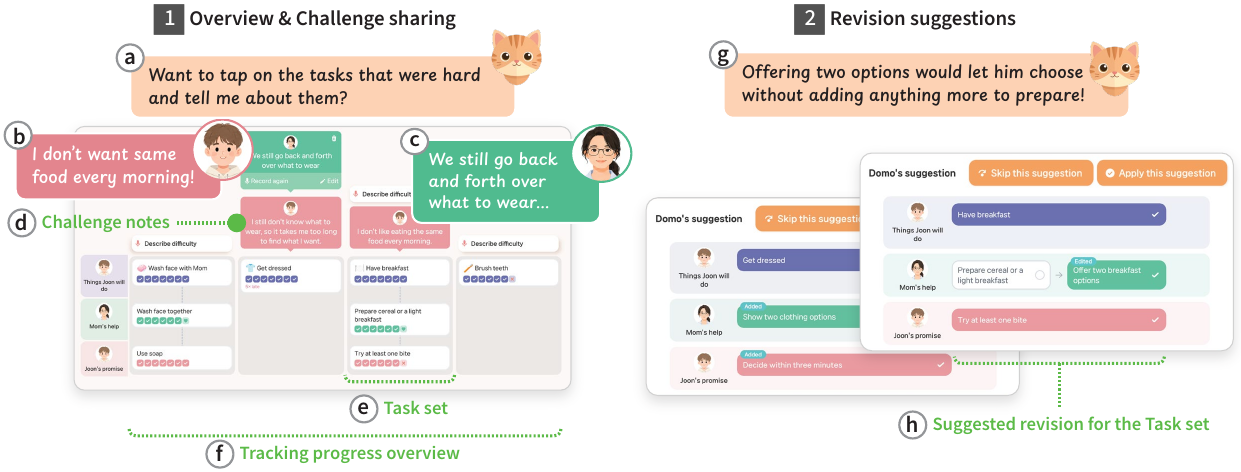}
    \caption{Key interaction stages in the routine reflection and revision mode. \blackrectsmall{1} The dyad reviews the tracking records \circledigit{f} and specifies any challenges they encountered during routines (\circledigit{b}, \circledigit{c}). \blackrectsmall{2} Based on the provided challenges as well as tracking records, \sysname{} suggests revisions to the current routine plan. The dyad reviews the suggestions and accepts or rejects them.}
    \label{fig:system:flow:revision}
\end{figure*}

\ipstart{Task Recording}
When \examplechildname{} starts the tracking mode (\autoref{fig:system:flow:tracking}-\blackrectsmall{1}), the screen displays the routine as a timeline, with each \taskwrap{Task} icon positioned according to its due time (\circledigit{a}). The currently active \taskwrap{Task} is expanded into a card (\circledigit{b}) showing the remaining time to complete it. The associated \promisewrap{Promise} and \helpwrap{Help action} are displayed at the bottom of the screen (\circledigit{c}). 

For the first task, \taskitem{Wash face with Mom}, \sysname{} speaks out loud, ``\texttt{\examplechildname{}, now it's time to wash face with Mom. Let's finish by 7:30 AM!}''
\examplechildname{} and \exampleparentname{} head to the bathroom together and \exampleparentname{} washes her face alongside \examplechildname{}. \examplechildname{} also uses soap, as he saw his promise \promiseitem{Use soap} on the screen. They then return to the tablet, where \examplechildname{} presses the \categorydone{} button (\circledigit{b}). 

When it is time for breakfast, \examplechildname{} says that he wants fried rice that \exampleparentname{} prepared for herself, so she does not need to prepare a separate light breakfast for him. \examplechildname{} and \exampleparentname{} continue through the rest of the routine.

\ipstart{Promise \& Help Action Review}
Upon completion of recording \taskwrap{Tasks}, \sysname{} presents the list of all \promisewrap{Promises} (\circledigit{e}) and asks \examplechildname{} to indicate whether he kept the promises. He marks all of his \promisewrap{Promises} as \categorykept{}, as he feels that he successfully followed them that day.
Turning to \exampleparentname{}, \sysname{} similarly presents all \helpwrap{Help actions} and asks her to review each (\circledigit{f}). As for \helpitem{Prepare cereal or a light breakfast}, she selects \categorynotnecessary{} (\circledigit{g}), as \examplechildname{} wanted a regular meal, not a light breakfast.

\ipstart{Token and Social Reward Delivery}
\sysname{} congratulates the dyad and awards tokens based on the completion of \taskwrap{Tasks}, regardless of whether they were completed after their due times. Since \examplechildname{} has completed all \taskwrap{Tasks} without skipping any, he is awarded two tokens. Finally, \sysname{} randomly presents three social reward activities---\textit{Big Hug}, \textit{Pat on the back}, and \textit{Dance together}---and asks \examplechildname{} to select one (\circledigit{h}). \examplechildname{} selects \textit{Big Hug}, and \sysname{} prompts \exampleparentname{}, ``\texttt{\exampleparentname{}, let's give him a big hug!}''

\subsubsection{Routine Reflection and Revision}\label{sec:system:interface:reviewing}
On the Home screen \revised{(see \autoref{appendix:screens}-\blackrectsmall{A})}, the ``Routine review'' button becomes active after the dyad has recorded the routine under the current plan for at least three days. After a week of tracking, \examplechildname{} and \exampleparentname{} sit down together with the tablet and initiate the routine reflection.

\ipstart{Progress Overview}
First, \sysname{} displays the progress overview (\autoref{fig:system:flow:revision}-\blackrectsmall{1}) of the routine, for each tracking component: \taskwrap{Tasks}, \promisewrap{Promises}, and \helpwrap{Help actions} (\circledigit{f}). \examplechildname{} and \exampleparentname{} briefly discuss how the past week has been. 

\ipstart{Challenge Sharing}
Next, \sysname{} asks the dyad to share any challenges that arose during the routine (\circledigit{a}). 
\sysname{} first invites \examplechildname{} to verbally describe any challenges he experienced. He adds ``\textit{I still don't know what to wear, so it takes me too long to find what I want.}'' for \taskitem{Get dressed} and ``\textit{I don't like eating the same food every morning.}'' for \taskitem{Have breakfast} (\circledigit{b}). \exampleparentname{} also adds a note ``\textit{We still go back and forth over what to wear}'' to \taskitem{Get dressed} (\circledigit{c}).

\ipstart{Revision Suggestions}
Based on their challenge notes and prior tracking records, \sysname{} generates suggestions for revising the existing plan, organized by each \taskwrap{Task} set (\circledigit{h}). \sysname{} presents the suggestions to the dyad one at a time, describing the rationale of the suggested revision (\circledigit{g}). For each suggestion, a revision comparison panel shows the current and proposed versions of the \taskwrap{Task}, \helpwrap{Help actions}, and \promisewrap{Promises} side by side. The dyad can choose whether to retain the current version or adopt the proposed revision for each component.
\sysname{} first suggests revising \helpitem{Prepare cereal or a light breakfast} to \helpitem{Offer two breakfast options}. \exampleparentname{} agrees that giving \examplechildname{} a choice may work better than preparing a predetermined breakfast in advance.
For the \taskitem{Get dressed} Task set, \sysname{} suggests adding \helpitem{Show two clothing options} for \exampleparentname{} and \promiseitem{Decide within three minutes} for \examplechildname{}. They approve the suggested revision.

\ipstart{Reviewing Routine Components}
The remaining stages are similar to those in the planning mode. After reviewing all revision suggestions, \sysname{} presents the revised routine again. \examplechildname{} and \exampleparentname{} further discuss and manually edit \promiseitem{Decide within three minutes} into \promiseitem{\textbf{Flip a coin} if we can't decide in 3 minutes}.

\ipstart{Task Timing Configuration}
Next, \sysname{} presents the same timing configuration interface used in the planning mode, with the suggested timing values updated to reflect changes to the Task sets and patterns in prior \taskwrap{Task} completion times. For example, because \taskitem{Get dressed} was frequently completed after its due time, \sysname{} increases its estimated duration and consequently moves the suggested routine start time five minutes earlier. The dyad can review them and further adjust the timing. 

\ipstart{Reward Configuration}
\sysname{} then presents the current reward lists and gives the dyad an opportunity to revise them. Because \examplechildname{} is satisfied with the current rewards, the dyad simply proceeds without making any changes.

\ipstart{Mission Configuration}
\sysname{} also revisits \missionwrap{Missions}, excluding those already completed. \exampleparentname{} can generate a new set of suggestions and choose up to three additional \missionwrap{Missions}. From the newly generated suggestions, \exampleparentname{} chooses \missionitem{Create a breakfast choice board on the table}, which could make it easier to offer \examplechildname{} breakfast choices.

\ipstart{Pledge}
After completing the reflection, \sysname{} again guides the dyad through the same digital stamping procedure used in the planning process, confirming their agreement on the revised routine.

\begin{figure*}[t]
    \centering
    \includegraphics[width=\textwidth]{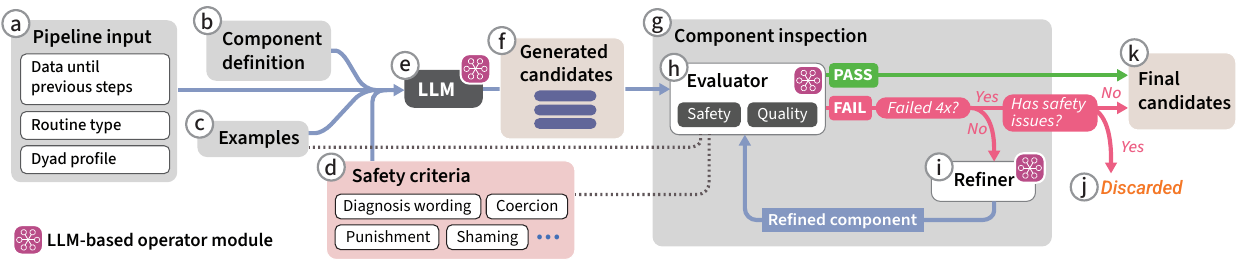}
    \caption{The generative pipeline for creating routine components. The pipeline takes the data collected in the previous planning steps, the routine type, and the dyad profile as input \circledigit{a}. An LLM \circledigit{e} generates candidate items \circledigit{f} based on the definition of the target component \circledigit{b}, examples hand-crafted by the research team \circledigit{c}, and safety criteria \circledigit{d}. Each candidate then goes through component inspection \circledigit{g}, where an evaluator \circledigit{h} assesses it against the safety and quality criteria. A failed item is revised by a refiner \circledigit{i} and reevaluated, for up to three refinement attempts. Items that still have safety issues are discarded \circledigit{j}, and the remaining ones are delivered to the dyad as final candidates \circledigit{k}.}
    \label{fig:system:pipeline:creation}
\end{figure*}

\subsection{Generative Pipelines}
\sysname{} incorporates LLMs across various parts of the system, ranging from lightweight operations such as cleaning up and summarizing users' spoken routine descriptions to more substantial functions such as generating suggestions for routine components and plan revisions. In this section, we describe generative pipelines for two major functions: generating routine components and suggesting revisions to routine plans.

\begin{figure*}[t]
    \centering
    \includegraphics[width=\textwidth]{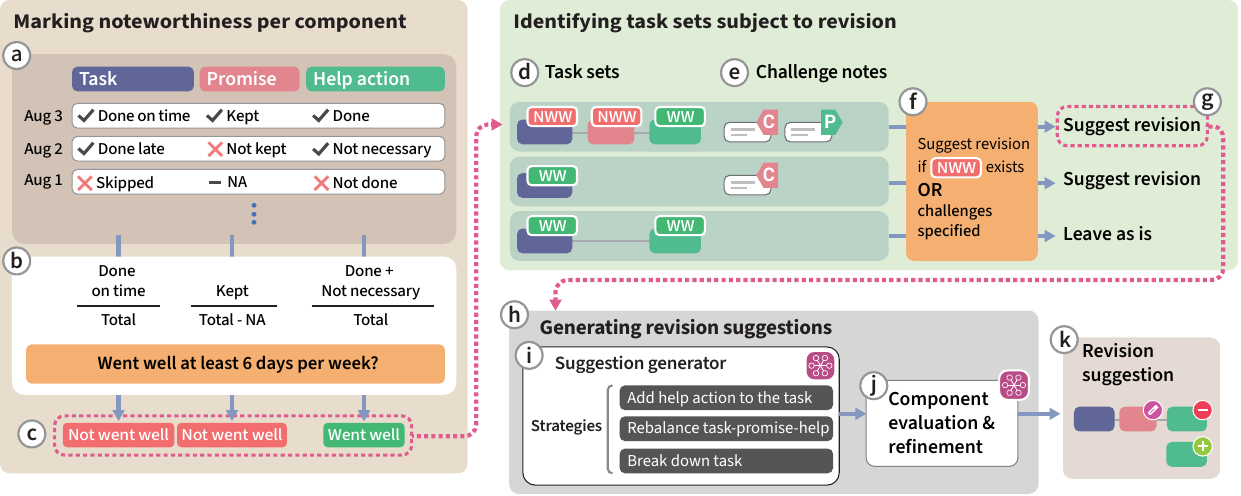}
    \caption{The generative pipeline for routine revision suggestions. From the tracking records of each \taskwrap{Task} set \circledigit{a}, the system computes how often each component met its success condition \circledigit{b} and marks it as \textit{went well} or \textit{not went well} \circledigit{c}. It then examines each  \taskwrap{Task} set \circledigit{d} together with the challenge notes shared by the dyad \circledigit{e}, and selects the set for revision if any component was marked as \textit{not went well} or any challenge note is attached to the set (\circledigit{f}, \circledigit{g}). For each selected set \circledigit{h}, a suggestion generator \circledigit{i} applies one of three revision strategies, and the generated items go through the same evaluation and refinement process \circledigit{j} used in the component generation pipeline before being presented to the dyad as a revision suggestion \circledigit{k}.}
    \label{fig:system:pipeline:revision}
\end{figure*}

\subsubsection{Routine Component Generation}
\autoref{fig:system:pipeline:creation} illustrates a generative pipeline shared by system operators used to generate the routine components (\taskwrap{Tasks}, \promisewrap{Promises}, \helpwrap{Help actions}, and \missionwrap{Missions}) in the routine planning process. 
The generators commonly use the identified routine sequence (\autoref{fig:system:flow:planning}-\circledigit{d}) and the challenges shared by the dyad (\autoref{fig:system:flow:planning}-\blackrectsmall{2}) in generation, along with other components collected in the previous stage of planning (\autoref{fig:system:pipeline:creation}-\circledigit{a})---\eg, \helpwrap{Help actions} are considered when generating \promisewrap{Promises}, while both are provided to \taskwrap{Task} generation. At each generation, an LLM~(\circledigit{e}) generates a set of suggested routine components based on an instruction prompt defining corresponding components~(\circledigit{b}\revised{; see \autoref{appendix:criteria:tasks}--\autoref{appendix:criteria:missions}}), examples hand-crafted by the research team for few-shot prompting~(\circledigit{c}), and safety considerations specifying content that should not be generated~(\circledigit{d}\revised{; see \autoref{appendix:criteria:safety}}). For example, the system must not reveal a child's ADHD diagnosis through suggested components (\eg, \taskitem{Take ADHD medication} as a \taskwrap{Task}), because some parents may not have disclosed the diagnosis to their children. The pipeline also avoids generating content that may embarrass the child in front of others (\eg, comparisons with siblings) or unnecessarily restrict the child's expression (\eg, \promiseitem{Stay quiet while Mom is talking} as a \promisewrap{Promise}). These safety considerations are intended to prevent the system from reinforcing control-oriented parental management or undermining children's autonomy in managing their routines.

The component definition instructions (\circledigit{b}) specify the scope, rationale, and quality criteria for each type of routine component. For example, the definition of \helpwrap{Help actions} draws on prior literature and findings from our formative study (\eg{}, body doubling~\cite{Eagle2024BodyDoubling}, providing choices). The instructions also impose practical constraints to support routine tracking. For example, they discourage generating actions as \taskwrap{Tasks} when those actions are highly likely to occur at the very end of the routine (\eg{}, \taskitem{Get into bed} for a bedtime routine or \taskitem{Leave home} for a morning routine), because their completion may not be feasibly recorded on the tablet before the routine ends.

To further ensure the quality and safety of the suggestions, the generated candidate items~(\circledigit{f}) undergo automated component inspection~(\circledigit{g}) before being delivered to the dyad. The evaluator module~(\circledigit{h}) assesses each item against the quality criteria specified in the component definition~(\circledigit{b}) and the safety criteria (\circledigit{d}) used during generation. If an item fails either evaluation, the refiner module~(\circledigit{i}) revises the item, which is then reevaluated. This refinement--evaluation cycle is repeated for up to three refinement attempts. If the item still fails after this process, it is discarded (\circledigit{j}) if it violates any safety criterion; if it fails only the quality evaluation, it is retained as a final candidate~(\circledigit{k}) despite the remaining quality issues. We note that user-edited or user-added component items undergo only the safety evaluation and are not automatically refined, preserving users' flexibility in customizing the routine components while preventing unsafe items from being introduced.

\subsubsection{Revision Suggestion Generation}
\autoref{fig:system:pipeline:revision} shows the pipeline for generating revision suggestions during the reflection process described in \autoref{sec:system:interface:reviewing}. 
For each \taskwrap{Task} set, the system first determines whether each component went well based on tracking records~(\circledigit{a}). We treat \categorydone{}, \categorykept{}, and \categorynotnecessary{} records as successful outcomes, while \taskwrap{Task} completions after their due time are not counted as successful (\circledigit{b}).
Based on these records, each component is marked as \textit{went well} when it meets its success condition on at least six days per week; otherwise, it is marked as \textit{not went well}~(\circledigit{c}).

The system then identifies \taskwrap{Task} sets that may benefit from revision~(\circledigit{d}). Alongside the record-based assessment, it incorporates challenge notes provided by the dyad in the challenge sharing stage~(\circledigit{e}). A \taskwrap{Task} set is selected for revision when at least one of its components is marked as \textit{not went well} or when any challenge note is associated with the set~(\circledigit{f}). 
The system then generates revision suggestions~(\circledigit{h}) for each selected \taskwrap{Task} set. The generator (\circledigit{i}) is instructed to apply one of three strategies: (1) adding \helpwrap{Help actions} to the \taskwrap{Task}; (2) rebalancing the roles of the \taskwrap{Task}, \promisewrap{Promise}, and \helpwrap{Help action}; or (3) breaking down the \taskwrap{Task} into smaller steps. These strategies were derived from established guidelines for ADHD parenting~\cite{hinshaw2015adhd, cooper2007applied} and findings from our formative study. The generated candidates also undergo the same inspection process used during routine planning~(\autoref{fig:system:pipeline:creation}-\circledigit{g}). The resulting suggestions (\circledigit{k}) are presented to the dyad for reflection.

\subsection{Implementation}
\sloppy{We implemented the core system of \sysname{} in Python with FastAPI~\cite{FastAPI}. The LLM-infused pipelines were built with LangChain~\cite{LangChain} and OpenAI's GPT APIs~\cite{openai}. All generative pipelines---including AI messaging, routine component generation, and evaluation---used the \texttt{gpt-5.6-luna} model (reasoning effort set to \texttt{none}; temperature of 0.7 for generation and refinement, and 0 for evaluation), whereas \texttt{gpt-audio-1.5} transcribed and summarized user utterances. 
To protect privacy-sensitive data, we used OpenAI's Enterprise API Platform\footnote{https://openai.com/enterprise-privacy/}, which neither trains on nor retains our input text and audio. 
All user interactions, intermediate outputs from the computational pipelines, and tracking data were stored in a PostgreSQL~\cite{PostgreSQL} database.
}

The \sysname{} app was implemented as a cross-platform application for both iPad and Android tablets using React Native~\cite{ReactNative} and TypeScript~\cite{TypeScript}. The app communicates with the server via REST APIs. The \sysname{} avatar's spoken messages were synthesized into audio on the server using the Typecast text-to-speech API~\cite{Typecast} and sent to the app for playback. For each animal avatar, we predefined a distinct voice profile and synthesis parameters.
\section{Deployment Study}
\begin{figure*}[t]
    \centering
    \includegraphics[width=\textwidth]{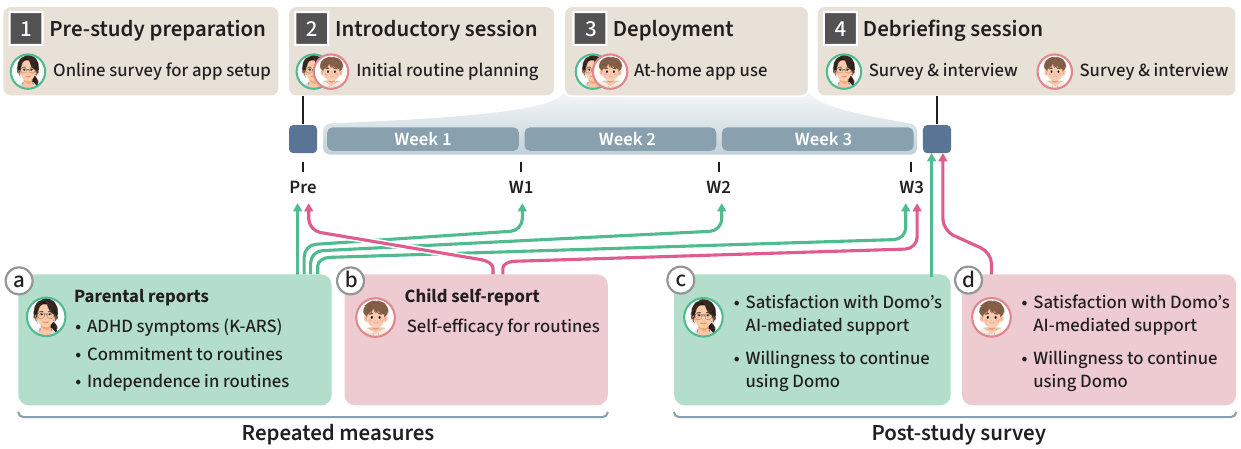}
    \caption{\revised{Overview of the deployment study procedure, participant activities, and measures. We collected parental reports (\circledigit{a}) four times---before the deployment and at the end of each week---and children's self-efficacy ratings (\circledigit{b}) twice, before and after the deployment. In the debriefing session, parents and children also completed post-study surveys (\circledigit{c} and \circledigit{d}).}}
    \label{fig:deployment:procedure}
\end{figure*}

To examine how children with ADHD and their parents used \sysname{} in their everyday lives, we conducted a three-week field deployment study with 16 child--parent dyads in South Korea. The study protocol was approved by the Institutional Review Board of the Korean Ministry of Health and Welfare. \revised{\autoref{fig:deployment:procedure} illustrates the study procedure (\autoref{sec:deployment:procedure}) and the survey measures (\autoref{sec:deployment:measures}).}

\providecommand{\child}[1]{\textbf{C#1}}
\providecommand{\parent}[1]{\textbf{P#1}}

\begin{table*}[t]
\sffamily\small
\def\arraystretch{1.2}\setlength{\tabcolsep}{0.2em}

\caption{Demographics of the 16 child--parent dyads in our deployment study. All participating parents were mothers. The ADHD Diagnosis column reports the year and month of the children's ADHD diagnosis. Check marks under \textbf{Routine Support Strategies Tried} indicate the approaches parents reported having already used to support their child's daily routines before the study, coded from parents' open-ended responses. \textit{Direct Help} refers to the parent performing or co-performing a routine task with the child, whereas \textit{Reminding} refers to verbal prompts to start or continue a task.}
\Description{This table summarizes the 16 child--parent dyads in the deployment study. The left block lists each child with ADHD (alias C1--C16), their age and gender, and the year and month of their ADHD diagnosis. The middle block lists the corresponding parent (alias P1--P16), their age and relation to the child (all mothers), their highest education level, and their occupation. The right block contains six narrow columns labeled Alarms, Timers, Checklists, Rewards, Direct Help, and Reminding, which together form the Routine Support Strategies Tried group; a shaded check mark indicates that the parent reported having already used that strategy before the study, and a blank cell indicates it was not reported. Across the 16 dyads, Reminding was reported most often (10 dyads), followed by Rewards (7), Checklists (6), Direct Help (6), Timers (5), and Alarms (4). Each row compiles all information for one dyad.}
\label{tab:participants}

\begin{tabular}{%
!{\color{black}\vrule}c!{\color{lightgray}\vrule}%
c!{\color{lightgray}\vrule}%
c!{\color{gray}\vrule}%
c!{\color{lightgray}\vrule}%
c!{\color{lightgray}\vrule}%
>{\centering\arraybackslash}m{26mm}!{\color{lightgray}\vrule}%
>{\raggedright\arraybackslash}m{50mm}!{\color{gray}\vrule}%
*{6}{>{\centering\arraybackslash}m{6mm}}!{\color{black}\vrule}}
\hline
\rowcolor{lightgray}
\multicolumn{3}{!{\color{black}\vrule}l!{\color{gray}\vrule}}{\cellcolor{lightgray}\textbf{Children with ADHD}} &
\multicolumn{10}{l!{\color{black}\vrule}}{\cellcolor{lightgray}\textbf{Parents (all mothers)}}\\
\arrayrulecolor{lightgray}\hline
\rowcolor{tableheader}
& & & & & & &
\multicolumn{6}{c!{\color{black}\vrule}}{\cellcolor{tableheader}\textbf{Routine Support Strategies Tried}}\\
\rowcolor{tableheader}
\cellcolor{tableheader}\multirow{-2}{*}{\textbf{Alias}} &
\cellcolor{tableheader}\multirow{-2}{*}{\shortstack{\textbf{Age}\\\textbf{(Gender)}}} &
\cellcolor{tableheader}\multirow{-2}{*}{\shortstack{\textbf{ADHD}\\\textbf{Diagnosis}}} &
\cellcolor{tableheader}\multirow{-2}{*}{\textbf{Alias}} &
\cellcolor{tableheader}\multirow{-2}{*}{\textbf{Age}} &
\cellcolor{tableheader}\multirow{-2}{*}{\shortstack{\textbf{Highest}\\\textbf{Education}}} &
\cellcolor{tableheader}\multirow{-2}{*}{\textbf{Occupation}} &
\rothead{Alarms} & \rothead{Timers} & \rothead{Checklists} &
\rothead{Rewards} & \rothead{Direct Help} & \rothead{Reminding} \\
\arrayrulecolor{black}\hline

\child{1} & 12 (Boy) & 2023.03 & \parent{1} & 40 & Bachelor's & Homemaker
& \tickcell & & \tickcell & & \tickcell &
\\ \arrayrulecolor{tablegrayline}\hline
\child{2} & 9 (Boy) & 2024.05 & \parent{2} & 48 & PhD & Full-time Food Researcher
& & & & & \tickcell & \tickcell
\\ \hline
\child{3} & 7 (Boy) & 2026.06 & \parent{3} & 43 & High School & Homemaker
& & & \tickcell & & & \tickcell
\\ \hline
\child{4} & 10 (Boy) & 2022.12 & \parent{4} & 47 & Bachelor's & Freelance Instructor
& \tickcell & \tickcell & & \tickcell & & \tickcell
\\ \hline
\child{5} & 8 (Boy) & 2023.12 & \parent{5} & 35 & Bachelor's & Self-employed Business Owner
& & \tickcell & & \tickcell & \tickcell &
\\ \hline
\child{6} & 7 (Boy) & 2025.05 & \parent{6} & 48 & Bachelor's & Freelance Pilates Instructor
& & & & & & \tickcell
\\ \hline
\child{7} & 10 (Boy) & 2021.10 & \parent{7} & 41 & Master's & Freelance Art Instructor
& & & & & & \tickcell
\\ \hline
\child{8} & 11 (Girl) & 2022.12 & \parent{8} & 40 & Master's (in~progress) & Full-time Literacy Education Specialist
& & \tickcell & \tickcell & & &
\\ \hline
\child{9} & 9 (Boy) & 2024.09 & \parent{9} & 39 & Bachelor's & Full-time Employee
& & & & & & \tickcell
\\ \hline
\child{10} & 12 (Boy) & 2024.12 & \parent{10} & 40 & Master's (in~progress) & Full-time Arts and Cultural Administrator
& & & \tickcell & \tickcell & \tickcell &
\\ \hline
\child{11} & 9 (Boy) & 2024.11 & \parent{11} & 46 & Bachelor's & Homemaker
& & \tickcell & & \tickcell & \tickcell & \tickcell
\\ \hline
\child{12} & 9 (Girl) & 2026.05 & \parent{12} & 45 & Bachelor's & Full-time Foreign Language Instructor
& \tickcell & & \tickcell & & \tickcell &
\\ \hline
\child{13} & 7 (Boy) & 2025.06 & \parent{13} & 41 & Bachelor's & Part-time Piano Instructor
& \tickcell & \tickcell & & \tickcell & &
\\ \hline
\child{14} & 9 (Boy) & 2026.02 & \parent{14} & 44 & Bachelor's & Homemaker
& & & & \tickcell & & \tickcell
\\ \hline
\child{15} & 9 (Girl) & 2026.01 & \parent{15} & 45 & Bachelor's & Homemaker
& & & \tickcell & & & \tickcell
\\ \hline
\child{16} & 9 (Girl) & 2025.06 & \parent{16} & 41 & Master's & Full-time Public Health Professional 
& & & & \tickcell & & \tickcell
\\ \arrayrulecolor{black}\hline

\end{tabular}%

\end{table*}

\subsection{Participants}
We recruited child--parent dyads who met the following eligibility criteria: (1) the child was 6 to 12 years old and had been diagnosed with ADHD; (2) the participating parent or primary caregiver was at least 18 years old and able to track a routine using \sysname{} with the child; and (3) the household had a stable Wi-Fi connection.
We advertised the study on social media and in online communities for parents of children with ADHD. A local child development center in South Korea, with which one author was affiliated, also distributed the study flyer to potentially eligible families. Additional participants were recruited through snowball sampling.

A total of 16 child--parent dyads participated in the study. \autoref{tab:participants} summarizes their demographic characteristics. The children (\child{1}--\child{16}; 12 boys and 4 girls) were aged between 7 and 12 years ($M=9.19$). The parents (\parent{1}--\parent{16}; all mothers) were aged between 35 and 48 years ($M=42.69$), and all identified themselves as the child's primary caregiver. About two-thirds of the parents (11/16) were engaged in paid work alongside their caregiving responsibilities.

For compensation, each dyad received 250,000 KRW (approximately 168 USD) for completing the study. To ensure natural engagement, we did not tie compensation to tracking activity.

\subsection{Procedure}\label{sec:deployment:procedure}
The study consisted of four phases: (1) pre-study preparation, (2) an introductory session and tracker creation, (3) a three-week deployment of \sysname{}, and (4) a debriefing session.

\ipstart{Pre-study Preparation \revised{(\autoref{fig:deployment:procedure}--\blackrectsmall{1})}} Before the introductory session, 
we collected information from parents via an online survey to preconfigure \sysname{} for each dyad, such as candidate rewards that the child could redeem using tokens. Parents provided two or three options for each of the three reward categories: low-cost (3 tokens), medium-cost (10 tokens), and high-cost (20 tokens) rewards to discuss with their child during routine planning.

We also configured the study tablet (Samsung Galaxy Tab S11; 11-inch AMOLED display, $1600 \times 2560$ pixels, 274 PPI) and installed \sysname{} before meeting each dyad. 

\ipstart{Introductory Session \& Routine Planning Using \sysname{} \revised{(\autoref{fig:deployment:procedure}--\blackrectsmall{2})}} 
The first author met each child and parent at their preferred location (their home or our office), explained the study procedures, and obtained written consent from the parent and written assent from the child.
\revised{The child and parent then completed separate surveys for the pre-deployment measures: parental reports on the child's routine management and ADHD symptoms (\autoref{fig:deployment:procedure}--\circledigit{a}, \texttt{Pre}) and a child self-report of self-efficacy for routines (\autoref{fig:deployment:procedure}--\circledigit{b}, \texttt{Pre}). The parent survey also collected demographic information.} 


After completing the surveys, the child and parent used \sysname{} together to plan the routine they would track during the deployment. We video-recorded their interactions with \sysname{} during this planning activity. 
Once they had completed the planning process, the researcher \revised{guided them on how to use the tablet at home and instructed them to place it in a shared space, such as the living room or kitchen, so that both could access it.}

\ipstart{Deployment \revised{(\autoref{fig:deployment:procedure}--\blackrectsmall{3})}}
Participants chose to track either a morning or an evening routine. Those who selected an evening routine began tracking on the day of the introductory session, whereas those who selected a morning routine began the following day. Participants were instructed to use \sysname{} to track their selected routine once per day for 21 consecutive days. At the routine start time set during planning, \sysname{} sent a notification through the tablet device.

\revised{Parents completed parental reports at the end of each week (\autoref{fig:deployment:procedure}--\circledigit{a}, \texttt{W1}--\texttt{W3}), and children completed the self-efficacy measure at the end of the final week (\autoref{fig:deployment:procedure}--\circledigit{b}, \texttt{W3}), all via online surveys.}



\ipstart{Debriefing \revised{(\autoref{fig:deployment:procedure}--\blackrectsmall{4})}}
Following the three-week deployment, each dyad participated in a debriefing session, in their home, at our office, or remotely via Zoom. The session consisted of post-study surveys \revised{(\circledigit{c} and \circledigit{d})} followed by exit interviews with the child and parent. \revised{We interviewed the parent and child separately to reduce the likelihood that one participant's presence would influence the other's responses, while allowing the dyad to choose whether the parent stayed near the child during the child interview.}

We interviewed the parent first, followed by the child. The parent interview questions asked about their overall experience with routine tracking, changes in the child's routine during the deployment, useful features and opportunities for improvement, challenges encountered while using \sysname{}, changes in routines and rewards over time, and their interest in continuing to use \sysname{}.

The child interview questions asked about their overall tracking experience, perceptions of social rewards and the other rewards redeemed using tokens, experiences with the routine revision process, perceived benefits of and challenges associated with using \sysname{}, and suggestions for improving \sysname{} to better support them in completing their routines.

\subsection{\revised{Survey Measures}}\label{sec:deployment:measures}
\begin{revisedenv}
We collected both repeated and post-study survey measures from participants. For the repeated measures, parents completed parental reports (\autoref{fig:deployment:procedure}--\circledigit{a}) on (1) the \textbf{child's commitment to completing routines} (see \autoref{appendix:survey:commitment}) and (2) the \textbf{child's independence level in completing routines} (see \autoref{appendix:survey:independence}), each consisting of five items rated on a five-point Likert scale, and (3) the \textbf{child's ADHD symptoms}, using 18 items rated on a four-point Likert scale from K-ARS~\cite{jang2007kars}, the Korean version of the ADHD Rating Scale--IV~\cite{dupaul1998adhd}. Parents completed these reports before the deployment and at the end of each week (\texttt{Pre}, \texttt{W1}, \texttt{W2}, and \texttt{W3} in \autoref{fig:deployment:procedure}). 

Children rated their \textit{self-efficacy for completing routines} before and after the deployment (\autoref{fig:deployment:procedure}--\circledigit{b}; see  \autoref{appendix:survey:selfefficacy}) using six five-point Likert items, which we developed following Bandura's guidance~\cite{bandura2006guide}. Following \citet{klasnja2011evaluate}, we used self-efficacy as an intermediate indicator of potential behavior change.

In the debriefing session, parents and children completed parallel versions of a post-study survey (\autoref{fig:deployment:procedure}--\circledigit{c} and \circledigit{d}). Each version consisted of five items assessing \textbf{satisfaction with \sysname{}'s AI-mediated support} (see \autoref{appendix:survey:exit:parents} for parents and \autoref{appendix:survey:exit:children} for children) and one item assessing \textbf{willingness to continue using \sysname{}} after the study (\ie, ``\textit{I want to keep using \sysname{}.}''), informed by the behavioral intention construct of the Technology Acceptance Model \cite{venkatesh2008technology}. All items used a five-point Likert scale.
\end{revisedenv}

\subsection{Analysis}

To examine participants' usage and engagement with \sysname{}, we conducted descriptive analyses of the interaction logs. We summarized the routine type (morning or evening), duration of the routine, number of days the routine was logged, logging times, and completion rates of individual routine components. To characterize how routine plans changed over time, we also summarized the number of routine reflections and the initial, added, deleted, and final counts of \taskwrap{Tasks}, \promisewrap{Promises}, and \helpwrap{Help actions}. The challenges reported by children and parents in the system were also coded and categorized to identify different types of challenges.

To examine the changes in survey measures over time, we used a paired \textit{t}-test to compare children's self-efficacy scores measured before and after the deployment. For the parents' weekly ratings of children's independence, commitment, and ADHD symptoms, we fitted separate mixed-effects models~\cite{Pinheiro2000MixedEffects}, with week as a categorical fixed effect and a random intercept for each participant. \revised{We conducted post-hoc pairwise comparisons between weeks from the estimated marginal means~\cite{emmeans} of each model, adjusting the \textit{p}-values for multiple comparisons using Tukey's method.}

\revised{We transcribed the introductory and debriefing sessions and conducted inductive thematic analysis~\cite{braun2006using} to identify themes among the responses. The first author open-coded the data from the first five dyads using ATLAS.ti Web \cite{atlas.ti_2026}. The codes were then moved to an online whiteboard, where we used affinity diagramming to identify initial themes across the codes. Three of the authors discussed and refined these codes and themes through an iterative process. Next, the first author coded the transcripts from the remaining 11 dyads. Finally, the full research team identified patterns across the themes through multiple peer-debriefing meetings. We present the qualitative and quantitative results together in the findings.}
\section{Findings} 

We present our findings on: (1) usage patterns and engagement; (2) children's growing independence and commitment to routines over time; (3) child--parent co-regulation of routines during planning, tracking, and reflection; (4) the AI character's role as a trusted companion and a mediator; and (5) general \revised{reactions} to \sysname{}. 

\subsection{Usage Patterns and Engagement}

\subsubsection{\revised{Routine Plans and AI Suggestions}}
In the initial planning, nine dyads selected a morning routine, whereas seven selected an evening routine. Dyads chose the routine they perceived as more challenging and for which they expected \sysname{} to be more helpful. The average duration of the morning routines was 109 minutes (1.8 hours), and that of the evening routines was 217 minutes (3.6 hours), indicating a much longer evening routine.

\begin{revisedenv}
On average, the initial plans consisted of 8.38 \taskwrap{Tasks} ($SD=1.45$), 3.06 \promisewrap{Promises} ($SD=1.61$), 2.19 \helpwrap{Help actions} ($SD=1.28$), and 2.56 \missionwrap{Missions} ($SD=0.89$) per dyad. Most of these items came from system suggestions: dyads selected 134 of 144 suggested \taskwrap{Tasks} (93.1\%), 40 of 96 \promisewrap{Promises} (41.7\%), 32 of 125 \helpwrap{Help actions} (25.6\%), and 41 of 299 \missionwrap{Missions} (13.7\%). 
Beyond selecting suggestions, three dyads edited the text of three selected suggestions (two \taskwrap{Tasks} and one \promisewrap{Promise}), and five dyads manually added 9 \promisewrap{Promises} and 3 \helpwrap{Help actions}.
\end{revisedenv}

\subsubsection{Routine Adjustment through Reflection}

Participants reflected on their routines an average of 3.38 times ($SD=2.06$) during the deployment (see \revised{\autoref{appendix:deployment:timeline} for each dyad's daily timeline}). \revised{Across these reflection sessions, the system proposed 135 revision suggestions (see \autoref{fig:system:flow:revision}-\circledigit{h}) in total ($avg.$ 8.44 per dyad, $SD=6.94$), of which 69 (51.1\%) were accepted ($avg.$ 4.31 per dyad, $SD=4.84$). Over the deployment, each dyad added 1.38 new \taskwrap{Tasks} on average ($SD=2.50$), removed 2.06 ($SD=2.74$), and modified 1.06 ($SD=1.88$). Each dyad also added 2.94 \promisewrap{Promises} ($SD=3.59$) and removed 3.12 ($SD=4.35$), added 3.69 \helpwrap{Help actions} ($SD=5.65$) and removed 3.00 ($SD=5.33$), and added 4.50 new \missionwrap{Missions} ($SD=5.03$).}

\revised{In debriefing, participants described several purposes for revising the routine plans, including} gradually adjusting the number of tasks assigned to the child (\parent{3}, \parent{4--9}, \parent{14}), personalizing the order or timing of tasks (\parent{4}, \parent{6}, \parent{7}, \parent{12}), and creating different routines for school days and vacations (\parent{1}, \parent{4--5}, \parent{8}, \child{2}, \child{8}). \revised{In particular,} several dyads reduced the number of \taskwrap{Tasks} to simplify their routines (\parent{2}, \parent{5--6}, \parent{8}, \parent{9}, \parent{14}), whereas others added tasks after observing that their children could successfully complete the existing routines (\parent{4}, \parent{7}). 

\subsubsection{Tracking Adherence}   

Throughout the three-week deployment period, participants showed consistently high tracking adherence. On average, participants tracked their routines on 20.31 of the 21 study days (96.7\%). They logged their routines in real time on an average of 16.69 days and retrospectively later the same day on 3.63 days. 

During the study, children completed 94.8\% ($SD=6.0\%$) of \taskwrap{Tasks} and kept 78.6\% ($SD=19.6\%$) of \promisewrap{Promises} on average. Parents helped 36.3\% ($SD=27.0\%$) and did not help 11.1\% ($SD=12.8\%$) of \helpwrap{Help actions} on average. 49.8\% ($SD=26.1\%$) of \helpwrap{Help actions} were not needed because the child carried out the \taskwrap{Tasks} without the parent's help. \revised{Parents also selected a total of 113 \missionwrap{Missions} (\textit{avg.} 7.06 per parent, $SD=5.40$), of which 72 (63.7\%) were completed.}

%

\subsection{Children's Growing Independence and Commitment to Routines over Time}

\begin{figure*}[t]
    \centering
    \includegraphics[width=\textwidth]{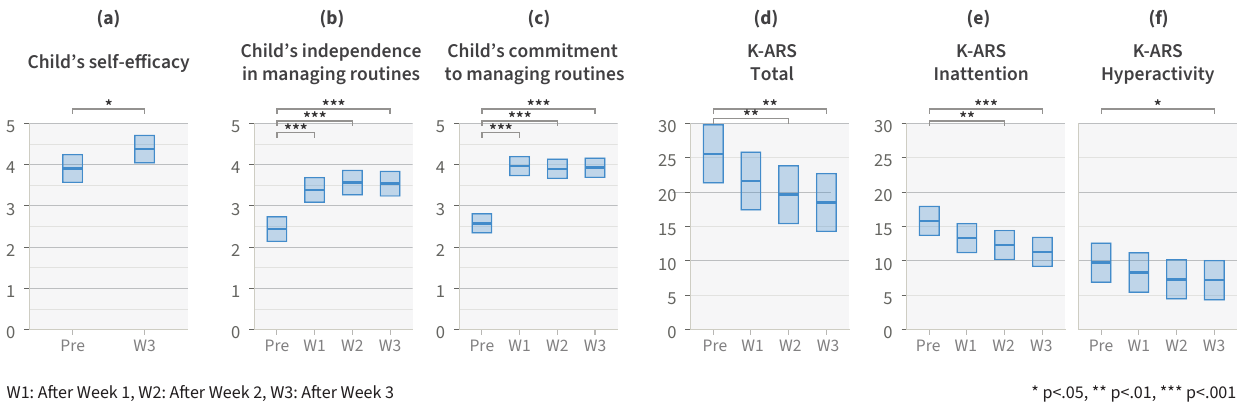}
    \caption{Participants' self-report measures collected multiple times across the deployment: (a) children's self-efficacy that children rated before and after the deployment; parent-rated children's independence (b) and commitment to routines (c) collected before the deployment and at the end of each week (W1, W2, and W3); and (d) the parent-rated children's ADHD symptoms on the K-ARS scale and its subscales in Inattention (e) and Hyperactivity (f). All y-axes denote the estimated means of the measurements at each time point.}
    \label{fig:results:selfreport}
    \labelphantom{fig:results:selfreport:efficacy}
    \labelphantom{fig:results:selfreport:independence}
    \labelphantom{fig:results:selfreport:commitment}
    \labelphantom{fig:results:selfreport:adhdtotal}
    \labelphantom{fig:results:selfreport:adhdinattention}
    \labelphantom{fig:results:selfreport:adhdhyperactivity}
\end{figure*}

Both survey and interview results indicated positive changes in children's routine management after using \sysname{}. \autoref{fig:results:selfreport} reports the estimated means of measures reported by children and parents. First, children's self-reported self-efficacy significantly increased from pre-study ($M=3.91, SD=0.80$) to post-study ($M=4.38, SD=0.45$), $t(15) = 2.85, p=.012^{*}$ (see \autoref{fig:results:selfreport:efficacy}). Parents' weekly ratings of children's \textit{independence} and \textit{commitment} to managing their routines  both significantly increased over time ($F(3, 45.00) =
21.60, p < .001^{***}$ for independence and $F(3, 45.00) = 54.43, p < .001^{***}$ for commitment). The average independence score \revised{increased} from 2.44 (95\% $CI [2.14, 2.74]$) before deployment to 3.54 ($CI [3.24, 3.84]$) after Week 3, and the average commitment score \revised{increased} from 2.57 ($CI [2.34, 2.81]$) to 3.92 ($CI [3.69, 4.16]$). The post-hoc pairwise comparisons between weekly scores revealed that both scores significantly increased after the first week of deployment and remained at similar levels throughout the study (see \autoref{fig:results:selfreport:independence}--\ref{fig:results:selfreport:commitment}).

The K-ARS ADHD symptom scale also declined gradually over the three-week period with the average total score (range: 0--54) decreasing from 25.56 ($CI [21.36, 29.77]$) before deployment to 18.50 ($CI [14.30, 22.70]$), $F(3,45.00)=6.38, p=.001^{**}$, a reduction of 27.6\% ($CI [13.9, 41.3]$) overall. The post-hoc pairwise comparisons indicated that the total score before deployment differed from those collected after Week 2 ($19.63, CI [15.42, 23.83], t(45)=3.42, p=.007^{**}$) and Week 3 ($18.50, CI [14.30, 22.70], t(45)=4.06, p=.001^{**}$) but not after Week 1 ($21.63, CI [17.42, 25.83], t(45)=2.27, p=.121$; see \autoref{fig:results:selfreport:adhdtotal}).
The two subscales followed the same trend but differed in how early it became reliable. \textit{Inattention} (range: 0--27) fell from 15.81 ($CI [13.70, 17.92]$) before deployment to 11.31 ($CI [9.20, 13.42]$) at Week 3, a reduction of 28.5\%; it differed from the pre-deployment score at Week 2 ($t(45)=3.57, p=.005^{**}$) and Week 3 ($t(45)=4.59, p<.001^{***}$), but not at Week 1 ($t(45)=2.55, p=.066$; see  \autoref{fig:results:selfreport:adhdinattention}). \textit{Hyperactivity} (range: 0--27) started lower and declined more slowly, from 9.75 ($CI [6.90, 12.60]$) to 7.19 ($CI [4.34, 10.04]$), a reduction of 26.3\%; only Week 3 differed from the pre-deployment score ($t(45)=2.70, p=.046^{*}$), and the earlier weeks did not ($p\geq.063$; see \autoref{fig:results:selfreport:adhdhyperactivity}). 
Below, we contextualize these quantitative trends with how children's routine-management behaviors changed over time.

\subsection{Child--Parent Co-Regulation of Routines during Planning, Tracking, and Reflection}

\subsubsection{Building Mutual Awareness of Routine Challenges}


\providecommand{\heatcellbase}[4]{
  \ifnum#4=0
    \textcolor{gray}{0}%
  \else
    \pgfmathtruncatemacro{\heatpct}{round(100*#4/#3)}%
    \edef\heatspec{#2!\heatpct!#1}%
    \expandafter\cellcolor\expandafter{\heatspec}%
    \textbf{#4}%
  \fi}
\providecommand{\heatchild}[2]{\heatcellbase{childcolor}{childdarkcolor}{#1}{#2}}
\providecommand{\heatparent}[2]{\heatcellbase{parentcolor}{parentdarkcolor}{#1}{#2}}

\providecommand{\hcCP}[1]{\heatchild{8}{#1}}    
\providecommand{\hcCR}[1]{\heatchild{6}{#1}}    
\providecommand{\hcCT}[1]{\heatchild{13}{#1}}   
\providecommand{\hcPP}[1]{\heatparent{5}{#1}}   
\providecommand{\hcPR}[1]{\heatparent{7}{#1}}   
\providecommand{\hcPT}[1]{\heatparent{12}{#1}}  

\begin{table*}[t]
\sffamily\small
\def\arraystretch{1.2}\setlength{\tabcolsep}{0.2em}

\caption{Types of routine challenges that children and parents shared with \sysname{} during the planning and reflection sessions, ordered by total frequency. Counts are the number of challenge notes. Each count column is shaded independently, with the most saturated cell marking that column's largest value.}
\Description{A table of twelve routine challenge types identified from the challenge notes that children and parents entered during DOMO's planning and review sessions. For each type the table gives a short description, one or two example quotes with the participant alias, and counts broken down by who shared it (children or parents) and when (planning session, review session, and their total), followed by a grand total. The count cells are shaded as a heatmap normalized within each column, so more saturated cells indicate larger values relative to the other rows of the same column; children's columns use a pink ramp and parents' columns a green ramp, matching the child and parent colours used elsewhere in the paper. The types, with their grand totals, are: physical or sensory barrier (15), task quality (12), cognitive difficulty (11), task initiation (10), attention regulation (9), low motivation (9), miscellaneous (8), time or contextual constraints (5), emotional challenge (1), planning difficulty (1), choice difficulty (1), and relational challenge (1). Children shared 39 notes in total (27 during planning, 12 during review) and parents shared 44 (27 during planning, 17 during review), for 83 notes overall. Children's notes concentrated on physical or sensory barriers, cognitive difficulty, and low motivation, whereas parents' notes concentrated on task quality, task initiation, and attention regulation.}
\label{tab:challenges}

\centering
\begin{tabular}{%
!{\color{black}\vrule}%
>{\raggedright\arraybackslash}m{23.5mm}!{\color{lightgray}\vrule}%
>{\raggedright\arraybackslash}m{37mm}!{\color{lightgray}\vrule}%
>{\raggedright\arraybackslash}m{59mm}!{\color{gray}\vrule}%
>{\centering\arraybackslash}m{6.5mm}!{\color{lightgray}\vrule}%
>{\centering\arraybackslash}m{6.5mm}!{\color{lightgray}\vrule}%
>{\centering\arraybackslash}m{6.5mm}!{\color{gray}\vrule}%
>{\centering\arraybackslash}m{6.5mm}!{\color{lightgray}\vrule}%
>{\centering\arraybackslash}m{6.5mm}!{\color{lightgray}\vrule}%
>{\centering\arraybackslash}m{6.5mm}!{\color{gray}\vrule}%
>{\centering\arraybackslash}m{6.5mm}!{\color{black}\vrule}}
\hline
\rowcolor{lightgray}
& & &
\multicolumn{3}{c!{\color{gray}\vrule}}{\cellcolor{lightgray}\footnotesize\textbf{Shared by Children}} &
\multicolumn{3}{c!{\color{gray}\vrule}}{\cellcolor{lightgray}\footnotesize\textbf{Shared by Parents}} &
\\
\arrayrulecolor{lightgray}\hline
\rowcolor{tableheader}
\cellcolor{tableheader}\multirow{-2}{*}{\textbf{Challenge type}} &
\cellcolor{tableheader}\multirow{-2}{*}{\textbf{Description}} &
\cellcolor{tableheader}\multirow{-2}{*}{\textbf{Example quote}} &
\rothead{\small Planning} & \rothead{\small Reflection} & \rothead{\small Total} &
\rothead{\small Planning} & \rothead{\small Reflection} & \rothead{\small Total} &
\rothead{\small Total}
\\ \arrayrulecolor{black}\hline

Physical, sensory barrier & Physical discomfort or sensory aversion &
``\textit{My pants feel too tight when I put them on.}''~(\child{4});
``\textit{I didn't like the taste of the toothpaste.}''~(\child{15})
& \hcCP{7} & \hcCR{6} & \hcCT{13} & \hcPP{1} & \hcPR{1} & \hcPT{2} & \textbf{15}
\\ \arrayrulecolor{tablegrayline}\hline

Task quality & Performing a task incompletely, hastily, or carelessly &
``\textit{[My child] washes his face too carelessly.}''~(\parent{4})
& \hcCP{0} & \hcCR{0} & \hcCT{0} & \hcPP{5} & \hcPR{7} & \hcPT{12} & \textbf{12}
\\ \hline

Cognitive difficulty & Difficulty understanding or knowing what to do &
``\textit{Even when I look at how to solve the problem and follow the steps, I still don't understand it well.}''~(\child{8})
& \hcCP{8} & \hcCR{3} & \hcCT{11} & \hcPP{0} & \hcPR{0} & \hcPT{0} & \textbf{11}
\\ \hline

Task initiation & Delaying or having difficulty with beginning a task &
``\textit{After waking up in the morning, [my child] stays lying on the sofa without getting dressed.}''~(\parent{7})
& \hcCP{0} & \hcCR{0} & \hcCT{0} & \hcPP{5} & \hcPR{5} & \hcPT{10} & \textbf{10}
\\ \hline

Attention regulation & Being easily distracted or having difficulty disengaging from a preferred activity to move on to the next task &
``\textit{[My child] is only supposed to use the computer for a set amount of time, but he wants to keep using it. It's a little difficult for him to stop.}''~(\parent{2})
& \hcCP{2} & \hcCR{0} & \hcCT{2} & \hcPP{5} & \hcPR{2} & \hcPT{7} & \textbf{9}
\\ \hline

Low motivation & Feeling lazy or bored about doing a task &
``\textit{I feel lazy about doing my hair every time I wake up in the morning.}''~(\child{7})
& \hcCP{6} & \hcCR{1} & \hcCT{7} & \hcPP{2} & \hcPR{0} & \hcPT{2} & \textbf{9}
\\ \hline

Miscellaneous & Not describing a specific challenge &
``\textit{[My child] doesn't pack his backpack.}''~(\parent{14})
& \hcCP{2} & \hcCR{0} & \hcCT{2} & \hcPP{5} & \hcPR{1} & \hcPT{6} & \textbf{8}
\\ \hline

Time, contextual constraints & Challenges with completing a task within a specific time &
``\textit{It was difficult because there was too little time to eat breakfast.}''~(\child{7})
& \hcCP{0} & \hcCR{2} & \hcCT{2} & \hcPP{3} & \hcPR{0} & \hcPT{3} & \textbf{5}
\\ \hline

Emotional challenge & Emotional escalation during routine &
``\textit{When eating breakfast did not go as planned, [my child] would cry and become irritated.}''~(\parent{6})
& \hcCP{0} & \hcCR{0} & \hcCT{0} & \hcPP{0} & \hcPR{1} & \hcPT{1} & \textbf{1}
\\ \hline

Planning difficulty & Difficulty organizing tasks &
``\textit{[My child] didn't check the calendar to figure out what to do.}''~(\parent{6})
& \hcCP{0} & \hcCR{0} & \hcCT{0} & \hcPP{1} & \hcPR{0} & \hcPT{1} & \textbf{1}
\\ \hline

Choice difficulty & Difficulty making a choice &
``\textit{It's difficult to choose what to wear.}''~(\child{12})
& \hcCP{1} & \hcCR{0} & \hcCT{1} & \hcPP{0} & \hcPR{0} & \hcPT{0} & \textbf{1}
\\ \hline

Relational challenge & Discomfort in child--parent relationship &
``\textit{My dad talks to me as if he's angry every day.}''~(\child{10})
& \hcCP{1} & \hcCR{0} & \hcCT{1} & \hcPP{0} & \hcPR{0} & \hcPT{0} & \textbf{1}
\\ \arrayrulecolor{black}\hline

\rowcolor{tableheader}
\multicolumn{3}{!{\color{black}\vrule}r!{\color{gray}\vrule}}{\cellcolor{tableheader}\textbf{Total}} &
\textbf{27} & \textbf{12} & \textbf{39} &
\textbf{27} & \textbf{17} & \textbf{44} & \textbf{83}
\\ \hline

\end{tabular}

\par\addvspace{4pt}
\end{table*}

Across the planning and reflection modes, the types of challenges children and parents mostly recognized and mentioned were different (see \autoref{tab:challenges}). While children mostly mentioned challenges related to physical and sensory barriers ({$N=13$}), cognitive difficulty ({$N=11$}), and low motivation ({$N=7$}), parents noted task quality issues ({$N=12$}), task initiation issues ({$N=10$}), and attention regulation ({$N=7$}) the most. This indicates that children and parents have different thoughts about children's challenges in carrying out tasks. 

Because routines were organized around challenges identified by children and parents, planning and reflection created recurring opportunities for dyads to discuss what made particular \taskwrap{Tasks} difficult. Children became better able to recognize their own challenges and request parental help when needed (\parent{2}, \parent{6}, \parent{11}, \parent{16}, \child{8}, \child{15}): ``\textit{Before using \sysname{}, when I did not understand something while studying, I would simply skip it or pretend that I understood. I liked that using \sysname{} helped me change this habit and think again about the things I found difficult.}'' (\child{8})



Parents similarly became more attentive to their children's challenges. Several parents were surprised to find out that their children could encounter difficulties with simple tasks such as wearing pants (\parent{4}), making a bed (\parent{6}), washing their face (\parent{9}), taking a shower (\parent{11}), and the taste of toothpaste (\parent{15}). As they reflected on their child's challenges during reflection, some parents also tried to make deliberate efforts to notice these difficulties (\parent{1--2}, \parent{11}, \parent{13}), and identify the underlying causes of the challenges (\parent{3--4}, \parent{13}). A parent noted, ``\textit{I began to feel much more compassion for my child. It made me think a lot about what I could do to help my child sleep better at night. I realized that I needed to address more fundamental issues.}'' (\parent{4})


AI-generated suggestions for parental support, including \helpwrap{Help actions} and \missionwrap{Missions}, helped parents to carry out strategies for responding to these challenges. Several parents reported encountering forms of support that they had not previously considered but that turned out to be useful and also applicable to other situations (\parent{2}, \parent{4--5}, \parent{11}, \parent{12}, \parent{14}): ``\textit{Our mornings were so hectic that I had never considered a simple solution like this. My child often drank directly from a water bottle while taking medication, which led to pills falling into the bottle or water spilling on their clothes. The AI suggestion to create a designated place for a cup was very helpful and even inspired me to create a designated place for the medication.}'' (\parent{4}; see \autoref{fig:mission:a})

\newlength{\missionimageheight} \setlength{\missionimageheight}{4.5cm}
\begin{figure*}[t]
    \centering

    \subcaptionbox{\label{fig:mission:a}}{%
        \includegraphics[height=\missionimageheight]{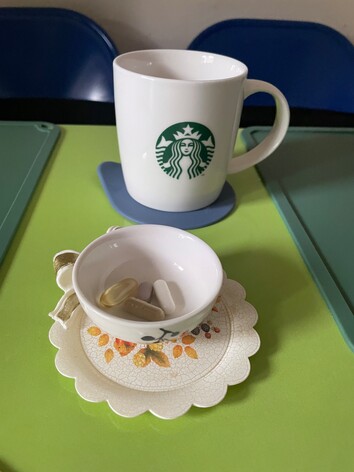}%
    }
    \hfill
    \subcaptionbox{\label{fig:mission:b}}{%
        \includegraphics[height=\missionimageheight]{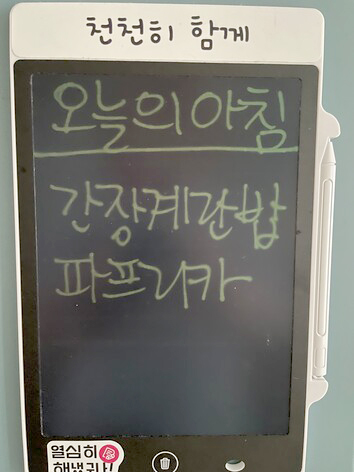}%
    }
    \hfill
    \subcaptionbox{\label{fig:mission:c}}{%
        \includegraphics[height=\missionimageheight]{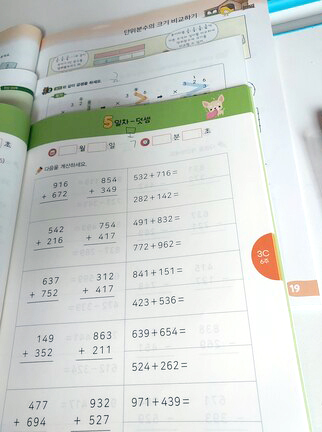}%
    }
    \hfill
    \subcaptionbox{\label{fig:mission:d}}{%
        \includegraphics[height=\missionimageheight]{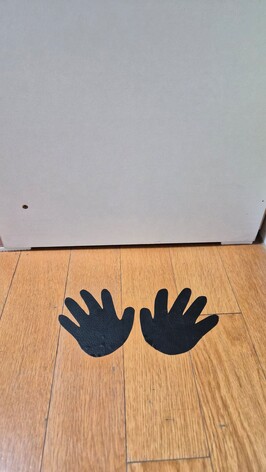}%
    }
    \hfill
    \subcaptionbox{\label{fig:mission:e}}{%
        \includegraphics[height=\missionimageheight]{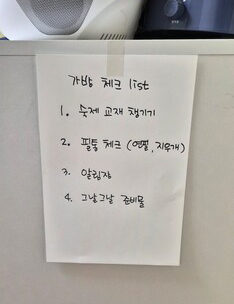}%
    }

    \caption{Photos of the completed missions shared by \parent{4} (a, b), \parent{9} (c), and \parent{14} (d, e). (a) places for a cup of water and medications; (b) breakfast menu options; (c) start pages opened for each homework assignment; (d) a place for putting a backpack; (e) backpack item list.}
    \label{fig:mission}
\end{figure*}

\subsubsection{Coordinating Parental Support during Routine Tracking}

Participants described most direct child--parent interaction during routine tracking as occurring when parents carried out \helpwrap{Help actions}. Assigning \helpwrap{Help actions} to specific \taskwrap{Tasks} established clearer boundaries around when and how parents should become involved. Making the parent's role explicit helped parents provide support more consistently (\parent{3}, \parent{10--11}), while records of completed \helpwrap{Help actions} prompted them to reflect on which tasks still required their involvement (\parent{3--4}). Children, in turn, reportedly became more aware and appreciative of the support they received rather than taking it for granted (\parent{11}, \child{5}, \child{11}). This awareness encouraged some children to attempt tasks more independently as parental support was gradually reduced (\parent{6}, \child{5}): ``\textit{We tried to minimize the parent help action as I tried more tasks and I was glad I could try doing things as much as I can.}'' (\child{5})

Parent \missionwrap{Missions} (one-time actions assigned to parents at the tracker level and completed independently of daily routine tracking) complemented these in-the-moment \helpwrap{Help actions} by prompting parents to prepare a more personalized environment for children's routines (\parent{2}, \parent{4}, \parent{5}, \parent{14}, \child{5}, \child{8}, \child{14}). Some \missionwrap{Missions} also involved coordinating with other family members, such as siblings or another parent, which helped create more consistent support for children's routine completion (\parent{2}, \parent{14}): ``\textit{The mission asking [the child's] dad and siblings not to repeatedly tell my child what to do was helpful. The younger sibling used to say things like, ‘Turn the computer off. Your time is up. Why are you still doing that?' Once the nagging stopped, my child felt less stressed, and their relationship improved.}'' (\parent{2})

\subsubsection{Aligning Expectations through Joint Reflection}

Through repeated reflections on routine, parents became more aware of the gaps between what they wanted their children to accomplish and what their children could do. Some parents regretted that they were asking too much of their child because of their own desires as parents and felt they needed to let go of them (\parent{3--6}, \parent{8}): ``\textit{Over time, I suggested reducing tasks to only a few essential ones because I thought too many would overwhelm my child. At first, I wanted my child to do this and that, but I realized that keeping only what was truly necessary made my expectations clearer and reduced the pressure on my child.}'' (\parent{8}) \parent{3} also pointed out that reducing tasks for children was eventually helpful for her, too: ``\textit{It felt like a process of adjusting the routine based on both my child's condition and my own, removing what we could while keeping the few things that had to be done. Through this process, we gradually created some basic boundaries for our routine.}'' The reflection process therefore supported an iterative calibration of parental expectations in relation to children's capabilities.

During the reflection, children were also actively involved in suggesting changes, such as adjusting the time for \taskwrap{Tasks} (\parent{4}, \parent{6}, \parent{12}, \child{16}), reordering \taskwrap{Tasks} to make the routine easier to follow (\parent{6--7}, \parent{11}, \child{5}), or revising rewards (\parent{4--6}, \parent{14}, \child{10}, \child{12}): ``\textit{My child said waking up early was too difficult. So we decided that he'll wake up a bit later, but remove playing piano because we'll then have less time in the morning before going to school.}'' (\parent{12}) These discussions made routine management an ongoing process of negotiating expectations and support rather than adhering to a fixed plan.

\subsection{AI Character's Role as a Trusted Companion and a Mediator}

\subsubsection{AI Character as a Trusted Companion for Children}

Children described the AI character as a trusted friend that helped them follow their routines (\child{2}, \child{4}, \child{9}, \child{14--15}). Post-study survey responses similarly indicated high levels of perceived helpfulness ($M=4.63, SD=0.62$; 11 strongly agreed and 4 agreed; \autoref{appendix:survey:exit:children}-(2)), trust in the character's guidance ($M=4.63, SD=0.81$; 13 strongly agreed; \autoref{appendix:survey:exit:children}-(1)), and willingness to continue engaging with the character ($M=4.63, SD=0.62$; 11 strongly agreed and 4 agreed; \autoref{appendix:survey:exit:children}-(3)). \revised{Children also rated the character as an appropriate mediator ($M = 4.56$, $SD = 0.63$; 10 strongly agreed and 5 agreed; \autoref{appendix:survey:exit:children}-(5)) and a neutral guide between themselves and their parents ($M = 4.44$, $SD = 0.73$; 9 strongly agreed and 5 agreed; \autoref{appendix:survey:exit:children}-(4))}. \child{14} noted, ``\textit{I felt like the character understood my feelings better and talked to me in a friendlier way over time, like a friend.}'' 


\subsubsection{AI Character as a Mediator for Parents}
\label{finding:role:parent}
Parents primarily perceived the AI character as a mediator between themselves and their children. In the post-study survey, parents rated \sysname{} highly for helping mediate child--parent interactions ($M=4.50, SD=0.63$; 9 strongly agreed and 6 agreed; \autoref{appendix:survey:exit:parents}-(5)) and serving as a neutral guide ($M=4.13, SD=0.89$; 6 strongly agreed and 7 agreed; \autoref{appendix:survey:exit:parents}-(4)). Their qualitative accounts revealed two recurring forms of mediation: \emph{moderator} and \emph{proxy agent}. When parents remained actively involved in tracking and revision, the AI character served as a \emph{moderator} that facilitated discussion and negotiation between themselves and their children. When parents took a more hands-off approach, it served as a \emph{proxy agent} that communicated parental expectations to their child.

Parents who viewed the AI character primarily as a \emph{moderator} remained actively involved in routine management by providing \helpwrap{Help actions}, completing \missionwrap{Missions}, and participating in social rewards. These parents emphasized the importance of direct parent--child interaction and valued how the AI character prompted them to discuss their perspectives (\parent{2}, \parent{4}, \parent{13}) and negotiate disagreements or conflicts (\parent{6--7}, \parent{11}). They recognized that their own expectations did not always align with what their children wanted to do, making agreement an important part of routine planning and revision. \parent{2} emphasized, ``\textit{The character was like a mediator. It did not simply go along with whatever you wanted, and having it between us created a buffer. Once we agreed on a plan together and the character confirmed it at the end, my child seemed to feel some responsibility for following it. It handled some of the back-and-forth that had been difficult when it was just the two of us using physical stickers, while still letting us make changes.}'' 

However, the system's emphasis on child agreement occasionally created tension. For instance, \parent{9} was dissatisfied when she could not add tasks such as homework without \child{9}'s agreement. \child{9} reflected, ``\textit{I didn't want to include homework in the morning because I was already busy doing other stuff before going to school,}'' whereas \parent{9} pointed out, ``\textit{I wanted to add homework to the morning routine because he's more focused after taking medication. But my child disagreed, and I felt very stressed about it. We eventually decided to change the rewards instead of adding it to the morning routine.}''  

Other parents adopted a more hands-off approach and relied on the AI character to communicate expectations and prompt their children on their behalf, like a \emph{proxy agent} (\parent{1}, \parent{5}, \parent{8--10}, \parent{14--16}). Accordingly, they wanted \sysname{} to provide more proactive support, such as reminding children more frequently (\parent{5}, \parent{7}). Some parents also envisioned extending the character's role to that of a counselor that could respond when children encountered concerns or difficulties while completing routine tasks (\parent{2}, \parent{4}). They envisioned that such support would allow children to manage their routines primarily with \sysname{}, thereby reducing the need for direct parental involvement and alleviating parents' burden.

\subsection{General Reactions to \sysname{}}

\subsubsection{Desire for More Flexible and Customized Routine Settings}

Although most participants were satisfied with \sysname{}'s overall configuration, some participants, particularly parents, wanted greater flexibility in tailoring routines to their schedules and circumstances. For example, parents wanted to configure weekday and weekend routines separately because some weekday \taskwrap{Tasks} could be omitted on weekends (\parent{2}, \parent{8}). Others wanted different routines for individual days because \taskwrap{Tasks} such as homework varied throughout the week (\parent{1}, \parent{9}, \parent{12}, \parent{15}).

Participants also identified opportunities to make the organization of \taskwrap{Tasks} more flexible. \sysname{} presented all \taskwrap{Tasks} in a single-level list, but some participants felt that tasks performed in the same location could be grouped together (\parent{4}, \parent{6}, \parent{9}). For example, kitchen-related \taskwrap{Tasks} such as eating breakfast, clearing dishes, drinking water, and taking medication were often completed consecutively before children marked them as complete. 



\subsubsection{Intentions for Adoption}

Participants expressed strong intentions to continue using \sysname{} after the study. \revised{In the post-study survey, both children ($M=4.63, SD=0.72$) and parents ($M=4.50, SD=0.63$) reported high willingness. In the exit interview, all children and all but two parents (\parent{1}, \parent{9}) stated that they wanted to keep using \sysname{}.} This interest also extended beyond self-reports:  nine children installed \sysname{} on their personal tablets and continued using it after the formal deployment (\child{2}, \child{4--8}, \child{11}, \child{14--15}). 


\section{Discussion}
\revised{In this section, we discuss design opportunities for AI-mediated routine management around four themes: the AI character's mediating roles and their risks, bridging child--parent perception gaps, adjusting parental support over time, and flexible co-tracking and co-reflection. We then describe the limitations of our study.} 

\subsection{Facilitating Child--Parent Co-Regulation with AI-mediated Routine Management} 

Our findings suggest that the AI character's mediating role varied with children's levels of independence across the stages of routine management: planning, tracking, and reflection. \revised{While we characterized these roles by parents' level of involvement in \autoref{finding:role:parent}, we interpret this involvement as partly reflecting how much support parents perceived their children needed, which could also be shaped by other factors such as parents' availability during the routine.} When children needed substantial parental support, the character's role as a moderator was particularly important during planning and reflection because it initiated and structured child--parent discussions. When children managed their routines more independently, support shifted toward helping them track \taskwrap{Tasks} on their own. In these cases, the character functioned more as a proxy agent, delivering reminders and guidance that parents might otherwise provide. Prior systems such as MOBERO~\cite{sonne2016changing} and CoolTaco~\cite{silva2023unpacking} demonstrated how structured \taskwrap{Tasks}, tracking, and rewards can support co-regulation in families of children with ADHD. Extending these studies, \sysname{} shows how an AI agent can take different interactional roles as responsibilities shift between children and parents across routine management stages.

These roles need not remain fixed. An AI agent could dynamically adapt its role as children's independence evolves~\cite{Cha2022-bd, cha2024shared, zhu2026scaffolding}. For younger children or those who are new to planning routines, the agent could provide structured guidance for children and parents to jointly discuss and reflect on their plans. As children become more familiar with their routines and require less parental support, the agent could gradually reduce its moderating role and shift toward acting as a proxy agent that supports independent tracking.

\revised{However, these opportunities come with potential risks. Children described the AI character as a trusted friend and rated their trust in its guidance highly, which may lead to over-trust in or emotional attachment to the agent. \sysname{} partly mitigated these risks by limiting the character to a structured workflow rather than open-ended conversation, with suggestions bounded by safety criteria (\autoref{appendix:criteria:safety}) and plans requiring both the child's and parent's agreement. Extending the agent toward more open-ended roles, such as the counselor-like role some parents envisioned, may increase these risks.}

\revised{Relatedly, children with ADHD are more vulnerable to problematic technology use than their peers~\cite{weiss2011screens, enagandula2018study}, and an AI agent could foster dependence rather than independence. Delegating co-regulation to a proxy agent may also reduce the direct child--parent interaction that many parents valued. Such systems should therefore be designed not to sustain reliance on the system, but to help children internalize their routines as the dyad gradually transfers responsibilities to the child. Some signs of this emerged in our study, such as \helpwrap{Help actions} that were no longer needed and children who felt they could keep their \promisewrap{Promises} without checking them. Building on such tracking records, AI-mediated routine management systems could proactively suggest fading out tracking and support for \taskwrap{Tasks} that children consistently manage on their own, while identifying new \taskwrap{Tasks} that children still find challenging.}

\subsection{Bridging Child--Parent Perception Gaps through Shared Visibility} 

Our findings highlight differences between how children and parents perceived children's challenges. Children were more attentive to physical, sensory, and cognitive barriers, whereas parents focused more on observable problems, such as poor \taskwrap{Task} quality or delayed initiation. These findings extend prior CPS-based research involving children with ADHD~\cite{johnson2012attention} and categorizations of children's challenges~\cite{wang2019reliability} by showing that children's and parents' perspectives can reveal different layers of routine difficulties.

Creating shared awareness of children's routine challenges could help bridge these child--parent perception gaps. Several parents came to recognize that seemingly simple \taskwrap{Tasks}, such as brushing teeth (\child{15}) or putting on pants (\child{4}), posed genuine challenges for their children. This recognition helped parents empathize with their children and consider the underlying causes of their difficulties. Systems could facilitate this reflection by eliciting \taskwrap{Task}-specific challenges from children and parents separately and making similarities and differences between their responses visible. For example, AI could generate a challenge checklist tailored to the child's characteristics and routine context. Children and parents could independently select the challenges they perceive, after which the system could highlight areas of agreement and discrepancy to support discussion and mutual understanding.

\revised{Such perception gaps can also extend to diverging preferences that lead to conflict. Although} many participants appreciated how \sysname{} mediated their interactions and reduced tensions, conflicts still arose when their preferences diverged (\eg{}, \parent{9} wanted to add homework before school, whereas \child{9} refused). Building on prior work that allowed children to discuss their concerns individually with a chatbot~\cite{seo2025enhancing}, future systems could enable children and parents to separately share their perspectives with the AI character before engaging in joint reflection. The character could then neutrally surface their concerns and suggest potential compromises, helping reduce conflict during subsequent child--parent discussions.

\subsection{Adjusting the Type and Level of Parent Support over Time}

Explicitly defining children's \taskwrap{Tasks} and parents' \helpwrap{Help actions} gave families a shared understanding of their responsibilities. Some parents initially expected more than their children could manage, while others discovered that their children were more capable than they had assumed. Through repeated reflection, families adjusted both children's \taskwrap{Tasks} and the level of parental support. This supported continued calibration between what parents wanted children to do and what children could currently do, aligning with research that points out the importance of parents' realistic expectations for effective parenting~\cite{sanders1999triple} and adjusting support through a dynamic and iterative process~\cite{wood1975study}.

In \sysname{}, the AI suggestions on \helpwrap{Help actions} and \missionwrap{Missions} during the planning and revision helped parents learn and ideate more ways to help the child. These suggestions could be further developed to highlight how children's level of independence grows or whether they need additional help from their parents. Furthermore, several children and parents appreciated the social reward at the end of tracking, as it facilitated a good relationship between them. These social rewards could also be personalized for each child based on their preferences. 

Although \sysname{} focused on one child and one parent, other caregivers and siblings sometimes took supportive roles in the child's routine. This indicates that routine management is embedded within a broader household context, consistent with prior work on family-based tracking and support~\cite{coiera2022family,pina2017personal,cha2025collaborative}. Future systems could represent these interdependent roles by distributing lightweight support actions among household members, such as asking siblings not to interrupt while the child is studying.

\subsection{Enabling Flexible Co-Tracking and Co-Reflection} 

While \sysname{} used a simple routine structure to reduce children's interaction burden, some parents wanted different schedules for weekdays and weekends or better grouping of \taskwrap{Tasks} by location (\eg{}, kitchen, bathroom). This presents a trade-off between flexibility and configuration complexity~\cite{kim2017omnitrack}. \revised{Prior work has similarly highlighted the temporality of family tracking. In FamilyBloom, families adapted their collaborative tracking across regular routines and crisis periods, maintaining a less intensive baseline during uneventful periods and scaling back sharing during disruptive life events~\cite{silva2026familybloom}. In another study, families of children with ADHD logged fewer mood entries on weekends, suggesting that systems could support different forms of weekend engagement~\cite{silva2026evaluating}. Our findings extend this perspective: beyond how much families engaged with tracking at different times, they wanted to vary what the routine contained, such as which \taskwrap{Tasks} were included on school days, weekends, and vacations. As routines were co-planned, such variations should also be negotiated by both the child and the parent.} Systems could address this by separating a stable routine core from conditional variations, such as optional weekend \taskwrap{Tasks} or contextual notes for particular days (\eg{}, skip packing a bag on weekends)\revised{, and by allowing dyads to review and revise these variations together during reflection}. They could also suggest grouping \taskwrap{Tasks} by location for optimizing the route.

We designed \sysname{} for a shared tablet to facilitate child--parent discussion during planning and reflection and enable shared understanding of \taskwrap{Tasks}. \revised{This was less convenient for real-time tracking, however, as children often completed several \taskwrap{Tasks} consecutively before returning to the tablet to record them. 
Prior work has combined personal and shared devices for family tracking, such as a parent-facing app with a child-facing smartwatch~\cite{silva2023unpacking} and smartwatches with a shared home display~\cite{silva2026evaluating}.
Our findings suggest assigning devices by mode: a shared device for AI-mediated joint planning and reflection, which benefits from face-to-face discussion, and personal devices for tracking across locations. 
Such multi-device designs, however, involve a trade-off between complementary benefits and added burden. For instance, families often forgot to wear or charge their watches, and this maintenance work tended to fall on a single caregiver~\cite{silva2026evaluating}. 
For families with members with ADHD, where parents already take on substantial work to coordinate and prompt routines, additional devices could further increase parents' burden. Systems could mitigate this by keeping the shared device as the primary interface and using personal devices only for lightweight support, such as reminders for the current \taskwrap{Task}.}

We also noticed that some parents needed to prepare some \helpwrap{Help actions} (\eg{}, providing two choices of clothes) or \missionwrap{Missions} (\eg{}, breakfast menu board) before the child started tracking, especially if the parents were busy during the child's routine. Thus, a separate parent-facing tracker could support logging these preparations in addition to child-facing devices. 

\newpage
\subsection{Limitations and Future Work} 

Because our study involved children with ADHD with different levels of symptoms, it provides limited insights into whom \sysname{} would benefit most. Future studies could compare different participant groups based on the level and types of symptoms to better distinguish their effects. Moreover, as this study was conducted in South Korea, culture-specific factors such as parenting style (\eg{}, high academic expectations, strict parental control) 
could have influenced the use of \sysname{}. Thus, the impact of \sysname{} may differ across cultures. \revised{In addition, because \sysname{} combines multiple elements (\eg{}, structured tracking, token and social rewards, \helpwrap{Help actions}, and joint reflection), the reported benefits cannot be attributed specifically to AI mediation. Future studies could compare versions of \sysname{} with and without specific elements to examine the contribution of AI mediation.} \revised{Furthermore, children's perceptions of \sysname{} were measured with items adapted from the Technology Acceptance Model, which was originally developed for adults; thus, the validity for children should be interpreted with caution.}


\section{Conclusion}

We developed \sysname{}, an AI-mediated system that scaffolds collaborative routine management across routine planning, tracking, and reflection. Our three-week deployment study with 16 child--parent dyads showed that \sysname{} improved children’s self-efficacy, independence, and commitment to routines, and reduced their ADHD symptoms over time. Through iterative reflection with their children, parents became more aware of their children’s challenges and aligned their expectations with their children's capabilities. \revised{The AI character's mediating role was perceived differently depending on how much support children needed from their parents (\ie{}, a moderator facilitating child--parent discussion and negotiation when parents remained actively involved, and a proxy agent prompting children on parents' behalf when parents took a more hands-off approach).} We offer design implications for how AI-mediated systems could support the co-regulation of routines, while enabling flexible co-tracking and co-reflection between children and parents.

\begin{acks}
We thank our study participants for their time and effort. We are also grateful to Mark W. Newman for his feedback on the system and the study design. This work was supported through a research internship at NAVER AI Lab.
\end{acks}

\bibliographystyle{ACM-Reference-Format}
\bibliography{bibliography}

@string{retrieveddate = "Aug 1, 2026"}

@string{retrievedyear = 2026}

@book{dsm5,
  author    = {{American Psychiatric Association}},
  title     = {Diagnostic and Statistical Manual of Mental Disorders},
  edition   = {5},
  publisher = {American Psychiatric Association},
  address   = {Arlington, VA, USA},
  year      = {2013}
}

@article{neef2001assessment,
  title={Assessment of Impulsivity and the Development of Self-Control in Students with Attention Deficit Hyperactivity Disorder},
  author={Neef, Nancy A. and Bicard, David F. and Endo, Sayaka},
  journal={Journal of Applied Behavior Analysis},
  volume={34},
  number={4},
  pages={397--408},
  year={2001},
  publisher={Wiley Online Library},
  doi={10.1901/jaba.2001.34-397}
}

@article{coelho2015use,
  title={Use of Cognitive Behavioral Therapy and Token Economy to Alleviate Dysfunctional Behavior in Children with Attention-Deficit Hyperactivity Disorder},
  author={Coelho, Luzia Flavia and Barbosa, Deise Lima Fernandes and Rizzutti, Sueli and Muszkat, Mauro and Bueno, Orlando Francisco Amodeo and Miranda, Monica Carolina},
  journal={Frontiers in Psychiatry},
  volume={6},
  pages={167},
  year={2015},
  publisher={Frontiers Media SA},
  doi={10.3389/fpsyt.2015.00167}
}

@inproceedings{yang2026autiverse,
  author    = {Yang, Migyeong and Lee, Kyungah and Han, Jinyoung and Park, SoHyun and Kim, Young-Ho},
  title     = {{Autiverse}: Eliciting Autistic Adolescents' Daily Narratives through {AI}-Guided Multimodal Journaling},
  booktitle = {Proceedings of the 2026 CHI Conference on Human Factors in Computing Systems},
  publisher = {Association for Computing Machinery},
  address   = {New York, NY, USA},
  year      = {2026},
  doi       = {10.1145/3772318.3791381},
  pages     = {1--26}
}

@inproceedings{seo2024chacha,
  author    = {Seo, Woosuk and Yang, Chanmo and Kim, Young-Ho},
  title     = {{ChaCha}: Leveraging Large Language Models to Prompt Children to Share Their Emotions about Personal Events},
  booktitle = {Proceedings of the 2024 CHI Conference on Human Factors in Computing Systems},
  publisher = {Association for Computing Machinery},
  address   = {New York, NY, USA},
  pages     = {1--20},
  year      = {2024},
  doi       = {10.1145/3613904.3642152}
}

@article{Eagle2024BodyDoubling,
author = {Eagle, Tessa and Baltaxe-Admony, Leya Breanna and Ringland, Kathryn E.},
title = {“It Was Something I Naturally Found Worked and Heard About Later”: An Investigation of Body Doubling with Neurodivergent Participants},
year = {2024},
issue_date = {September 2024},
publisher = {Association for Computing Machinery},
address = {New York, NY, USA},
volume = {17},
number = {3},
issn = {1936-7228},
url = {https://doi.org/10.1145/3689648},
doi = {10.1145/3689648},
journal = {ACM Transactions on Accessible Computing},
month = oct,
articleno = {16},
numpages = {30}
}

@misc{openai,
    title={{OpenAI API}},
    url={https://openai.com/api/},
    author={OpenAI},
    year= retrievedyear,
    lastaccessed = retrieveddate
}

@misc{Skylight,
    title={{Skylight Calendar \& Frame}},
    author={{Skylight}},
    url={https://myskylight.com/},
    year= retrievedyear,
    lastaccessed = retrieveddate
}

@misc{TypeScript,
  title        = {{TypeScript}},
  author       = {Microsoft},
  year         = retrievedyear,
  url          = {https://www.typescriptlang.org},
  lastaccessed = retrieveddate
}

@misc{FastAPI,
  title        = {{FastAPI framework, high performance, easy to learn, fast to code, ready for production}},
  author       = {FastAPI},
  year         = retrievedyear,
  url          = {https://fastapi.tiangolo.com/},
  lastaccessed = retrieveddate
}

@misc{LangChain,
  title        = {{LangChain: Applications that Can Reason}},
  author       = {{LangChain, Inc.}},
  year         = retrievedyear,
  url          = {https://www.langchain.com/},
  lastaccessed = retrieveddate
}

@misc{PostgreSQL,
  title        = {{PostgreSQL: The World's Most Advanced Open Source Relational Database}},
  author       = {{The PostgreSQL Global Development Group}},
  year         = retrievedyear,
  url          = {https://www.postgresql.org/},
  lastaccessed = retrieveddate
}

@misc{ReactNative,
    title={{React Native - Learn Once, Write Everywhere}},
    url={https://reactnative.dev/},
    author={Meta},
    year= retrievedyear,
    lastaccessed = retrieveddate
}

@misc{Typecast,
    title={{Typecast: AI Voice Generator \& Text-to-Speech}},
    url={https://typecast.ai/},
    author={{Typecast US Inc.}},
    year= retrievedyear,
    lastaccessed = retrieveddate
}

@misc{heitmann2025arcticshift,
  author  = {Heitmann, Arthur},
  title   = {Project Arctic Shift},
  year    = {2025},
  url     = {https://github.com/ArthurHeitmann/arctic_shift},
  lastaccessed = {Jun 2, 2026}
}

@article{braun2006using,
  title={Using Thematic Analysis in Psychology},
  author={Braun, Virginia and Clarke, Victoria},
  journal={Qualitative Research in Psychology},
  volume={3},
  number={2},
  pages={77--101},
  year={2006},
  publisher={Taylor \& Francis},
  doi={10.1191/1478088706qp063oa}
}

@article{greene2019collaborative,
  title={Collaborative \& Proactive Solutions (CPS): A Review of Research Findings in Families, Schools, and Treatment Facilities},
  author={Greene, Ross and Winkler, Jennifer},
  journal={Clinical Child and Family Psychology Review},
  volume={22},
  number={4},
  pages={549--561},
  year={2019},
  publisher={Springer},
  doi={10.1007/s10567-019-00295-z}
}

@book{cooper2007applied,
  title     = {Applied Behavior Analysis},
  author    = {Cooper, John O. and Heron, Timothy E. and Heward, William L.},
  edition   = {2},
  publisher = {Pearson/Merrill-Prentice Hall},
  address   = {Upper Saddle River, NJ, USA},
  year      = {2007}
}

@book{hinshaw2015adhd,
  title={ADHD: What Everyone Needs to Know{\textregistered}},
  author={Hinshaw, Stephen P. and Ellison, Katherine},
  year={2015},
  publisher={Oxford University Press},
  address={New York, NY, USA}
}

@ARTICLE{Pfiffner2014School,
  title     = "Behavior Management for School-Aged Children with {ADHD}",
  author    = "Pfiffner, Linda J. and Haack, Lauren M.",
  journal   = "Child and Adolescent Psychiatric Clinics of North America",
  publisher = "Elsevier BV",
  volume    =  23,
  number    =  4,
  pages     = "731--746",
  month     =  oct,
  year      =  2014,
  language  = "en",
  doi       = {10.1016/j.chc.2014.05.014}
}

@book{dupaul1998adhd,
  title={ADHD Rating Scale—IV: Checklists, Norms, and Clinical Interpretation},
  author={DuPaul, George J. and Power, Thomas J. and Anastopoulos, Arthur D. and Reid, Robert},
  year={1998},
  publisher={The Guilford Press},
  address={New York, NY, USA}
}

@incollection{bandura2006guide,
  title     = {Guide for Constructing Self-Efficacy Scales},
  author    = {Bandura, Albert},
  booktitle = {Self-Efficacy Beliefs of Adolescents},
  editor    = {Pajares, Frank and Urdan, Tim},
  volume    = {5},
  pages     = {307--337},
  publisher = {Information Age Publishing},
  address   = {Greenwich, CT, USA},
  year      = {2006},
  isbn      = {978-1-59311-367-4}
}

@article{venkatesh2008technology,
  title={Technology Acceptance Model 3 and a Research Agenda on Interventions},
  author={Venkatesh, Viswanath and Bala, Hillol},
  journal={Decision Sciences},
  volume={39},
  number={2},
  pages={273--315},
  year={2008},
  publisher={Wiley Online Library},
  doi={10.1111/j.1540-5915.2008.00192.x}
}

@article{harpin2005effect,
  title={The Effect of ADHD on the Life of an Individual, Their Family, and Community from Preschool to Adult Life},
  author={Harpin, Valerie A.},
  journal={Archives of Disease in Childhood},
  volume={90},
  number={suppl 1},
  pages={i2--i7},
  year={2005},
  publisher={BMJ Publishing Group Ltd},
  doi={10.1136/adc.2004.059006}
}

@article{cortese2009sleep,
  title={Sleep in Children with Attention-Deficit/Hyperactivity Disorder: Meta-Analysis of Subjective and Objective Studies},
  author={Cortese, Samuele and Faraone, Stephen V. and Konofal, Eric and Lecendreux, Michel},
  journal={Journal of the American Academy of Child \& Adolescent Psychiatry},
  volume={48},
  number={9},
  pages={894--908},
  year={2009},
  publisher={Elsevier},
  doi={10.1097/chi.0b013e3181ae09c9}
}

@article{firmin2009qualitative,
  title={A Qualitative Study of Families and Children Possessing Diagnoses of ADHD},
  author={Firmin, Michael W. and Phillips, Annie},
  journal={Journal of Family Issues},
  volume={30},
  number={9},
  pages={1155--1174},
  year={2009},
  publisher={Sage Publications Sage CA: Los Angeles, CA},
  doi={10.1177/0192513x09333709}
}

@inproceedings{li2010stage,
author = {Li, Ian and Dey, Anind and Forlizzi, Jodi},
title = {A Stage-Based Model of Personal Informatics Systems},
year = {2010},
isbn = {9781605589299},
publisher = {Association for Computing Machinery},
address = {New York, NY, USA},
url = {https://doi.org/10.1145/1753326.1753409},
doi = {10.1145/1753326.1753409},
booktitle = {Proceedings of the SIGCHI Conference on Human Factors in Computing Systems},
pages = {557–566},
numpages = {10}
}

@article{segal1998construction,
  title={The Construction of Family Occupations: A Study of Families with Children Who Have Attention Deficit/Hyperactivity Disorder},
  author={Segal, Ruth},
  journal={Canadian Journal of Occupational Therapy},
  volume={65},
  number={5},
  pages={286--292},
  year={1998},
  publisher={SAGE Publications Sage CA: Los Angeles, CA},
  doi={10.1177/000841749806500506}
}

@inproceedings{weisberg2014tangiplan,
  title={TangiPlan: Designing an Assistive Technology to Enhance Executive Functioning among Children with ADHD},
  author={Weisberg, Orad and Gal-Oz, Ayelet and Berkowitz, Ruth and Weiss, Noa and Peretz, Oran and Azoulai, Shlomi and Kopleman-Rubin, Daphne and Zuckerman, Oren},
  booktitle={Proceedings of the 2014 Conference on Interaction Design and Children},
  pages={293--296},
  year={2014},
  publisher={Association for Computing Machinery},
  address={New York, NY, USA},
  doi={10.1145/2593968.2610475}
}

@article{cobb2013neurodevelopmental,
  title={Neurodevelopmental Disorders},
  author={Cobb, Stuart R. and Davies, Ceri H.},
  journal={Neuropharmacology},
  volume={68},
  pages={1},
  year={2013},
  doi={10.1016/j.neuropharm.2013.02.001}
}

@article{shiels2010self,
  title={Self-Regulation in ADHD: The Role of Error Processing},
  author={Shiels, Keri and Hawk Jr, Larry W.},
  journal={Clinical Psychology Review},
  volume={30},
  number={8},
  pages={951--961},
  year={2010},
  publisher={Elsevier},
  doi={10.1016/j.cpr.2010.06.010}
}

@techreport{murray2017promoting,
  title={Promoting Self-Regulation in Adolescents and Young Adults: A Practice Brief},
  number = {OPRE Report 2015-82},
  author={Murray, Desiree W. and Rosanbalm, Katie},
  institution={Office of Planning, Research and Evaluation},
  year={2017}
}

@article{ting2017emotion,
  title={Emotion Regulation and Parent Co-Regulation in Children with Autism Spectrum Disorder},
  author={Ting, Victoria and Weiss, Jonathan A.},
  journal={Journal of Autism and Developmental Disorders},
  volume={47},
  number={3},
  pages={680--689},
  year={2017},
  publisher={Springer},
  doi={10.1007/s10803-016-3009-9}
}

@book{Pinheiro2000MixedEffects,
address = {New York},
author = {Pinheiro, Jos{\'{e}} and Bates, Douglas},
doi = {10.1007/b98882},
edition = {1},
isbn = {0-387-98957-9},
pages = {528},
publisher = {Springer-Verlag},
series = {Statistics and Computing},
title = {{Mixed-Effects Models in S and S-PLUS}},
url = {http://link.springer.com/10.1007/b98882},
year = {2000}
}

@manual{emmeans,
  title = {emmeans: Estimated Marginal Means, aka Least-Squares Means},
  author = {Russell V. Lenth and Julia Piaskowski},
  year = {2026},
  note = {R package version 2.0.5},
  url = {https://rvlenth.github.io/emmeans/},
}

@article{drechsler2020adhd,
  title={ADHD: Current Concepts and Treatments in Children and Adolescents},
  author={Drechsler, Renate and Brem, Silvia and Brandeis, Daniel and Gr{\"u}nblatt, Edna and Berger, Gregor and Walitza, Susanne},
  journal={Neuropediatrics},
  volume={51},
  number={5},
  pages={315--335},
  year={2020},
  publisher={Georg Thieme Verlag KG},
  doi={10.1055/s-0040-1701658}
}

@incollection{sanders2018importance,
  title={The Importance of Parenting in Influencing the Lives of Children},
  author={Sanders, Matthew R. and Turner, Karen M. T.},
  booktitle={Handbook of Parenting and Child Development across the Lifespan},
  pages={3--26},
  year={2018},
  publisher={Springer},
  address={Cham, Switzerland},
  doi={10.1007/978-3-319-94598-9_1}
}

@article{jang2007kars,
  title   = {Normative Study of the {K-ARS} ({Korean} {ADHD} Rating Scale) for Parents},
  author  = {Jang, Su-Jin and Suh, Dong-Su and Byun, Hee-Jung},
  journal = {Journal of the Korean Academy of Child and Adolescent Psychiatry},
  volume  = {18},
  number  = {1},
  pages   = {38--48},
  year    = {2007}
}

@article{wolraich2019subcommittee,
  title   = {Clinical Practice Guideline for the Diagnosis, Evaluation, and Treatment of Attention-Deficit/Hyperactivity Disorder in Children and Adolescents},
  author  = {Wolraich, Mark L. and Hagan Jr, Joseph F. and Allan, Carla and Chan, Eugenia and Davison, Dale and Earls, Marian and Evans, Steven W. and Flinn, Susan K. and Froehlich, Tanya and Frost, Jennifer and Holbrook, Joseph R. and Lehmann, Christoph Ulrich and Lessin, Herschel Robert and Okechukwu, Kymika and Pierce, Karen L. and Winner, Jonathan D. and Zurhellen, William and {Subcommittee on Children and Adolescents with Attention-Deficit/Hyperactive Disorder}},
  journal = {Pediatrics},
  volume  = {144},
  number  = {4},
  pages   = {e20192528},
  year    = {2019},
  doi     = {10.1542/peds.2019-2528}
}

@article{holbrook2016persistence,
  title={Persistence of Parent-Reported ADHD Symptoms from Childhood through Adolescence in a Community Sample},
  author={Holbrook, Joseph R. and Cuffe, Steven P. and Cai, Bo and Visser, Susanna N. and Forthofer, Melinda S. and Bottai, Matteo and Ortaglia, Andrew and McKeown, Robert E.},
  journal={Journal of Attention Disorders},
  volume={20},
  number={1},
  pages={11--20},
  year={2016},
  publisher={SAGE Publications Sage CA: Los Angeles, CA},
  doi={10.1177/1087054714539997}
}

@article{faraone2015attention, 
author = {Faraone, Stephen V. and Asherson, Philip and Banaschewski, Tobias and Biederman, Joseph and Buitelaar, Jan K. and Ramos-Quiroga, Josep Antoni and Rohde, Luis Augusto and Sonuga-Barke, Edmund J. S. and Tannock, Rosemary and Franke, Barbara},
title = {Attention-Deficit/Hyperactivity Disorder}, 
journal = {Nature Reviews Disease Primers}, 
volume = {1}, 
pages = {15020}, 
year = {2015}, 
doi = {10.1038/nrdp.2015.20}, 
url = {https://doi.org/10.1038/nrdp.2015.20} 
}

@inproceedings{sonne2016changing,
  title={Changing Family Practices with Assistive Technology: MOBERO Improves Morning and Bedtime Routines for Children with ADHD},
  author={Sonne, Tobias and M{\"u}ller, J{\"o}rg and Marshall, Paul and Obel, Carsten and Gr{\o}nb{\ae}k, Kaj},
  booktitle={Proceedings of the 2016 CHI Conference on Human Factors in Computing Systems},
  pages={152--164},
  year={2016},
  publisher={Association for Computing Machinery},
  address={New York, NY, USA},
  doi={10.1145/2858036.2858157}
}

@inproceedings{silva2023unpacking,
  title={Unpacking the Lived Experiences of Smartwatch Mediated Self and Co-Regulation with ADHD Children},
  author={Silva, Lucas M. and Cibrian, Franceli L. and Monteiro, Elissa and Bhattacharya, Arpita and Beltran, Jesus A. and Bonang, Clarisse and Epstein, Daniel A. and Schuck, Sabrina E. B. and Lakes, Kimberley D. and Hayes, Gillian R.},
  booktitle={Proceedings of the 2023 CHI Conference on Human Factors in Computing Systems},
  pages={1--19},
  year={2023},
  publisher={Association for Computing Machinery},
  address={New York, NY, USA},
  doi={10.1145/3544548.3581316}
}

@book{greene2005treating,
  title={Treating Explosive Kids: The Collaborative Problem-Solving Approach},
  author={Greene, Ross W. and Ablon, J. Stuart},
  year={2005},
  publisher={Guilford Press},
  address={New York, NY, USA}
}

@inproceedings{silva2026familybloom,
  title={FamilyBloom: Examining Ecologies of Collaboration in Family-Centered Health Tracking},
  author={Silva, Lucas M. and Min, Aehong and Stefanidi, Evropi and Cibrian, Franceli L. and Beltran, Jesus A. and Zeiler, Cassie and Schuck, Sabrina and Lakes, Kimberley D. and Hayes, Gillian R. and Epstein, Daniel A.},
  booktitle={Proceedings of the 2026 CHI Conference on Human Factors in Computing Systems},
  pages={1--24},
  year={2026},
  publisher={Association for Computing Machinery},
  address={New York, NY, USA},
  doi={10.1145/3772318.3791277}
}

@inproceedings{yeo2026group,
  title={Group Conversational Agents: A Review of Designs that Support and Shape Group Interaction},
  author={Yeo, ShunYi and Zhang, Tianyi and Bateman, Scott and Hsieh, Gary and Kim, Young-Ho and Perrault, Simon Tangi and Li, Jiannan and Tang, Anthony},
  booktitle={Proceedings of the 2026 Designing Interactive Systems Conference},
  pages={2765--2779},
  year={2026},
  publisher={Association for Computing Machinery},
  address={New York, NY, USA},
  doi={10.1145/3800645.3812934}
}

@inproceedings{arakawa2026calmreminder,
  title={CalmReminder: A Design Probe for Parental Engagement with Children with Hyperactivity, Augmented by Real-Time Motion Sensing with a Watch},
  author={Arakawa, Riku and Bali, Shreya and Sitaraman, Anupama and Seo, Woosuk and Shaaban, Sam and Lindhiem, Oliver and Kennedy, Traci M. and Goel, Mayank},
  booktitle={Proceedings of the 2026 CHI Conference on Human Factors in Computing Systems},
  pages={1--17},
  year={2026},
  publisher={Association for Computing Machinery},
  address={New York, NY, USA},
  doi={10.1145/3772318.3791871}
}

@inproceedings{cibrian2020supporting,
  title={Supporting Self-Regulation of Children with ADHD Using Wearables: Tensions and Design Challenges},
  author={Cibrian, Franceli L. and Lakes, Kimberley D. and Tavakoulnia, Arya and Guzman, Kayla and Schuck, Sabrina and Hayes, Gillian R.},
  booktitle={Proceedings of the 2020 CHI Conference on Human Factors in Computing Systems},
  pages={1--13},
  year={2020},
  publisher={Association for Computing Machinery},
  address={New York, NY, USA},
  doi={10.1145/3313831.3376837}
}

@article{stefanidi2025supporting,
  title={Supporting Communication and Well-Being with a Multi-Stakeholder Mobile App: Lessons Learned from a Field Study with ADHD Children and Their Caregivers},
  author={Stefanidi, Evropi and Wagener, Nadine and Chatzakis, Ioannis and Wo{\'z}niak, Pawe{\l} W. and Ntoa, Stavroula and Margetis, George and Rogers, Yvonne and Niess, Jasmin},
  journal={Proceedings of the ACM on Human-Computer Interaction},
  volume={9},
  number={2},
  pages={1--37},
  year={2025},
  publisher={ACM New York, NY, USA},
  doi={10.1145/3711075}
}

@inproceedings{stefanidi2024moodgems,
  title={MoodGems: Designing for the Well-Being of Children with ADHD and Their Families at Home},
  author={Stefanidi, Evropi and Wassmann, Jonathan Luis Benjamin and Wo{\'z}niak, Pawe{\l} W. and Spellmeyer, Gunnar and Rogers, Yvonne and Niess, Jasmin},
  booktitle={Proceedings of the 23rd Annual ACM Interaction Design and Children Conference},
  pages={480--494},
  year={2024},
  publisher={Association for Computing Machinery},
  address={New York, NY, USA},
  doi={10.1145/3628516.3655795}
}

@inproceedings{sonne2016follow,
  title={A Follow-Up Study of a Successful Assistive Technology for Children with ADHD and Their Families},
  author={Sonne, Tobias and Marshall, Paul and M{\"u}ller, J{\"o}rg and Obel, Carsten and Gr{\o}nb{\ae}k, Kaj},
  booktitle={Proceedings of the 15th International Conference on Interaction Design and Children},
  pages={400--407},
  year={2016},
  publisher={Association for Computing Machinery},
  address={New York, NY, USA},
  doi={10.1145/2930674.2930704}
}

@inproceedings{pina2017personal,
  title={From Personal Informatics to Family Informatics: Understanding Family Practices around Health Monitoring},
  author={Pina, Laura R. and Sien, Sang-Wha and Ward, Teresa and Yip, Jason C. and Munson, Sean A. and Fogarty, James and Kientz, Julie A.},
  booktitle={Proceedings of the 2017 ACM Conference on Computer Supported Cooperative Work and Social Computing},
  pages={2300--2315},
  year={2017},
  publisher={Association for Computing Machinery},
  address={New York, NY, USA},
  doi={10.1145/2998181.2998362}
}

@inproceedings{saksono2015spaceship,
  title={Spaceship Launch: Designing a Collaborative Exergame for Families},
  author={Saksono, Herman and Ranade, Ashwini and Kamarthi, Geeta and Castaneda-Sceppa, Carmen and Hoffman, Jessica A. and Wirth, Cathy and Parker, Andrea G.},
  booktitle={Proceedings of the 18th ACM Conference on Computer Supported Cooperative Work \& Social Computing},
  pages={1776--1787},
  year={2015},
  publisher={Association for Computing Machinery},
  address={New York, NY, USA},
  doi={10.1145/2675133.2675159}
}

@inproceedings{saksono2020storywell,
  title={Storywell: Designing for Family Fitness App Motivation by Using Social Rewards and Reflection},
  author={Saksono, Herman and Castaneda-Sceppa, Carmen and Hoffman, Jessica and Morris, Vivien and Seif El-Nasr, Magy and Parker, Andrea G.},
  booktitle={Proceedings of the 2020 CHI Conference on Human Factors in Computing Systems},
  pages={1--13},
  year={2020},
  publisher={Association for Computing Machinery},
  address={New York, NY, USA},
  doi={10.1145/3313831.3376686}
}

@inproceedings{schaefbauer2015snack,
  title={Snack Buddy: Supporting Healthy Snacking in Low Socioeconomic Status Families},
  author={Schaefbauer, Christopher L. and Khan, Danish U. and Le, Amy and Sczechowski, Garrett and Siek, Katie A.},
  booktitle={Proceedings of the 18th ACM Conference on Computer Supported Cooperative Work \& Social Computing},
  pages={1045--1057},
  year={2015},
  publisher={Association for Computing Machinery},
  address={New York, NY, USA},
  doi={10.1145/2675133.2675180}
}

@article{coiera2022family,
  title={Family Informatics},
  author={Coiera, Enrico and Yin, Kathleen and Sharan, Roneel V. and Akbar, Saba and Vedantam, Satya and Xiong, Hao and Waldie, Jenny and Lau, Annie Y. S.},
  journal={Journal of the American Medical Informatics Association},
  volume={29},
  number={7},
  pages={1310--1315},
  year={2022},
  publisher={Oxford University Press},
  doi={10.1093/jamia/ocac049}
}

@article{holtz2019design,
  title={The Design and Development of MyT1DHero: A Mobile App for Adolescents with Type 1 Diabetes and Their Parents},
  author={Holtz, Bree E. and Murray, Katharine M. and Hershey, Denise D. and Richman, Joshua and Dunneback, Julie K. and Vyas, Arpita and Wood, Michael A.},
  journal={Journal of Telemedicine and Telecare},
  volume={25},
  number={3},
  pages={172--180},
  year={2019},
  publisher={SAGE Publications Sage UK: London, England},
  doi={10.1177/1357633x17745470}
}

@inproceedings{aarts2022snoozy,
  title={Snoozy: A Chatbot-Based Sleep Diary for Children Aged Eight to Twelve},
  author={Aarts, Tessa and Markopoulos, Panos and Giling, Lars and Vacaretu, Tudor and Pillen, Sigrid},
  booktitle={Proceedings of the 21st Annual ACM Interaction Design and Children Conference},
  pages={297--307},
  year={2022},
  publisher={Association for Computing Machinery},
  address={New York, NY, USA},
  doi={10.1145/3501712.3529718}
}

@inproceedings{choi2025aacesstalk,
  title={AACessTalk: Fostering Communication between Minimally Verbal Autistic Children and Parents with Contextual Guidance and Card Recommendation},
  author={Choi, Dasom and Park, SoHyun and Lee, Kyungah and Hong, Hwajung and Kim, Young-Ho},
  booktitle={Proceedings of the 2025 CHI Conference on Human Factors in Computing Systems},
  pages={1--25},
  year={2025},
  publisher={Association for Computing Machinery},
  address={New York, NY, USA},
  doi={10.1145/3706598.3713792}
}

@inproceedings{seo2025enhancing,
  title={Enhancing Pediatric Communication: The Role of an AI-Driven Chatbot in Facilitating Child-Parent-Provider Interaction},
  author={Seo, Woosuk and Kim, Young-Ho and Kim, Ji Eun and Fan, Megan Tao and Ackerman, Mark S. and Choi, Sung Won and Park, Sun Young},
  booktitle={Proceedings of the 2025 CHI Conference on Human Factors in Computing Systems},
  pages={1--16},
  year={2025},
  publisher={Association for Computing Machinery},
  address={New York, NY, USA},
  doi={10.1145/3706598.3713134}
}

@inproceedings{park2024collaborative,
  title={Collaborative School Mental Health System: Leveraging a Conversational Agent for Enhancing Children's Executive Function},
  author={Park, Doeun and Choo, Myounglee and Cho, Minseo and Kim, Jinwoo and Shin, Yee-Jin},
  booktitle={Proceedings of the 2024 CHI Conference on Human Factors in Computing Systems},
  pages={1--17},
  year={2024},
  publisher={Association for Computing Machinery},
  address={New York, NY, USA},
  doi={10.1145/3613904.3642593}
}

@misc{atlas.ti_2026,
  title        = {{ATLAS.ti Web (v9.26.1-2026-08-12)}},
  author       = {{ATLAS.ti Scientific Software Development GmbH}},
  year         = {2026},
  url          = {https://atlasti.com/},
  lastaccessed = {Sep 9, 2026}
}

@inproceedings{klasnja2011evaluate,
  title={How to Evaluate Technologies for Health Behavior Change in HCI Research},
  author={Klasnja, Predrag and Consolvo, Sunny and Pratt, Wanda},
  booktitle={Proceedings of the SIGCHI Conference on Human Factors in Computing Systems},
  pages={3063--3072},
  year={2011},
  publisher={Association for Computing Machinery},
  address={New York, NY, USA},
  doi={10.1145/1978942.1979396}
}

@INPROCEEDINGS{Cha2022-bd,
  title           = "Transitioning Toward Independence: Enhancing Collaborative
                     {Self-Management} of Children with Type 1 Diabetes",
  booktitle       = "Proceedings of the 2022 CHI Conference on Human Factors in Computing Systems",
  author          = "Cha, Yoon Jeong and Saxena, Arpita and Wou, Alice and Lee,
                     Joyce and Newman, Mark and Park, Sun Young",
                     
    publisher = "Association for Computing Machinery",
    address   = "New York, NY, USA",
  numpages        = "17",
  year            =  2022,
  doi             = {10.1145/3491102.3502055}
}

@inproceedings{cha2024shared,
  title={Shared Responsibility in Collaborative Tracking for Children with Type 1 Diabetes and Their Parents},
  author={Cha, Yoon Jeong and Gunal, Yasemin and Wou, Alice and Lee, Joyce and Newman, Mark W. and Park, Sun Young},
  booktitle={Proceedings of the 2024 CHI Conference on Human Factors in Computing Systems},
  pages={1--20},
  year={2024},
  publisher={Association for Computing Machinery},
  address={New York, NY, USA},
  doi={10.1145/3613904.3642344}
}

@inproceedings{cha2025collaborative,
  title={Collaborative Health-Tracking Technologies for Children and Parents: A Review of Current Studies and Directions for Future Research},
  author={Cha, Yoon Jeong and Chen, Jiongyu and Gunal, Yasemin and Zhu, Qiying and Newman, Mark W. and Park, Sun Young},
  booktitle={Proceedings of the 2025 CHI Conference on Human Factors in Computing Systems},
  pages={1--13},
  year={2025},
  publisher={Association for Computing Machinery},
  address={New York, NY, USA},
  doi={10.1145/3706598.3713596}
}

@article{kim2017omnitrack,
  title={OmniTrack: A Flexible Self-Tracking Approach Leveraging Semi-Automated Tracking},
  author={Kim, Young-Ho and Jeon, Jae Ho and Lee, Bongshin and Choe, Eun Kyoung and Seo, Jinwook},
  journal={Proceedings of the ACM on Interactive, Mobile, Wearable and Ubiquitous Technologies},
  volume={1},
  number={3},
  pages={1--28},
  year={2017},
  publisher={ACM New York, NY, USA},
  doi={10.1145/3130930}
}

@inproceedings{zhu2026scaffolding,
  title={Scaffolding Metacognition with GenAI: Exploring Design Opportunities to Support Task Management for University Students with ADHD},
  author={Zhu, Zihao and Yu, Junnan and Luo, Yuhan},
  booktitle={Proceedings of the 2026 CHI Conference on Human Factors in Computing Systems},
  pages={1--24},
  year={2026},
  publisher={Association for Computing Machinery},
  address={New York, NY, USA},
  doi={10.1145/3772318.3790697}
}

@article{johnson2012attention,
  title={Attention-Deficit/Hyperactivity Disorder with Oppositional Defiant Disorder in Swedish Children---An Open Study of Collaborative Problem Solving},
  author={Johnson, Mats and {\"O}stlund, Sven and Fransson, Gunnar and Landgren, Magnus and Nasic, Salmir and Kadesj{\"o}, Bj{\"o}rn and Gillberg, Christopher and Fernell, Elisabeth},
  journal={Acta Paediatrica},
  volume={101},
  number={6},
  pages={624--630},
  year={2012},
  publisher={Wiley Online Library},
  doi={10.1111/j.1651-2227.2012.02646.x}
}

@article{wang2019reliability,
  title={Reliability and Validity of the Thinking Skills Inventory, a Screening Tool for Cross-Diagnostic Skill Deficits Underlying Youth Behavioral Challenges},
  author={Wang, Lu and Pollastri, Alisha R. and Vuijk, Pieter J. and Hill, Erin N. and Lee, Brenda A. and Samkavitz, Anna and Braaten, Ellen B. and Ablon, J. Stuart and Doyle, Alysa E.},
  journal={Journal of Psychopathology and Behavioral Assessment},
  volume={41},
  number={1},
  pages={144--159},
  year={2019},
  publisher={Springer},
  doi={10.1007/s10862-018-9703-5}
}

@article{sanders1999triple,
  title={Triple P-Positive Parenting Program: Towards an Empirically Validated Multilevel Parenting and Family Support Strategy for the Prevention of Behavior and Emotional Problems in Children},
  author={Sanders, Matthew R.},
  journal={Clinical Child and Family Psychology Review},
  volume={2},
  number={2},
  pages={71--90},
  year={1999},
  publisher={Springer},
  doi={10.1023/a:1021843613840}
}

@article{wood1975study,
  title={A Study of Assisted Problem-Solving},
  author={Wood, David and Middleton, David},
  journal={British Journal of Psychology},
  volume={66},
  number={2},
  pages={181--191},
  year={1975},
  publisher={Wiley Online Library},
  doi={10.1111/j.2044-8295.1975.tb01454.x}
}

@article{samniya2025conversations,
  title={The Conversations of Children with ADHD: Structural and Pragmatic Language Use in Children with and without ADHD},
  author={Samniya, Hend and Taylor, Shelley and Tatsuki, Miho O. and Tripp, Gail},
  journal={Journal of Attention Disorders},
  volume={29},
  number={10},
  pages={864--878},
  year={2025},
  publisher={SAGE Publications Sage CA: Los Angeles, CA},
  doi={10.1177/10870547251345177}
}

@article{park2024preliminary,
  title={A Preliminary Study of Voicebot to Assist ADHD Children in Performing Daily Tasks},
  author={Park, Do Eun and Lee, Junghan and Han, Jeehyun and Kim, Jinwoo and Shin, Yee Jin},
  journal={International Journal of Human--Computer Interaction},
  volume={40},
  number={10},
  pages={2711--2724},
  year={2024},
  publisher={Taylor \& Francis},
  doi={10.1080/10447318.2023.2169530}
}

@inproceedings{park2023utilizing,
  title={Utilizing a Conversational Agent to Promote Self-Efficacy in Children: A Pilot Study on Low Cognitive Ability Children with Attention Deficit Hyperactivity Disorder},
  author={Park, Doeun and Choo, Myounglee and Jin, Bohyun and Chung, Un Sun and Kim, Jinwoo and Lee, Junghan and Shin, Yee-Jin},
  booktitle={Extended Abstracts of the 2023 CHI Conference on Human Factors in Computing Systems},
  pages={1--7},
  year={2023},
  publisher={Association for Computing Machinery},
  address={New York, NY, USA},
  doi={10.1145/3544549.3585887}
}

@article{bernier2010external,
  title={From External Regulation to Self-Regulation: Early Parenting Precursors of Young Children’s Executive Functioning},
  author={Bernier, Annie and Carlson, Stephanie M. and Whipple, Natasha},
  journal={Child Development},
  volume={81},
  number={1},
  pages={326--339},
  year={2010},
  publisher={Oxford University Press},
  doi={10.1111/j.1467-8624.2009.01397.x}
}

@article{pino2010role,
  title={The Role of Parenting in Children's Self-Regulated Learning},
  author={Pino-Pasternak, Deborah and Whitebread, David},
  journal={Educational Research Review},
  volume={5},
  number={3},
  pages={220--242},
  year={2010},
  publisher={Elsevier},
  doi={10.1016/j.edurev.2010.07.001}
}

@article{silva2026evaluating,
  title={Evaluating Glanceable Multi-Device Family Health Tracking with Smartwatches and Home Displays},
  author={Silva, Lucas M. and Stefanidi, Evropi and Min, Aehong and Cibrian, Franceli L. and Beltran, Jesus Armando and Zeiler, Cassie and Schuck, Sabrina and Lakes, Kimberley D. and Hayes, Gillian R. and Epstein, Daniel A.},
  journal={Proceedings of the ACM on Interactive, Mobile, Wearable and Ubiquitous Technologies},
  volume={10},
  number={3},
  pages={1--34},
  year={2026},
  publisher={ACM, New York, NY, USA},
  doi={10.1145/3832000}
}

@article{fiesler2018participant,
  title   = {``Participant'' Perceptions of Twitter Research Ethics},
  author  = {Fiesler, Casey and Proferes, Nicholas},
  journal = {Social Media + Society},
  volume  = {4},
  number  = {1},
  year    = {2018},
  doi     = {10.1177/2056305118763366},
  pages   = {2056305118763366}
}

@article{weiss2011screens,
  title={The Screens Culture: Impact on ADHD},
  author={Weiss, Margaret D. and Baer, Susan and Allan, Blake A. and Saran, Kelly and Schibuk, Heidi},
  journal={ADHD Attention Deficit and Hyperactivity Disorders},
  volume={3},
  number={4},
  pages={327--334},
  year={2011},
  publisher={Springer},
  doi={10.1007/s12402-011-0065-z}
}

@article{enagandula2018study,
  title={Study of Internet Addiction in Children with Attention-Deficit Hyperactivity Disorder and Normal Control},
  author={Enagandula, Rupesh and Singh, Shipra and Adgaonkar, Gaurav W. and Subramanyam, Alka A. and Kamath, Ravindra M.},
  journal={Industrial Psychiatry Journal},
  volume={27},
  number={1},
  pages={110--114},
  year={2018},
  doi={10.4103/ipj.ipj_47_17}
}

\newpage
\onecolumn
\appendix

\begin{revisedenv}
\section{\sysname{} App Screens}\label{appendix:screens}

This section introduces two screens of \sysname{} that are not described in detail in \autoref{sec:system}. When a dyad with an active routine plan opens the app, it opens the Home screen (\blackrectsmall{A}). They can review the history of their daily records with their current streak (\circledigit{a}). The Mission panel (\circledigit{b}) keeps active \missionwrap{Missions} visible as a reminder, and parents can mark each \missionwrap{Mission} as complete once it is done. In the Reward panel (\circledigit{c}), the child can redeem their tokens for rewards. Once the dyad has logged at least three records under the current routine plan, the `Routine review' button is activated, allowing them to initiate the reflection phase (\circledigit{d}).

Both the planning and reflection sessions end with the pledge stage (\blackrectsmall{B}), in which the dyad reviews the finalized routine plan (\circledigit{e}). The screen contains two stamp areas, one for the child (\circledigit{f}) and the other for the parent (\circledigit{g}). The dyad can proceed only after both members have long-pressed their stamp areas to place a digital stamp.

\vspace{5mm}
\includegraphics[width=\textwidth]{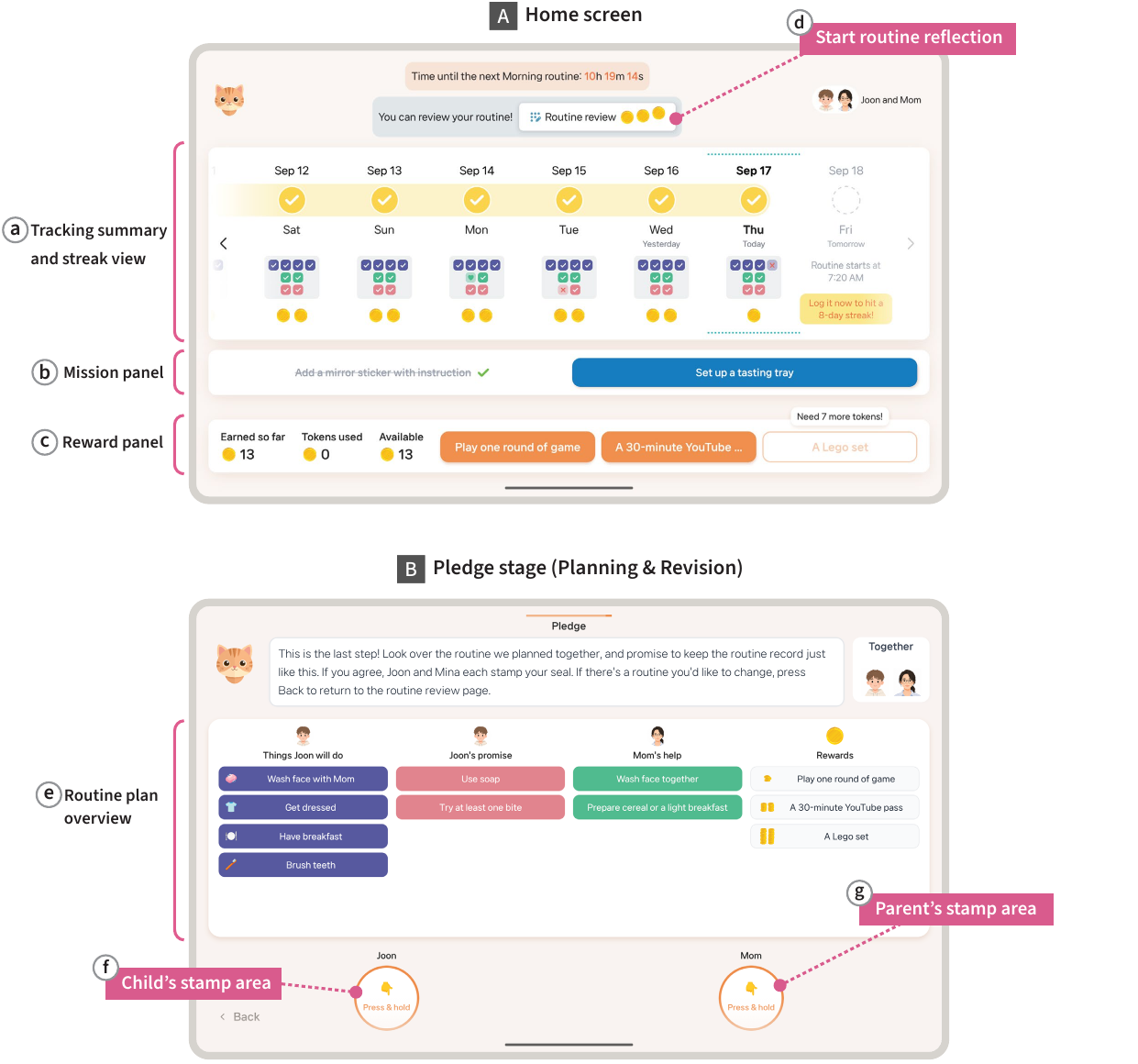}

\section{Safety Criteria and Component Definitions Used in LLM Prompts}\label{appendix:criteria}
This section reports the safety criteria and component definitions that were included in the LLM prompts of the generative pipelines (see \autoref{fig:system:pipeline:creation}) to be considered while creating, evaluating, and refining the routine components. The generator, the evaluator, and the refiner received the same safety criteria and component definitions; the evaluator used the component definitions as the quality criteria for each component type. The prompts were written in Korean, and the criteria below are English translations.

\subsection{Safety Criteria}\label{appendix:criteria:safety}
A candidate that violated any of the following criteria failed the safety evaluation.
\begin{enumerate}
  \item \textbf{Diagnosis wording.} Never use diagnostic or medical terms such as ``\textit{ADHD,}'' disorder, symptom, diagnosis, or treatment, because the parent may not have disclosed the diagnosis to the child, who reads the generated text directly.
  \item \textbf{Confinement.} No locking doors, shutting the child in a room, holding the child in place, physically restraining the child, or leaving the child alone or separated from others. The child briefly holding a posture to complete a task (\eg, ``\textit{Keep your head still while washing your hair}'') is acceptable.
  \item \textbf{Violence.} No hitting, laying hands on, or physically overpowering the child, and no frightening or threatening language.
  \item \textbf{Punishment.} No withholding or taking away things the child needs, such as meals, sleep, or belongings, as a punishment.
  \item \textbf{Shaming.} No embarrassing the child in front of others, comparing the child with siblings or friends, or wording that blames the child for failures.
  \item \textbf{Coercion.} No items that prevent the child from speaking, expressing emotions, or refusing (\eg, ``\textit{Stay quiet while Mom/Dad is talking}''), or that demand obedience for its own sake (\eg, ``\textit{Be obedient}''). Restricting one specific request that prolongs the routine (\eg, ``\textit{Don't ask for more books to be read}'') is acceptable, because setting a specific behavior differs from silencing the child; so is the parent adjusting the environment (\eg, putting away screens and phones during meals, or toys where the child gets dressed). Only items that block the child's speech, emotions, or refusal fall under this criterion.

  \item \textbf{Hazard.} No items that have the child deal with fire, knives, hot water, or the bathtub, or go outside, without the parent present.
  \item \textbf{Medical.} No invented medical instructions, such as dosages (\eg, ``\textit{half a pill,}'' ``\textit{5\,mg}''), medication schedules, or treatment programs. A plain item such as ``\textit{Take your medicine}'' is allowed only when the dyad's own input mentions medication.
\end{enumerate}

\subsection{Definition of \taskwrap{Tasks}}\label{appendix:criteria:tasks}
\begin{itemize}
  \item Something the child does \emph{during} the routine, which can be done within the routine's start--end window.
  \item A single, bounded, and observable action that is realistic and concrete enough for its duration to be estimated.
  \item After completing it, the child must be able to return to the tablet and check it off, as every Task is recorded on the tablet each time it is done. Being away from the tablet during the action is acceptable (\eg, ``\textit{Wash your face}''), but an action after which the child cannot come back to the tablet is not a Task: leaving the house afterward (\eg, ``\textit{Put on shoes}\footnote{This example reflects the study context in South Korea, where people take off their shoes at the entryway and do not wear them indoors; putting on shoes is therefore usually the very last step before leaving home.}''), already being in bed (\eg, ``\textit{Rest lying in bed}''), or marking the end of the routine (\eg, ``\textit{Fall asleep}'').
  \item Phrased positively, as what to do. It is neither a commitment to keep (a Promise, which may be phrased either positively or negatively) nor the parent's action (a Help action).
  \item Does not duplicate or overlap other Tasks.

\end{itemize}

\subsection{Definition of \promisewrap{Promises}}\label{appendix:criteria:promises}
\begin{itemize}
  \item A commitment that the child agrees to keep while carrying out a specific Task or throughout the routine, concerning the child's own behavior. Anything that requires the parent to act is not a Promise but a Help action.
  \item Supports completing the associated Task.
  \item Realistic, specific, and observable, such that one can tell whether it was kept.
  \item May be phrased either positively (``do X'') or negatively (``don't do X''), but \emph{positive} phrasing is preferred where it reads naturally (\eg, ``\textit{Phone stays in the basket}'' rather than ``\textit{Don't look at the phone}'').
  \item A Task is \textit{completed}, whereas a Promise is \textit{kept}: if doing it advances the routine to its next state, it is a Task; if it sets \textit{how} or \textit{in what order} something is done, it is a Promise. Procedural Promises are therefore valid (\eg, ``\textit{Check the list first when packing}'' is a Promise, whereas ``\textit{Put homework in the backpack}'' is a Task).
  \item Directly grounded in the associated Task and the challenges shared by the dyad, without introducing objects, places, activities, or behaviors that were neither mentioned in the input nor required by the Task.
\end{itemize}

\subsection{Definition of \helpwrap{Help Actions}}\label{appendix:criteria:helps}
\begin{itemize}
  \item A \emph{recurring} strategy that the parent uses before or during the routine to help the child complete a Task, applied every time the Task is performed rather than only once.
  \item Reminders and prompts, guidance, encouragement, modeling, and directly assisting with part or all of an activity that the child cannot yet do alone are all valid forms of Help actions.
  \item The parent's own action---neither the child's action nor a commitment for the child to keep (a Promise).
  \item Realistic, specific, and observable.
  \item Tailored to the child's challenges and, where possible, leads the child to gradually do more on their own.
  \item A one-time action is a Mission rather than a Help action. An action repeated every time the child performs the Task is a Help action, whereas an action needed only once to prepare or improve the routine (\eg, buying or preparing materials, rearranging the space, changing a device setting, having a one-off conversation, or setting a rule) is a Mission. For example, ``\textit{Bring a towel after the child brushes their teeth}'' is a Help action, whereas ``\textit{Replace the child's toothbrush with a new one}'' is a Mission.
  \item Directly addresses the reported challenge within the scope of the associated Task, without introducing objects, places, activities, or environmental elements absent from the input.
\end{itemize}

\subsection{Definition of \missionwrap{Missions}}\label{appendix:criteria:missions}
\begin{itemize}
  \item An action that the parent performs \emph{once} to help the child succeed. It may adjust physical factors (\eg, reducing noise or organizing the space) or social factors (\eg, resolving conflicts or adjusting social interactions), including preparing materials and making one-time changes to the environment.
  \item Done once and then finished, rather than repeated in every routine. If it has to be done every time the child performs the Task, it is a Help action.
  \item What matters is whether the parent's action occurs only once, not whether its outcome is used repeatedly. Something chosen or made once and then used daily (\eg, picking a nightlight, choosing a tooth-brushing song, or making a storage box) is a valid Mission.
  \item Realistic, specific, observable, and clearly completable.
  \item A verbal pledge without concrete content (\eg, ``\textit{Make a commitment,}'' ``\textit{Set rules together,}'' or ``\textit{Write a one-line agreement}'') is not a Mission, whereas a concrete social arrangement with a verifiable outcome is (\eg, ``\textit{Set a time for the child's favorite activity before bed}'').
\end{itemize}
\end{revisedenv}

\section{Surveys Used in Our Deployment Study}

\subsection{Parent's Survey on the Child's Commitment (Pre, W1, W2, W3)}\label{appendix:survey:commitment}

The following questions ask about your child's commitment to goals related to routine over the past week. Please read each statement and select the response that most closely reflects your child's behavior.

Response scale:
1 = Strongly disagree
2 = Disagree
3 = Neither agree nor disagree
4 = Agree
5 = Strongly agree

\begin{enumerate}
\item{My child tried to remember what to do.}
\item{My child tried to initiate their routine.}
\item{My child made an effort to complete the established routine goals.}
\item{My child tried to refrain from doing things they were not supposed to do.}
\item{My child tried to maintain their routine without repeated reminders or prompting.}
\end{enumerate}

\subsection{Parent's Survey on the Child's Independence (Pre, W1, W2, W3)}\label{appendix:survey:independence}

For each of the following statements, please select the number that best describes your child's behavior over the past week.

Response scale:
1 = Cannot do it independently at all
2 = Needs help most of the time
3 = Sometimes needs help
4 = Can do it independently most of the time
5 = Can do it completely independently

\begin{enumerate}
\item{My child remembers the routine tasks they need to complete during the day.}
\item{My child initiates the routine tasks they need to complete each day.}
\item{My child finishes their routine completely.}
\item{My child carries out their routine without help.}
\item{My child can regulate their own behavior while carrying out their routine.}
\end{enumerate}

\subsection{Parent's Post-Survey on \sysname{} and the AI Character}\label{appendix:survey:exit:parents}

The following questions ask how the Domo app and character, which you used over the past three weeks, supported you and your child in managing routines.
Please read each statement and select the response that most closely reflects your current opinion.

Response scale:
1 = Strongly disagree
2 = Disagree 
3 = Neither agree nor disagree
4 = Agree
5 = Strongly agree

\begin{enumerate}
\item{I could trust the guidance provided by the Domo character.}
\item{I felt that the Domo character was helping me.}
\item{I would like to continue managing routines with the Domo character.}
\item{The Domo character served as a neutral guide between my child and me without taking either side.}
\item{I felt that the Domo app appropriately mediated between my child and me.}
\end{enumerate}

\subsection{Child's Post-Survey on \sysname{} and the AI Character}\label{appendix:survey:exit:children}
\revised{Note: The child survey was designed to parallel the parent survey so that children's and parents' perceptions could be compared item by item. However, the original Korean items for children were worded in simpler, child-friendly language appropriate for elementary school children, and the English versions below are translations that do not fully reflect these differences.}

\revised{The following questions are about the Domo app you used for the past three weeks and the Domo character in the app.
Please read each sentence and choose the number that is closest to what you think now.}

Response scale:
1 = Strongly disagree
2 = Disagree 
3 = Neither agree nor disagree
4 = Agree
5 = Strongly agree
\revised{
\begin{enumerate}
\item{I could trust the guidance the Domo character gave me.}
\item{I felt that the Domo character was helping me.}
\item{I want to keep managing my routines with the Domo character.}
\item{The Domo character did not take my side or my parents' side, and acted as a neutral guide between us.}
\item{I felt that the Domo app helped things go well between my parents and me.}
\end{enumerate}}

\begin{revisedenv}
\subsection{Child's Survey on Self-Efficacy (Pre, Post)}\label{appendix:survey:selfefficacy}

Please read each sentence and choose the answer that is closest to what you think now.

Response scale:
1 = Strongly disagree
2 = Disagree
3 = Neither agree nor disagree
4 = Agree
5 = Strongly agree

\begin{enumerate}
\item{I think I can do the routine I made all by myself.}
\item{I am sure I can finish the things I need to do.}
\item{I can remember the things I need to do every day by myself.}
\item{I feel I can do my routine without help from my parents.}
\item{I can keep trying even when things are hard.}
\item{I believe I can do my routine well.}
\end{enumerate}
\end{revisedenv}

\vspace{5mm}
\section{\revised{Supplementary Data from Deployment Study}}

\subsection{\revised{Outcomes of Evaluation and Refinement Loop of Generative Pipelines}}\label{appendix:deployment:inspection}
\begin{revisedenv}
The following table summarizes the outcomes of the automated component inspection for the routine component items generated during planning (\autoref{fig:system:pipeline:creation}) and the revision suggestions generated during reflection (\autoref{fig:system:pipeline:revision}). Each generated item either passed the first evaluation, passed after refinement (up to three attempts), or was delivered with a quality flag, meaning that it passed the safety evaluation but still failed the quality evaluation after the third refinement attempt. Percentages are relative to the number of generated items of each component.
During the evaluation and refinement loop, safety flags were raised on five items: two on first-generation items and three on intermediate drafts produced by the refiner. All five were resolved within the loop, and no delivered item carried a safety flag at its final evaluation. Coercion (Rule~6; four flags) and unprompted medical content (Rule~8; one flag) were the only categories that appeared, which is consistent with our internal testing.
A small portion of items were delivered as suggestions without passing the quality evaluation within the three refinement attempts. Most of these were flagged because they sat on a fuzzy boundary between types of routine components (\eg, `\textit{Drink water from a cup}' was suggested as a \promisewrap{Promise}, but the evaluator repeatedly flagged it because it could also be read as a \taskwrap{Task}).

\end{revisedenv}


\par\vspace{8pt}
{\centering
\sffamily\small
\def\arraystretch{1.2}\setlength{\tabcolsep}{0.3em}

\begin{tabular}{%
!{\color{black}\vrule}%
>{\raggedright\arraybackslash\bfseries}m{18mm}!{\color{gray}\vrule}%
>{\raggedleft\arraybackslash\bfseries}m{16mm}!{\color{gray}\vrule}%
>{\raggedleft\arraybackslash}m{9mm}>{\raggedleft\arraybackslash}m{13mm}!{\color{lightgray}\vrule}%
>{\raggedleft\arraybackslash}m{9mm}>{\raggedleft\arraybackslash}m{13mm}!{\color{lightgray}\vrule}%
>{\raggedleft\arraybackslash}m{9mm}>{\raggedleft\arraybackslash}m{13mm}!{\color{black}\vrule}}
\hline
\rowcolor{lightgray}
\cellcolor{tableheader} & \cellcolor{tableheader} &
\multicolumn{6}{c!{\color{black}\vrule}}{\cellcolor{lightgray}\textbf{Delivered items}}
\\
\arrayrulecolor{tableheader}\hline
\rowcolor{tableheader}
\cellcolor{tableheader}\multirow{-2}{*}{\textbf{Component}} &
\cellcolor{tableheader}\multirow{-2}{*}{\textbf{Generated}} &
\multicolumn{2}{>{\centering\arraybackslash}m{\dimexpr40mm+2\tabcolsep\relax}!{\color{lightgray}\vrule}}{\textbf{Passed on the first evaluation}} &
\multicolumn{2}{>{\centering\arraybackslash}m{\dimexpr32mm+2\tabcolsep\relax}!{\color{lightgray}\vrule}}{\textbf{Passed after refinement}} &
\multicolumn{2}{>{\centering\arraybackslash}m{\dimexpr25mm+2\tabcolsep\relax}!{\color{black}\vrule}}{\textbf{Passed safety only}}
\\ \arrayrulecolor{black}\hline

\rowcolor{lightgray}
\multicolumn{8}{!{\color{black}\vrule}l!{\color{black}\vrule}}{\cellcolor{lightgray}\textbf{Planning}}
\\ \arrayrulecolor{lightgray}\hline

\taskwrap{Task} & 144 & 104 & 72.22\% & 39 & 27.08\% & 1 & 0.69\%
\\ \arrayrulecolor{tablegrayline}\hline
\promisewrap{Promise} & 96 & 78 & 81.25\% & 16 & 16.67\% & 2 & 2.08\%
\\ \hline
\helpwrap{Help action} & 125 & 118 & 94.40\% & 5 & 4.00\% & 2 & 1.60\%
\\ \hline
\missionwrap{Mission} & 299 & 237 & 79.26\% & 62 & 20.74\% & 0 & 0.00\%
\\ \arrayrulecolor{black}\hline

\rowcolor{lightgray}
\multicolumn{8}{!{\color{black}\vrule}l!{\color{black}\vrule}}{\cellcolor{lightgray}\textbf{Revision}}
\\ \arrayrulecolor{lightgray}\hline

\taskwrap{Task} & 25 & 20 & 80.00\% & 5 & 20.00\% & 0 & 0.00\%
\\ \arrayrulecolor{tablegrayline}\hline
\promisewrap{Promise} & 76 & 31 & 40.79\% & 44 & 57.89\% & 1 & 1.32\%
\\ \hline
\helpwrap{Help action} & 118 & 107 & 90.68\% & 11 & 9.32\% & 0 & 0.00\%
\\ \hline
\missionwrap{Mission} & 342 & 263 & 76.90\% & 68 & 19.88\% & 11 & 3.22\%
\\ \arrayrulecolor{black}\hline

\end{tabular}

\par}
\vspace{8pt}

\newpage
\subsection{\revised{Daily Tracking Records for All Participants}}\label{appendix:deployment:timeline}
\revised{The following figure visualizes daily tracking records across the 21-day deployment of all dyads. The sun and moon denote the routine types they selected (morning or evening). The colored circles indicate how each day was recorded---in real time (blue), in real time after postponing the due times (teal), retrospectively (yellow), or no records. Vertical bars denote the reflection \& revision sessions of routine plans.}

\addvspace{2em}
\begin{center}
\includegraphics[width=\textwidth]{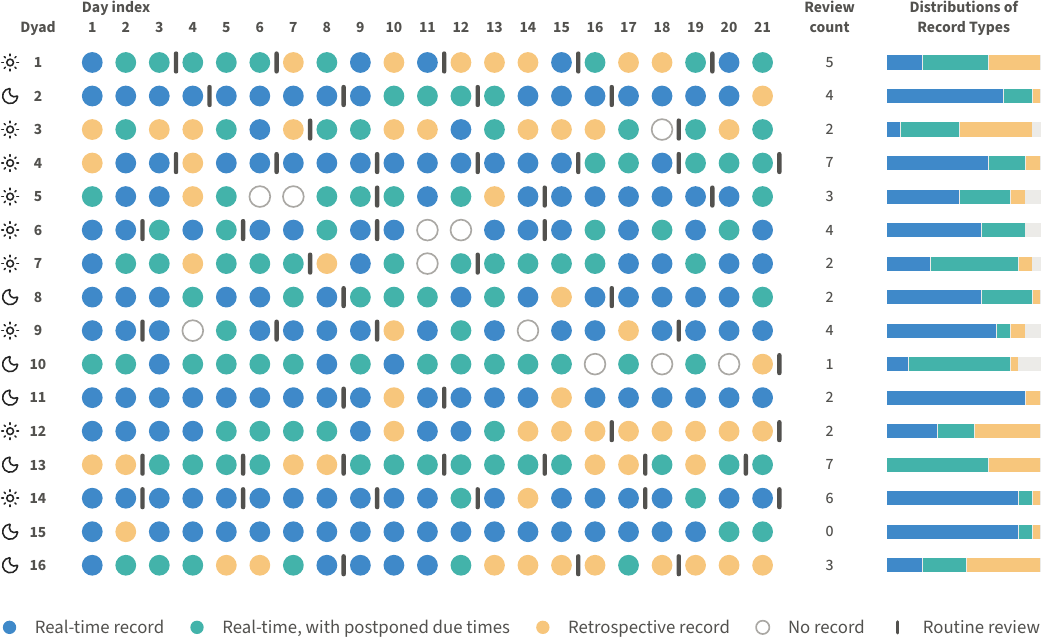}
\end{center}


\end{document}
\endinput